\documentclass[dvipsnames]{article}

\usepackage{jheppub}

\usepackage{slashed}
\usepackage{tikz}
\usetikzlibrary{positioning}

\tikzset{
  boson/.style={circle, draw, thick, minimum size=6mm},
  fermion/.style={
    circle, draw, thick, minimum size=6mm,
    path picture={
      \draw (path picture bounding box.south west) --
            (path picture bounding box.north east);
      \draw (path picture bounding box.north west) --
            (path picture bounding box.south east);
    }
  },
}

\allowdisplaybreaks

\newcommand{\grp}[1]{\text{#1}}
\newcommand{\alg}[1]{\mathfrak{#1}}
\newcommand{\STr}{\text{STr}}
\newcommand{\Tr}{\text{Tr}}
\newcommand\AdS{AdS}
\newcommand\Sp{S}
\newcommand\To{T}
\newcommand\rank{\text{rank}}
\newcommand\diag{\text{diag}}

\newcommand\cphi{c\phi}
\newcommand\sphi{s\phi}

\newcommand{\ket}[1]{\big| #1 \big \rangle }
\newcommand{\bra}[1]{\big \langle #1  \big| }

\title{Yang-Baxter and Elliptic deformations of the $\AdS_3 \times \Sp^3 \times \Sp^3 \times \Sp^1$ superstring}

\author{Ian Le Meur,}
\author{Fiona~K.~Seibold%
}

\affiliation{Theoretical Particle Physics Laboratory, EPFL, 1015 Lausanne, Switzerland}

\emailAdd{ian.lemeur@epfl.ch}
\emailAdd{fiona.seibold@epfl.ch}

\abstract{We obtain the type IIB supergravity background of the integrable two-parameter Yang-Baxter deformation of the $\AdS_3 \times \Sp^3 \times \Sp^3 \times \Sp^1$ superstring, constructed using a unimodular Drinfel'd-Jimbo R-matrix associated with the fully fermionic Dynkin diagram of $\alg{d}(2,1;\alpha)$. The theory has two real deformation parameters $q_L,q_R$ which govern the strength of the quantum-group deformation in each $\alg{d}(2,1;\alpha)$ copy of the superisometry algebra. The trigonometric limit $q_L \rightarrow 1$ or $q_R \rightarrow 1$ preserves 8 supersymmetries, while a special boost gives the integrable Jordanian deformation.  
We also embed the integrable elliptic $\AdS_3 \times \Sp^3 \times \Sp^3 \times \Sp^1$ metric into supergravity, analyse its supersymmetries and pp-wave limit. This is in fact a family of theories, with a free parameter in the RR fluxes. Contrary to the elliptic deformation of $\AdS_3 \times \Sp^3 \times \To^4$, the background does not preserve any supersymmetries away from its trigonometric and rational limits.

}

\begin{document}

\maketitle
\flushbottom
\tableofcontents
\section{Introduction}

There are three local solutions to the type IIB supergravity equations of motion containing a three-dimensional Anti-de-Sitter factor $\AdS_3$ and preserving 16 supersymmetries. They are 
\begin{equation}
    AdS_3 \times \Sp^3 \times \To^4~, \qquad \AdS_3 \times \Sp^3 \times K3~, \qquad \AdS_3 \times \Sp^3 \times \Sp^3 \times \Sp^1~.
\end{equation} 
In the context of holography~\cite{Maldacena:1997re}, string theory on these backgrounds is expected to be dual to two-dimensional conformal field theories, with the boundary theories realising the small $\mathcal N=(4,4) $ superconformal symmetry in the first two cases, and the large $\mathcal N=(4,4)$ superalgebra in the last case~\cite{Elitzur:1998mm,Sevrin:1988ew,Gukov:2004ym}. 
Strings on these $\AdS_3$ geometries have a large moduli space of parameters~\cite{OhlssonSax:2018hgc}. Among them, two play a distinguished role.  In the pure NSNS case, the theory on the worldsheet becomes a conventional two-dimensional CFT and can be analysed in the RNS formalism, and there are some concrete proposals for the duals of the pure NSNS theories~\cite{Eberhardt:2017pty,Eberhardt:2018ouy}. In the presence of RR fluxes, string theory on these backgrounds can be studied using integrability, see~\cite{Demulder:2023bux} for a review.

\medskip
Free strings on the $\AdS_3 \times \Sp^3 \times \To^4$ and $\AdS_3 \times \Sp^3 \times \Sp^3 \times \Sp^1$ backgrounds are integrable. This is manifested both at the classical and the quantum level. Classically, the pure RR Green-Schwarz action, in a kappa-symmetry gauge and ignoring the flat directions, takes the form of a semi-symmetric space sigma model on $\alg{psu}(1,1|2)^{\oplus 2}$ and $\alg{d}(2,1;\alpha)^{\oplus 2}$ respectively~\cite{Babichenko:2009dk,Cagnazzo:2012se}. The equations of motion of the latter can be recast as the flatness of a spectrally-dependent Lax connection, from which a whole tower of conserved charges can be extracted. This is analogous to the $\AdS_5 \times \Sp^5$ GS superstring, which can be written as a semi-symmetric space sigma model on $\alg{psu}(2,2|4)$~\cite{Metsaev:1998it,Bena:2003wd}. Classical integrability holds for pure RR, pure NSNS and also the mixed-flux case~\cite{Cagnazzo:2012se}, and also extends to the full GS superstring, including the $\To^4$ or $\Sp^1$ direction~\cite{Sundin:2012gc}. For $\AdS_3 \times \Sp^3 \times \Sp^3 \times \Sp^1$, the exact worldsheet S-matrix was bootstrapped using symmetries in~\cite{Borsato:2012ud,Borsato:2015mma} and solves the quantum Yang-Baxter equation. The underlying spin chain and Bethe ansatz were derived in~\cite{OhlssonSax:2011ms}, and there has also been recent progress in formulating a Quantum Spectral Curve~\cite{Cavaglia:2025icd,Chernikov:2025jko} for the theory with equal radii. 

\medskip
An interesting question to ask is if these backgrounds can be deformed while preserving the integrability of the sigma-model, and how the integrability structure is deformed. Various integrable deformations of the principal chiral model, of the symmetric and semi-symmetric space sigma models have been discovered over the past twenty years. 
An important example is the class of (inhomogeneous) Yang-Baxter deformations~\cite{Klimcik:2002zj,Klimcik:2008eq}, also called $\eta$-deformations. They break all but the Cartan symmetries, but have a remarkable hidden mathematical structure manifested through a Drinfel'd-Jimbo quantum-group symmetry~\cite{Delduc:2013fga}. 
Because the $\AdS_3$ strings mentioned previously have a factorised superisometry algebra (two copies of $\mathfrak{psu}(1,1|2)$ for the $T^4$ case, and two copies of $\mathfrak{d}(2,1;\alpha)$ for the $S^3 \times S^1$ case), it is possible to construct two-parameter quantum group deformations, modifying each copy with a different real quantum group parameter $q_L$ and $q_R$, where the subscripts $L,R$ refer to the ``left'' and ``right'' copy of the algebra. The original algebra is then recovered in the limit $q_L \rightarrow 1$ and $q_R \rightarrow 1$, while the unilateral limit $q_L \rightarrow 1$ or $q_R \rightarrow 1$ preserves the left or right symmetries. 
The Lax connection of the bi-YB deformation of the PCM was obtained in~\cite{Klimcik:2014bta}, and the geometry of the bi-YB deformation of $\AdS_3 \times \Sp^3$ was further analysed in~\cite{Hoare:2014pna,Hoare:2014oua} and shown to match the two-parameter Fateev model~\cite{Fateev:1996ea}. It is also possible to add a Wess-Zumino term to the action while preserving integrability~\cite{Delduc:2014uaa,Delduc:2018xug}. Applied to the superstring, this then provides a candidate integrable quantum-group deformation of the mixed flux theory. 
There is however a subtlety.
When applied to string sigma-models, Yang-Baxter deformations do not always preserve the Weyl invariance of the theory. This was first observed for a YB deformation of the $\AdS_5 \times \Sp^5$ superstring, whose background does not solve the supergravity equations~\cite{Arutyunov:2015qva}, but rather a generalisation thereof~\cite{Arutyunov:2015mqj}. It was later understood that, to define a consistent string theory, the deforming operator needs to satisfy a unimodularity condition~\cite{Borsato:2016ose}, and Drinfel'd-Jimbo operators satisfying this condition were constructed in~\cite{Hoare:2018ngg} to obtain the supergravity backgrounds of the YB-deformed $\AdS_2 \times \Sp^2 \times \To^6$ and $\AdS_5 \times \Sp^5$ superstrings. The background of the bi-YB deformation of the $\AdS_3 \times \Sp^3 \times \To^4$ superstring was extracted in~\cite{Seibold:2019dvf}, and only solves the supergravity equations of motion if the Drinfel'd-Jimbo deforming operator is defined using the fully-fermionic Dynkin diagram of $\alg{psu}(1,1|2)$. The unilateral deformation, when only one $\alg{psu}(1,1|2)$ copy is deformed, preserves eight supersymmetries~\cite{Hoare:2022asa}.  
The $\eta$-deformation is related through Poisson-Lie duality~\cite{Hoare:2015gda,Klimcik:2015gba} to the $\lambda$-deformation~\cite{Sfetsos:2013wia}, which also corresponds to a quantum-group deformation, but now with $q$ a root of unity. The unilateral $\lambda$-deformed $\AdS_3 \times \Sp^3 \times \To^4$ and $\AdS_3 \times \Sp^3 \times \Sp^3 \times \Sp^1$ metrics have both been successfully embedded into supergravity in~\cite{Itsios:2023kma,Itsios:2023uae}. The backgrounds preserve eight supersymmetries, but the connection with the integrable $\lambda$-deformed semi-symmetric space sigma model~\cite{Hollowood:2014qma,Borsato:2016ose} and the supersymmetric Poisson-Lie dual of the unilateral $\eta$-deformation~\cite{Hoare:2022vnw} has not yet been established.

\medskip
Going beyond quantum groups, an elliptic deformation of the $\AdS_3 \times \Sp^3 \times \To^4$ superstring was recently constructed in~\cite{Hoare:2023zti,Hoare:2025rtl}. These works start from the principal chiral model on $SU(2)$, whose integrable elliptic deformation is known since the work of Cherednik~\cite{Cherednik:1981df}. By analytically-continuing that deformation to $SU(1,1)$ and adding the flat $T^4$ directions, the integrable bosonic theory can be embedded into type IIB supergravity by supporting it with a combination of three-form and five-form fluxes, and a trivial dilaton. The deformation generically breaks all the supersymmetries, but remarkably there is a one-parameter (in the RR fluxes) family of solutions preserving eight supersymmetries. The tree-level S-matrix on the supersymmetric locus satisfies the classical Yang-Baxter equation, hinting at the classical integrability of the elliptically-deformed superstring. Contrary to the rational and trigonometric model, the introduction of a NSNS flux however leads to inelastic scattering~\cite{Meur:2026sue}.

\medskip
In this paper we construct the bi-YB, trigonometric and elliptic deformations of the $\AdS_3 \times \Sp^3 \times \Sp^3 \times \Sp^1$ superstring. This is the first step towards analysing their supersymmetries, hidden symmetries, and integrability. We start in Section~\ref{sec:biYBdeformation} with the semi-symmetric space sigma model and its bi-YB deformation. We discuss the choice of Drinfel'd-Jimbo R-matrix and construct the type IIB supergravity background corresponding to a unimodular R-matrix. We analyse the unilateral deformation, which preserves 8 supersymmetries, as well as the Jordanian limit. Then, in Section~\ref{sec:elliptic} we construct the elliptic deformation of the $\AdS_3 \times \Sp^3 \times \Sp^3 \times \Sp^1$ superstring, by embedding the bosonic deformed geometry into type IIB. We analyse the supersymmetry of the model as well as its pp-wave limit. Finally we end in Section~\ref{sec:conclusions} with some conclusions. Some remarks about the Green-Schwarz action for strings on (deformed) $\AdS_3 \times \Sp^3 \times \Sp^3 \times \Sp^1$ can be found in~\ref{app:GS}, our choice of Gamma matrices is summarised in~\ref{app:Gamma} and the isometry algebra $\alg{d}(2,1;\alpha)$ is discussed in more detail in~\ref{app:iso}. 

\bigskip
\textbf{Note added:} As this draft was prepared for submission, the paper~\cite{Itsios:2026kbi} with overlapping results for section~\ref{sec:elliptic} appeared on the arXiv. The author also embeds the $AdS_3 \times S^3 \times S^3 \times S^1$ elliptic geometry into type IIB supergravity, and analyses its supersymmetries. Our results are in perfect agreement with~\cite{Itsios:2026kbi}. 
Our paper additionally analyses the pp-wave limit of the elliptic background, and the dispersion relation of the excitations. We also show that the supersymmetric time-like trigonometric deformation corresponds to the supergravity background of the unilateral Yang-Baxter deformation of $AdS_3 \times S^3 \times S^3 \times S^1$. There is no overlap with our section~\ref{sec:biYBdeformation}, where we obtain the type IIB supergravity background for the two-parameter quantum-group deformation of the $AdS_3 \times S^3 \times S^3 \times S^1$ superstring, as well as its Jordanian limit.

\section{The bi-YB deformation}
\label{sec:biYBdeformation}
\subsection{The bi-YB deformation of the semi-symmetric space sigma model}
\paragraph{The semi-symmetric space sigma model.}
The Green-Schwarz action of the $\AdS_3 \times \Sp^3 \times \Sp^3 \times \Sp^1$ superstring (in some kappa-symmetry gauge and ignoring the $\Sp^1$ direction, see also~\ref{app:GS}) can be recast as a semi-symmetric space sigma model on the supercoset $\grp{F}/\grp{H}$ with~\cite{Babichenko:2009dk}
\begin{equation}
\grp{F} = \grp{G} \times \grp{G}~, \qquad \grp{G} = \grp{D}(2,1;\alpha)~, \qquad \grp{H} = \grp{SO}(1,2) \times \grp{SO}(3) \times \grp{SO}(3)~.
\end{equation}
The Lie algebra $\alg{f}=\text{Lie}(\grp{F})$ admits a $\mathbb{Z}_4$ grading, 
\begin{equation}
    \alg{f} = \alg{f}^{(0)} + \alg{f}^{(1)} + \alg{f}^{(2)} + \alg{f}^{(3)}~, \qquad \alg{f}^{(0)} = \alg{h} = \text{Lie}(\grp{H})~.
\end{equation}
An element $X \in \alg{f}$ can be written as $X=\diag (X_L,X_R)$ with $X_L,X_R \in \alg{g}=\text{Lie}(\grp{G})$. The projectors onto the different gradings are
\begin{equation}
\begin{aligned}
    P^{(0)} \diag(X_L, X_R) &= \frac{1}{2} \diag(P_B (X_L+X_R), P_B (X_L+X_R))~, \\
    P^{(1)} \diag(X_L, X_R) &= \frac{1}{2} \diag(P_F (X_L+ iX_R), P_F (-i X_L+X_R))~, \\
    P^{(2)} \diag(X_L, X_R) &= \frac{1}{2} \diag(P_B (X_L-X_R), P_B (-X_L+X_R))~, \\
    P^{(3)} \diag(X_L, X_R) &= \frac{1}{2} \diag(P_F (X_L- iX_R), P_F ( iX_L+X_R))~,
    \end{aligned}
\end{equation}
where $P_B$ denotes the projection onto the even part of the algebra (bosonic generators) and $P_F$ denotes the projection onto the odd part of the algebra (fermionic generators). 
The action of the semi-symmetric space sigma model is 
\begin{equation}
\label{eq:SSSSM}
 S=-\frac{T}{2} \int d^2\sigma (\gamma^{\alpha \beta} + \epsilon^{\alpha \beta}) \STr(g^{-1} \partial_\alpha g \big( P^{(2)} + \frac{1}{2} (P^{(1)} - P^{(3)})  \big) g^{-1} \partial_\beta g)~,
\end{equation}
where $g=\diag(g_L,g_R) \in \grp{F}$. The worldsheet coordinates are $\sigma^\alpha = (\tau, \sigma)$ with $\alpha=0,1$, the Weyl-invariant metric on the worldsheet is $\gamma_{\alpha \beta}$ with inverse $\gamma^{\alpha \beta}$, and $\epsilon^{\alpha \beta}$ is the antisymmetric tensor with convention $\epsilon^{01}=-\epsilon_{01} = +1$. The string tension is $T$, and $\STr$ denotes an ad-invariant bilinear form on $\alg{f}$. One can often take a matrix realisation of the superalgebra so that $\STr$ corresponds to the supertrace. This is however not straightforward in the case of the $\alg{d}(2,1;\alpha)$ superalgebra, which has no matrix realisation in the fundamental representation and whose Killing form vanishes. An ad-invariant bilinear form can however consistently be defined, see~\ref{app:iso}. The action has a global left-acting $\grp{F}$ symmetry and a local right-acting $\grp{H}$ symmetry. Depending on $\grp{G}$, the semi-symmetric space sigma model may also have a fermionic kappa-symmetry~\cite{Zarembo:2010sg}. For $\grp{G}=\grp{D}(2,1;\alpha)$ there is no residual kappa symmetry. The theory preserves 16 supersymmetries (which is half the maximal amount of 32 supersymmetries realised by the superstring in flat Minkowski space, the $\AdS_5 \times \Sp^5$ superstring and its pp-wave limit). 

\paragraph{The bi-YB deformation.} 
In this section we are interested in the bi-Yang-Baxter deformation of the semi-symmetric space sigma model on $\grp{G} \times \grp{G}/\grp{H}$, which takes the form~\cite{Hoare:2014oua}
\begin{equation}
\label{eq:biYBaction}
    S_{\eta_L,\eta_R} = -\frac{T}{2} \int d^2 \sigma (\gamma^{\alpha \beta} + \epsilon^{\alpha \beta}) \text{STr}[g^{-1} \partial_\alpha g d_- O_-^{-1} g^{-1} \partial_\beta g]~,
\end{equation}
with
\begin{equation}
    d_\pm = P^{(2)} \mp \frac{\bar{\eta}}{2} (P^{(1)} - P^{(3)})~, \qquad O_\pm = 1\pm \text{diag}(\kappa_L,\kappa_R) \mathcal R_g d_\pm~, \qquad \mathcal R_g = \text{Ad}_g^{-1} \mathcal R \text{Ad}_g~,
\end{equation}
and
\begin{equation}
    \qquad \kappa_L = \frac{2 \eta_L}{\bar{\eta}}~, \qquad \kappa_R = \frac{2 \eta_R}{\bar{\eta}}~, \qquad \bar{\eta} = \sqrt{(1-\eta_L^2)(1-\eta_R^2)}~, \qquad \kappa_\pm = \frac{1}{2} (\kappa_L \pm \kappa_R)~.
\end{equation}
In order to preserve the integrability of the model, the deforming operator $\mathcal R : \alg{f} \rightarrow \alg{f}$ is required to satisfy the following conditions: it must be antisymmetric with respect to the supertrace, $\text{STr}[X \mathcal R(Y)] = -\text{STr}[\mathcal R(X) Y]$, and satisfy the inhomogeneous classical Yang-Baxter equation
\begin{equation}
[R(X), R(Y)] - R([R(X),Y]+[X,R(Y)]) = [X,Y]~, \qquad \forall X,Y \in \alg{f}~.
\end{equation}
A special class of solutions is given by the Drinfel'd-Jimbo R-matrix. Its construction relies on the choice of a Cartan-Weyl basis of the superalgebra $\alg{f}=\{H_j, E_\alpha, F_{\alpha}\}$, where $H_j$ with $j=1,\dots,\rank(\alg{f})$ are the Cartan elements, $E_\alpha$ denotes the positive roots and $F_\alpha$ denote the negative roots. The deforming operator annihilates the Cartan directions and acts diagonally on the positive and negative roots,  
\begin{equation}
    \mathcal R(H_j)=0~, \qquad \mathcal R(E_\alpha) = -i E_{\alpha}~, \qquad \mathcal R(F_\alpha) = +i F_\alpha~.
\end{equation}
It also satisfies the property $\mathcal R^3=-\mathcal R$.  
When considering a bosonic Lie algebra $\alg{f}$, different choices of Cartan-Weyl bases give rise to theories related by field redefinitions. Superalgebras on the other hand admit different Dynkin diagrams, and Cartan-Weyl bases associated with inequivalent Dynkin diagrams will give rise to different theories.

One can define an alternative Lie bracket on $\alg{g}$ as
\begin{equation}
[[X,Y]]=[R(X),Y]+[X,R(Y)]~, \qquad [[T_a,T_b]] = \tilde{f}_{ab}{}^c T_c = (R^{d}{}_a f_{db}{}^c + R^{d}{}_b f_{ad}{}^c )T_c~.
\end{equation}
The antisymmetry is guaranteed by the antisymmetry of $[\cdot,\cdot]$, while the Jacobi identity follows from the inhomogeneous Yang-Baxter equation.
Note that the inhomogeneous Yang-Baxter equation can then be written
\begin{equation}
    [(R\pm i)(X), (R\pm i)(Y)] = (R\pm i) [[X, Y]]~.
\end{equation}
It has been shown in~\cite{Borsato:2016ose, Hoare:2018ngg,Seibold:2019dvf} that the bi-Yang-Baxter deformation defines a consistent, Weyl-invariant, string theory if the R-matrix satisfies the so-called unimodularity condition, which can be written as the constraint that the supertrace of the dual structure constants vanishes,
\begin{equation}
\sum_b (-1)^{|b|} \tilde{f}_{ab}{}^b = 0~.
\end{equation}
This is a sufficient condition to have Weyl invariance, which may be relaxed in some special cases~\cite{Wulff:2018aku,Borsato:2018spz}. When the unimodularity condition is not satisfied, the background is expected to satisfy a set of generalised supergravity equations~\cite{Arutyunov:2015mqj}. 

The insertion of the deforming operator breaks the global left-acting $\grp{F}$ symmetry down to its Cartan subalgebra and the deformed theory does not preserve any supersymmetry. One expects the Drinfel'd-Jimbo deformation to give a quantum group deformation of the original superisometry algebra~\cite{Delduc:2014kha}. The (super)symmetries are not completely lost, rather, they are promoted to quantum groups with semi-classical identification
\begin{equation}
    \mathcal U_{q_L}(\alg{g}) \times \mathcal U_{q_R}(\alg{g})~, \qquad q_L = e^{-\kappa_L/T}~, \qquad q_R=e^{-\kappa_R/T}~.
\end{equation}
In the special ``unilateral'' deformation realised when either $\eta_L=0$ or $\eta_R=0$ the theory still has a global left-acting $\grp{G}$ symmetry and the deformed $\AdS_3 \times \Sp^3 \times \Sp^3 \times \Sp^1$ superstring then preserves 8 supersymmetries, associated with the undeformed copy of $\mathfrak{g}= \mathfrak{d}(2,1;\alpha)$.

\paragraph{Choice of Drinfel'd-Jimbo R-matrix.} The superisometry algebra of the (curved part of the) $\AdS_3 \times \Sp^3 \times \Sp^3 \times \Sp^1$ superstring is given by $\alg{d}(2,1;\alpha)_L \oplus \alg{d}(2,1;\alpha)_R$~\cite{Gauntlett:1998kc}. 
The exceptional algebra $\alg{d}(2,1;\alpha)$ contains a free parameter $\alpha \in (-1,0)$ (the minus sign is a convention, which seems to be more widely used in the mathematics literature), which governs the ratio of the radii of the two three-spheres. Indeed, $R_0$ the radius of $\AdS_3$, $R_1$ the radius of one of the $S^3$ and $R_2$ the radius of the other $S^3$, are not independent. The supergravity equations of motion impose the relation
\begin{equation}
\frac{1}{R_0^2} = \frac{1}{R_1^2}+\frac{1}{R_2^2}~, \qquad \Rightarrow \qquad R_1 = \frac{R_0}{\sqrt{-\alpha}}~, \qquad R_2 = \frac{R_0}{\sqrt{1+\alpha}}~.
\end{equation}
The complexified superalgebra $\alg{d}_{\mathbb{C}}(2,1;\alpha)$ is a $(9|8)$-dimensional Lie superalgebra parametrised by the complex parameter $\alpha \in \mathbb{C} \backslash \{0,-1,\infty\}$. It has rank 3 and dimension 17. Its bosonic subalgebra is $\alg{sl}(2) \oplus \alg{sl}(2) \oplus \alg{sl}(2)$ and the fermionic generators transform in the $(\mathbf{2},\mathbf{2},\mathbf{2})$ representation. 
The superalgebras defined by the parameters $\alpha$, $\alpha^{-1}$ and $-1-\alpha$ (and the composition of such maps) are isomorphic. This divides the complex $\alpha$-plane into equivalent regions.
In the singular limits $\alpha \rightarrow \{-1,0,\infty\}$, the exceptional $\alg{d}(2,1;\alpha)$ superalgebra contracts into $\alg{psl}(2|2) \oplus \mathbb{C}^3$. On the other hand, in the regular limit $\alpha \rightarrow \{-2,-1/2,1\}$, $\alg{d}(2,1;\alpha)$ coincides with the 17 dimensional orthosymplectic $\alg{osp}(4|2)$ superalgebra.

The complexified $\alg{d}_\mathbb{C}(2,1;\alpha)$ superalgebra admits four inequivalent Dynkin diagrams~\cite{Frappat:1996pb}. The three simply-laced ones are associated with Cartan-Weyl bases involving two bosonic simple roots and one fermionic simple root,
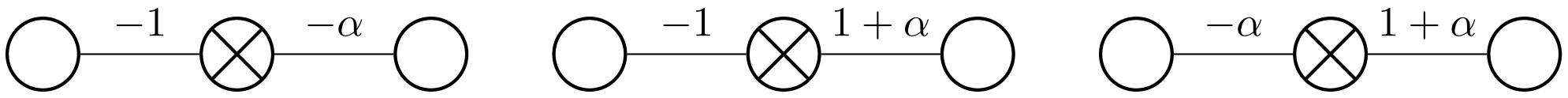
\begin{equation}
\begin{tikzpicture}[baseline={(current bounding box.center)}]
\node[boson] (A) {};
\node[fermion, right=of A] (B) {};
\node[boson, right=of B] (C) {};

\draw (A) -- node[above] {$-1$} (B);
\draw (B) -- node[above] {$-\alpha$} (C);
\end{tikzpicture}
\qquad
\begin{tikzpicture}[baseline={(current bounding box.center)}]
\node[boson] (A) {};
\node[fermion, right=of A] (B) {};
\node[boson, right=of B] (C) {};

\draw (A) -- node[above] {$-1$} (B);
\draw (B) -- node[above] {$1+\alpha$} (C);
\end{tikzpicture}
\qquad
\begin{tikzpicture}[baseline={(current bounding box.center)}]
\node[boson] (A) {};
\node[fermion, right=of A] (B) {};
\node[boson, right=of B] (C) {};

\draw (A) -- node[above] {$-\alpha$} (B);
\draw (B) -- node[above] {$1+\alpha$} (C);
\end{tikzpicture} 
\end{equation}
with respective symmetrised Cartan matrices
\begin{equation}
\label{eq:Cartandist}
    A_d(u,v) = 
    \begin{pmatrix}
        2 u & -u & 0 \\
        -u & 0 & -v \\
        0 & -v & 2v
    \end{pmatrix}~, \qquad \begin{aligned} (u,v) &= (1,\alpha)~, \\ (u,v) &= (1,-1-\alpha)~, \\ (u,v) &= (\alpha,-1-\alpha)~.\end{aligned}
\end{equation}
The labels on the links are equal to the value of the scalar product between the linked simple roots. These three Dynkin diagrams are precisely exchanged into each other under the maps discussed previously (up to an overall normalisation). There is also a non simply-laced Dynkin diagram with three fermionic simple roots,
\begin{equation}
\label{eq:Cartanferm}
\begin{tikzpicture}[baseline={(current bounding box.center)}]
\node[fermion] (A) at (0,0) {};
\node[fermion] (B) at (2,0) {};
\node[fermion] (C) at (1,1.732) {};

\draw (A) -- node[below] {$1$} (B);
\draw (B) -- node[right] {$\alpha$} (C);
\draw (C) -- node[left] {$-1-\alpha$} (A);
\end{tikzpicture}~, \qquad \qquad 
A_f = \begin{pmatrix}
0 & 1 & \alpha \\
1 & 0 & -1-\alpha \\
\alpha & -1-\alpha & 0
\end{pmatrix}~.
\end{equation}
Note that when $\alpha \rightarrow 0$ or $\alpha \rightarrow -1$ one recovers the simply-laced Dynkin diagram and the symmetrised Cartan matrix for $\alg{psl}(2|2)$,
\begin{equation}
\left. A_f \right|_{\alpha \rightarrow 0} = \begin{pmatrix} 0 & 1 & 0 \\ 1 & 0 & -1 \\ 0 & -1 & 0\end{pmatrix}~, \qquad \left. A_f \right|_{\alpha \rightarrow -1} = \begin{pmatrix} 0 & 1 & -1 \\ 1 & 0 & 0 \\ -1 & 0 & 0\end{pmatrix} = \begin{pmatrix} 0 & 1 & 0 \\ 1 & 0 & 0 \\ 0 & 0 &1 \end{pmatrix} \left. A_f \right|_{\alpha \rightarrow 0} \begin{pmatrix} 0 & 1 & 0 \\ 1 & 0 & 0 \\ 0 & 0 &1 \end{pmatrix}~.
\end{equation}
Another interesting limit is
\begin{equation}
    \left. A_f \right|_{\alpha \rightarrow -\frac{1}{2}} = \begin{pmatrix} 0 & 1 & -\frac{1}{2} \\ 1 & 0 & -\frac{1}{2} \\ -\frac{1}{2} & -\frac{1}{2} & 0\end{pmatrix}~.
\end{equation}

Similarly as for the $\alg{psu}(1,1|2)$ and $\alg{psu}(2,2|4)$ superalgebras --- relevant for the Yang-Baxter deformation of the $\AdS_2 \times \Sp^2 \times \To^6$, $\AdS_3 \times \Sp^3 \times \To^4$ and the $\AdS_5 \times \Sp^5$ superstring --- it turns out that only R-matrices associated with the fully fermionic Dynkin diagram satisfy the unimodularity condition necessary for the theory to be a well-defined, Weyl-invariant, string theory. 
Indeed, for the simple roots we have that the R-bracket commutation relations are
\begin{equation}
    [[H_j, H_k]] = 0~, \qquad [[H_j, E_k]] = -i A_{jk} E_k~, \qquad [[H_j, F_k]] = -i A_{jk} F_k~, \qquad [[E_j, F_k]] =0~,\,
\end{equation}
so that the contributions from the positive and negative roots to $\tilde{f}_{H_j b}{}^b$ always add up. A similar statement holds for the non-simple roots.
For the fully fermionic Dynkin diagram, using the Cartan matrix $A_f$, we have that 
\begin{equation}
    \sum_b (-1)^{|b|} \tilde{f}_{H_j b}{}^b = 0~.
\end{equation}
For the distinguished Dynkin diagram with bosonic positive simple roots $E_1,E_3$ and fermionic positive simple root $E_2$ one is left with
\begin{equation}
    \sum_b (-1)^{|b|} \tilde{f}_{H_j b}{}^b = 4 i A_{j2}~, 
\end{equation}
where $A$ is now a Cartan matrix for the distinguished Dynkin diagram~\eqref{eq:Cartandist}. In particular, $A_{12} = -u \neq 0$ and $A_{32} = -v \neq 0$. 

In view of our intention of defining a deformation of the string background, we will focus on deformations constructed using unimodular operators $R$ in the main text, and pick the Cartan matrix as in~\eqref{eq:Cartanferm}.  
Let us call $R_f$ the Drinfel'd-Jimbo R-matrix associated with this Cartan matrix, and define
\begin{equation}
\label{eq:choiceR}
\mathcal R = \text{diag}(R_f,-R_f)~.
\end{equation}
The minus sign in the second factor is pure convention and can be reabsorbed into the redefinition $\eta_R \rightarrow - \eta_R$. 
Note that even when restricting to the fully fermionic Dynkin diagram, there are still different choices for the Cartan-Weyl basis, but the backgrounds associated to different choices are expected to be related by field redefinitions.

When choosing real forms, each $\alg{sl}(2)$ factor can be taken to be either the compact $\alg{su}(2)$ or the non-compact $\alg{su}(1,1)$. The parameter $\alpha$ must be real, $\alpha \in \mathbb{R}$ and the sign pattern of the three weights $(1,\, \alpha,\, -1-\alpha)$ determines the real form of each $\alg{sl}(2)$ factor: a positive weight goes with $\alg{su}(1,1)$ while a negative weight with $\alg{su}(2)$ (or vice versa depending on convention).
In the $\AdS_3 \times \Sp^3 \times \Sp^3 \times \Sp^1$ string theory, the bosonic isometries are $\alg{su}(1,1) \oplus \alg{su}(2) \oplus \alg{su}(2)$ and therefore we take $\alpha \in (-1,0)$. In fact, $\alpha$ (or rather, $|\alpha|$) has a physical interpretation: it is related to the ratio of the radii of the two three-spheres. Denoting by $R_0$ the radius of $\AdS_3$ and by $R_1$ and $R_2$ the radius of the two three-spheres, the supergravity equations of motion (more precisely, the requirement of having a vanishing Ricci scalar)
impose the following constraint
\begin{equation}
\frac{1}{R_0^2} = \frac{1}{R_1^2}+\frac{1}{R_2^2}~, \qquad \Rightarrow \qquad R_1 = \frac{R_0}{\cos \phi}~, \qquad R_2 = \frac{R_0}{\sin \phi}~, \qquad \phi \in (0,\pi/2)~.
\end{equation}
The relation between the angle $\phi$ and the parameter $\alpha$ in the superalgebra is
\begin{equation}
\alpha = -\cos^2 \phi \in (-1,0)~.
\end{equation}
The singular limit $\alpha \rightarrow -1$ (respectively $\alpha \rightarrow 0$) then corresponds to taking $\phi \rightarrow 0$ (respectively $\phi \rightarrow \pi/2$), for which $R_1 \rightarrow R_0$ while $R_2 \rightarrow \infty$ (respectively $R_1 \rightarrow \infty$ and $R_2 \rightarrow R_0$). By re-compactifying on $\To^3$, one gets the $\AdS_3 \times \Sp^3 \times \To^4$ background which indeed has a $\alg{psu}(1,1|2)_L \oplus \alg{psu}(1,1|2)_R$ superisometry algebra. The regular limit $\alpha \rightarrow -1/2$ corresponds to taking $\phi \rightarrow \frac{\pi}{4}$ and the radii are equal, $R_1 = R_2 = \sqrt{2} R_0$.

To gain a bit of space when presenting the backgrounds we will use the shorthand notation
\begin{equation}
    \cphi \equiv \cos\phi~, \qquad \sphi \equiv \sin\phi~.
\end{equation}

\subsection{The bi-YB type IIB supergravity backgrounds}
Let us now choose a specific parametrisation for the group-valued field $g$ and extract the metric, B-field and RR fluxes of the bi-YB deformation on $\AdS_3 \times \Sp^3 \times \Sp^3 \times \Sp^1$.

\paragraph{Parametrisation and bosonic geometry.}
Our choice for the parametrisation of the bosonic group-valued field $g \in \grp{F}_\text{bos}$ is 
\begin{equation}
\label{eq:param}
 g= g_a \oplus g_1 \oplus g_2~, \qquad \begin{aligned}
 g_a &= \exp[i \psi_L \sigma_3/2] \exp[\text{arcsinh} \rho \sigma_1/2] \oplus \exp[-i \psi_R \sigma_3/2] \exp[-\text{arcsinh} \rho \sigma_1/2]~, \\
 g_1 &= \exp[i \varphi_{1,L} \sigma_3/2] \exp[i \arcsin r_1 \sigma_1/2] \oplus \exp[-i \varphi_{1,R} \sigma_3/2] \exp[-i \arcsin r_1 \sigma_1/2]~, \\
 g_2 &= \exp[i \varphi_{2,L} \sigma_3/2] \exp[i \arcsin r_2 \sigma_1/2] \oplus \exp[-i \varphi_{2,R} \sigma_3/2] \exp[-i \arcsin r_2 \sigma_1/2]~,
 \end{aligned}
\end{equation}
where we found it convenient to define
\begin{equation}
\psi_L = t+\psi~, \qquad \psi_R = t-\psi~, \qquad \varphi_{j,L} = \varphi_j + \phi_j~, \qquad \varphi_{j,R} = \varphi_j - \phi_j~.
\end{equation}
The notation is such that
\begin{equation}
    g_a \in SU(1,1)_L \times SU(1,1)_R~, \qquad g_1 \in SU(2)_L \times SU(2)_R~, \qquad g_2 \in SU(2)_L \times SU(2)_R~.
\end{equation}
The fields $(t,\psi,\rho)$ are the global coordinates of $\AdS_3$ (we set the radius $\AdS_3$ to $R_0=1$), while $(\varphi_1,\phi_1,r_1)$ parametrise the $\Sp^3$ with radius $R_1$ and $(\varphi_2,\phi_2,r_2)$ parametrise the $\Sp^3$ with radius $R_2$. 
The metric and B-field of the deformed model follow from comparing the action~\eqref{eq:biYBaction} to the bosonic sigma-model action
\begin{equation}
S = -\frac{T}{2} \int d^2\sigma (\gamma^{\alpha \beta} + \epsilon^{\alpha \beta}) (G_{\mu \nu} + B_{\mu \nu}) \partial_\alpha X^\mu \partial_\beta X^\nu~.
\end{equation}
The metric decomposes into four factors (the flat $\Sp^1$ direction parametrised by the coordinate $x$ does not follow from the sigma model action and is added by hand), 
\begin{equation}
\label{eq:metric1}
    ds^2 = ds^2_a + ds_1^2 + ds_2^2+ dx^2~,
\end{equation}
with
\begin{equation}
\label{eq:metric2}
\begin{aligned}
    ds^2_a &= \frac{1}{F_\rho} \left( -(1+\rho^2)dt^2 + \frac{d\rho^2}{1+\rho^2} + \rho^2 d\psi^2 - \left(\kappa_-(1+\rho^2) dt - \kappa_+ \rho^2 d\psi \right)^2  \right)~, \\
    ds_1^2 &= \frac{1}{c \phi^2 \, F_{r_1}} \left( (1-r_1^2) d\varphi_1^2 + \frac{d r_1^2}{1-r_1^2} + r_1^2 d\phi_1^2 + \left(\kappa_-(1-r_1^2) d\varphi_1 + \kappa_+ r_1^2 d\phi_1 \right)^2 \right)~, \\
    ds_2^2 &= \frac{1}{\sphi^2 \, F_{r_2}} \left( (1-r_2^2) d\varphi_2^2 + \frac{d r_2^2}{1-r_2^2} + r_2^2 d\phi_2^2 + \left(\kappa_-(1-r_2^2) d\varphi_2 + \kappa_+ r_2^2 d\phi_2 \right)^2 \right)~,
    \end{aligned}
\end{equation}
and prefactors
\begin{equation}
    F_\rho = 1+\kappa_-^2 (1+\rho^2) - \kappa_+^2 \rho^2~, \qquad F_{r_j} = 1+\kappa_-^2(1-r_j^2)+\kappa_+^2r_j^2~.
\end{equation}
The deformation also generates a closed B-field ($H_3 = dB=0$) given by
\begin{equation}
\label{eq:Bfield}
B = \frac{\rho}{F_\rho} (\kappa_+ dt  - \kappa_- d\psi) \wedge d\rho + \frac{r_1}{\cphi^2 \, F_{r_1}} (\kappa_+  d\varphi_1 - \kappa_- d\phi_1)  \wedge dr_1 +\frac{r_2}{\sphi^2  F_{r_2}} (\kappa_+ d\varphi_2 - \kappa_- d\phi_2)  \wedge dr_2~.
\end{equation}
When $\kappa_+=\kappa_-=0$ the B-field vanishes and one recovers the metric of $\AdS_3 \times \Sp^3 \times \Sp^3 \times \Sp^1$ in global coordinates. 
The range of the variables  is such that $0\leq r_j \leq 1$ and therefore $F_{r_j} \geq 1$. In particular, it never vanishes. On the other hand, $\rho \in (0, \infty)$ and therefore the metric will present singularities at (assuming $\kappa_+^2 > \kappa_-^2)$
\begin{equation}
    F_{\rho^\star}=0 \qquad \Leftrightarrow \qquad \rho^\star = \sqrt{\frac{1+\kappa_-^2}{\kappa_+^2-\kappa_-^2}}~.
\end{equation}
One has that
\begin{equation}
    F_{\rho} > 0 \text{ for } 0<\rho<\rho^\star~, \qquad F_{\rho} < 0 \text{ for } \rho^\star < \rho < \infty~.
\end{equation}
Note that this singularity disappears in the ``unilateral'' deformation $\kappa_+^2 = \kappa_-^2$. This special case leads to many other simplifications and will be analysed further in~\ref{sec:trig}.

\paragraph{Target-space supergeometry}
The target-space supergeometry of the bi-Yang-Baxter deformation was obtained in~\cite{Borsato:2016ose} (for the one-parameter deformation) and~\cite{Seibold:2019dvf} (for the two-parameter deformation).
The type IIB RR bispinor is given by
\begin{equation}
\label{eq:bispinorYB}
    \mathcal S^{1\alpha 2 \beta} = 8 i \left[ \text{Ad}_h \left(1+\frac{1}{1-\eta_L^2} + \frac{1}{1-\eta_R^2} - 4 \tilde{O}_+^{-1} \right) \right]^{1\alpha}_{\quad 1 \gamma} \, \hat{K}^{1 \gamma 2 \beta}~,
    \end{equation}
where\footnote{We take the opportunity to correct two typos in~\cite{Seibold:2019dvf}. The first one is an extra inverse in the definition of $\tilde{O}_\pm$ and the second is a factor of two in the definition of $\tilde{\Omega}$.  }
\begin{equation}
    \tilde{O}_\pm = 1+\tilde{\Omega}_\pm~, \qquad \tilde{\Omega}_\pm = \pm \text{diag}\left( \frac{2\eta_L}{1-\eta_L^2}, \frac{2\eta_R}{1-\eta_R^2} \right) \mathcal R_g d_\pm~,
\end{equation}
and $\text{Ad}_h$ denotes the Lorentz transformation on the grade-2 subspace defined through
\begin{equation}
\label{eq:LorentzAdh}
    M = O_-^{-1} O_+~, \qquad P^{(2)} M P^{(2)} = \text{Ad}_h^{-1} P^{(2)} = P^{(2)} \text{Ad}_h^{-1}~, \qquad h \in \grp{H}~.
\end{equation}
We also have
\begin{equation}
    \hat{K}= K^{-1}~, \qquad K_{1\gamma 2 \beta} = \STr[Q_{1 \gamma} Q_{2 \beta}]~,
\end{equation}
as defined in~\ref{app:iso}.
The indices $\alpha=1,\dots, N$ where $2N$ is the number of supersymmetries preserved by the undeformed theory. In particular, $N=8$ for the $\AdS_3 \times \Sp^3 \times \Sp^3 \times \Sp^1$ superstring with $\alg{d}(2,1;\alpha) \oplus \alg{d}(2,1;\alpha)$ superisometry algebra. To extract the RR fluxes we compare the bispinor to the standard type IIB expression
\begin{equation}
\label{eq:bispinorIIB}
    \mathcal S = -i \sigma_2 \gamma^a \mathcal F_a - \frac{1}{3!} \sigma_1 \gamma^{abc} \mathcal F_{abc} - \frac{1}{2 \cdot 5!} i \sigma_2 \gamma^{abcde} \mathcal F_{abcde}~,
\end{equation}
where the flat indices $a,b,c,\dots=0,1,\dots,9$ are associated to the vielbein (we add $E^9 = dx$)
\begin{equation}
\label{eq:vielbeinE}
    E^{(2)} = E^a \mathcal P_a = P^{(2)} O_+^{-1} g^{-1} d g~, \qquad \mathcal F_n = \frac{1}{n!}\mathcal F_{a_1,\dots a_n} E^{a_1} \wedge \dots \wedge E^{a_n}~.
\end{equation}
To match the spinor indices between \eqref{eq:bispinorYB} and \eqref{eq:bispinorIIB} it is necessary to introduce projectors that make the $32 \times 32$ Gamma matrices $8 \times 8$ dimensional. More detail about our choice of Gamma matrices, the definition of the projector, as well as the $\alg{d}(2,1;\alpha)$ generators and commutation relations  can be found in appendix~\ref{app:Gamma} and~\ref{app:iso}.

Finally, the dilaton is given by
\begin{equation}
    e^{-2\Phi} = e^{-2 \Phi_0} \text{sdet} (O_+)~,
\end{equation}
where $\Phi_0$ does not depend on the target-space fields. 
For the bi-YB deformation to define a consistent string theory, its background needs to satisfy the supergravity equations of motion, which we recall in appendix~\ref{sec:sugra}.

\paragraph{Lorentz transformation and  vielbein.}
For the Lorentz transformation $Ad_h$ as defined in~\eqref{eq:LorentzAdh} we find that
\begin{equation}
    h = e^{\frac{1}{2} \omega^{ab} J_{ab} }e^{\frac{1}{2} \omega^{\alpha \beta} J_{\alpha \beta} }e^{\frac{1}{2} \omega^{\dot{\alpha} \dot{\beta}} J_{\dot{\alpha} \dot{\beta}} }~,
\end{equation}
with
\begin{equation}
\begin{aligned}
    \omega^{01}&=0~, \quad \omega^{12} = 2 \kappa_- \frac{\sqrt{1+\rho^2}}{\sqrt{1-F_\rho}} \text{arcsinh} \frac{\sqrt{1-F_\rho}}{\sqrt{F_\rho}}~, \quad \omega^{02} = 2 \kappa_+ \frac{\rho}{\sqrt{1-F_\rho}} \text{arcsinh} \frac{\sqrt{1-F_\rho}}{\sqrt{F_\rho}}~, \\
    \omega^{34} &=0~, \quad \omega^{45} = 2 \kappa_- \frac{\sqrt{1-r_1^2}}{\sqrt{F_{r_1}-1}} \text{arcsin} \frac{\sqrt{F_{r_1}-1}}{\sqrt{F_{r_1}}}~, \quad \omega^{35} = 2 \kappa_+ \frac{r_1}{\sqrt{F_{r_1}-1}} \text{arcsin} \frac{\sqrt{F_{r_1}-1}}{\sqrt{F_{r_1}}}~, \\
    \omega^{67} &=0~, \quad \omega^{78} = 2 \kappa_- \frac{\sqrt{1-r_2^2}}{\sqrt{F_{r_2}-1}} \text{arcsin} \frac{\sqrt{F_{r_2}-1}}{\sqrt{F_{r_2}}}~, \quad \omega^{68} = 2 \kappa_+ \frac{r_2}{\sqrt{F_{r_2}-1}} \text{arcsin} \frac{\sqrt{F_{r_2}-1}}{\sqrt{F_{r_2}}}~.
    \end{aligned}
\end{equation}
In terms of the parametrisation~\eqref{eq:param}, the vielbein as defined in~\eqref{eq:vielbeinE} are 
\begin{equation}
\begin{aligned}
E^0 &= \frac{1}{F_\rho}\left(\sqrt{1+\rho^2} (1+\kappa_-^2 (1+\rho^2))dt  -\kappa_+ \kappa_- \rho^2 \sqrt{1+\rho^2} d\psi + \kappa_+ \frac{\rho}{\sqrt{1+\rho^2}}  d\rho\right)~, \\
E^1 &= \frac{1}{F_\rho} \left(\kappa_+ \kappa_- \rho(1+\rho^2) dt + \rho(1-\kappa_+^2 \rho^2) d\psi + \kappa_- d\rho \right)~, \\
E^2 &= \frac{1}{F_\rho} \left( - \kappa_+ \rho \sqrt{1+\rho^2} dt  + \kappa_- \rho \sqrt{1+\rho^2} d\psi  -\frac{d\rho}{\sqrt{1+\rho^2}}\right)~, 
\end{aligned}
\end{equation}
and
\begin{equation}
\begin{aligned}
(E^3, E^4, E^5) &= \frac{1}{\cphi} \left. (E^0, i E^1, i E^2) \right|_{t \rightarrow \varphi_1, \psi \rightarrow \phi_1, \rho \rightarrow i r_1}~, \\
(E^6, E^7, E^8) &= \frac{1}{\sphi} \left. (E^0, i E^1, i E^2) \right|_{t \rightarrow \varphi_2, \psi \rightarrow \phi_2, \rho \rightarrow i r_2}~.
\end{aligned}
\end{equation}

\paragraph{Dilaton and RR Fluxes.}
For the dilaton we find (we reabsorbed a constant into $\Phi_0$)
\begin{equation}
    e^{-2 \Phi} = e^{-2 \Phi_0} \frac{F_\rho F_{r_1} F_{r_2}}{N_+ N_-}~,
\end{equation}
with $\Phi_0$ a constant contribution which does not depend on the target-space fields, and
\begin{equation}
    \begin{aligned}
        N_\pm &= \sqrt{(1+\kappa_+^2)(1+\kappa_-^2)}N \pm 2 \rho r_1 r_2 \sqrt{(1+\kappa_+^2)(\kappa_+^2-\kappa_-^2)}~, \\
        N &=  1 - \frac{\kappa_+^2-\kappa_-^2}{1+\kappa_+^2}(1+\rho^2)(1-r_1^2)(1-r_2^2) + \frac{\kappa_+^2-\kappa_-^2}{1+\kappa_-^2}  \rho^2 r_1^2 r_2^2~.
    \end{aligned}
\end{equation}
The fluxes written in terms of the vielbein~\eqref{eq:vielbeinE} are not particularly transparent, and we find it more convenient to write them in terms of the curved indices. The RR one-form vanishes, while the RR 3-form and RR 5-form are given by
\begin{equation}
\label{eq:fluxAll}
    F_3 = dC_2 = d\hat{C}_2 + \tilde{F}_3~, \qquad F_5 = dC_4 = (1+\star) d\hat{C}_{4}~,
\end{equation}
with
\begin{equation}
\begin{aligned}
\tilde{F}_3 &= e^{-\Phi_0}\frac{((1+\kappa_+^2)(1+\kappa_-^2))^{3/2}}{2(N_+ N_-)^{3/2}} \frac{1}{3!}f_{\mu_1 \mu_2 \mu_3} dX^{\mu_1} \wedge dX^{\mu_2} \wedge dX^{\mu_3}~, \\
\hat{C}_2 &= e^{-\Phi_0} \frac{\sqrt{(1+\kappa_+^2)(1+\kappa_-^2)}}{2\sqrt{N_+ N_-}} \frac{1}{2!} c_{\mu_1 \mu_2} d X^{\mu_1} \wedge d X^{\mu_2}~, \\
\hat{C}_4 &= e^{-\Phi_0} \frac{\sqrt{(1+\kappa_+^2)(1+\kappa_-^2)}}{2    \sqrt{N_+ N_-} \,\cphi \, \sphi} \frac{1}{4!}c_{\mu_1 \mu_2 \mu_3 \mu_4} d X^{\mu_1} \wedge dX^{\mu_2} \wedge dX^{\mu_3} \wedge dX^{\mu_4}~, 
\end{aligned}
\end{equation}
and auxiliary functions
\begin{equation}
    \begin{aligned}
        c_{t \psi} &= -N-2 \rho^2 ~, &\qquad f_{\rho r_1 x} &=  -\frac{\sphi}{\cphi} (N - 2 r_2^2)\partial_\rho \partial_{r_1} N~, \\
        c_{\varphi_1 \phi_1} &= \frac{1}{\cphi^2} (N- 2 r_1^2 )~, &\qquad f_{\rho r_2 x} &= \frac{\cphi}{\sphi} (N - 2 r_1^2)\partial_\rho \partial_{r_2} N~,\\
        c_{\varphi_2 \phi_2} &= \frac{1}{\sphi^2} (N-2 r_2^2  )~,  &\qquad f_{r_1 r_2 x} &= \frac{1}{\cphi\sphi} (N + 2 \rho^2)\partial_{r_1} \partial_{r_2} N~,
        \end{aligned}
        \end{equation}
as well as
        \begin{equation}
            \begin{aligned}
        c_{t \varphi_1 \varphi_2 x} &= \kappa_+ \big(\frac{2+2\kappa_-^2}{\kappa_+^2-\kappa_-^2} - \frac{1+2\kappa_-^2}{\kappa_+^2 - \kappa_-^2} N + \frac{2 \kappa_-^2}{1+\kappa_-^2} \rho^2 r_1^2 r_2^2 \big)~, \\
        c_{\psi \phi_1 \phi_2 x} &= \kappa_- \big(\frac{2+2\kappa_+^2}{\kappa_-^2-\kappa_+^2} - \frac{1+2\kappa_+^2}{\kappa_-^2 - \kappa_+^2} (2-N) - \frac{2 \kappa_+^2}{1+\kappa_+^2} (1+\rho^2)(1- r_1^2)(1- r_2^2) \big)~,\\
        c_{t \phi_1 \phi_2 x} &= \kappa_+ \big(\frac{N}{\kappa_+^2-\kappa_-^2} + 2 r_1^2 r_2^2 + \frac{2 \kappa_-^2}{1+\kappa_-^2} \rho^2 r_1^2 r_2^2 \big)~, \\
        c_{\psi \varphi_1 \varphi_2 x} &= \kappa_- \big(\frac{2-N}{\kappa_-^2-\kappa_+^2} + 2 (1-r_1^2)(1-r_2^2) -\frac{2 \kappa_+^2}{1+\kappa_+^2} (1+\rho^2) (1-r_1^2) (1-r_2^2) \big)~, \\
        c_{\psi \varphi_1 \phi_2 x} &= \kappa_+ \big(\frac{N}{\kappa_+^2-\kappa_-^2} - 2 \rho^2 r_2^2 + \frac{2 \kappa_-^2}{1+\kappa_-^2} \rho^2 r_1^2 r_2^2 \big)~, \\
        c_{t \phi_1 \varphi_2 x} &= \kappa_- \big(\frac{2-N}{\kappa_-^2-\kappa_+^2} + 2 (1+\rho^2)(1-r_2^2) -\frac{2 \kappa_+^2}{1+\kappa_+^2} (1+\rho^2) (1-r_1^2) (1-r_2^2) \big)~, \\
        c_{\psi \phi_1 \varphi_2 x} &= \kappa_+ \big(\frac{N}{\kappa_+^2-\kappa_-^2} - 2 \rho^2 r_1^2 + \frac{2 \kappa_-^2}{1+\kappa_-^2} \rho^2 r_1^2 r_2^2 \big)~, \\
        c_{t \varphi_1 \phi_2 x} &= \kappa_- \big(\frac{2-N}{\kappa_-^2-\kappa_+^2} + 2 (1+\rho^2)(1-r_1^2) -\frac{2 \kappa_+^2}{1+\kappa_+^2} (1+\rho^2) (1-r_1^2) (1-r_2^2) \big)~.
    \end{aligned}
\end{equation}
In the undeformed $\kappa_+=\kappa_-=0$ limit, up to a divergent but closed contribution to $\hat{C}_2$ and $\hat{C}_4$, one simply gets $\tilde{F}_3=\hat{C}_4=0$, and
\begin{equation}
\begin{aligned}
    \hat{C}_2 &= e^{-\Phi_0} \frac{1}{2} \left( (-1-2 \rho^2) dt \wedge d\psi + \frac{1}{\cphi^2} (1-2 r_1^2) d\varphi_1 \wedge d\phi_1 + \frac{1}{\sphi^2} (1-2 r_2^2) d\varphi_2 \wedge d\phi_2\right)~, \\
    F_3 &= d \hat{C}_2 = -2e^{- \Phi_0} \left(\rho \, dt \wedge d\psi \wedge d\rho + \frac{1}{\cphi^2} r_1 \, d\varphi_1 \wedge d\phi_1 \wedge d r_1 +\frac{1}{\sphi^2} r_2 \, d\varphi_2 \wedge d\phi_2 \wedge d r_2  \right)~.
    \end{aligned}
\end{equation}

\paragraph{Analytic continuations and different embeddings.} 
The above presents the background for one particular unimodular Drinfel'd-Jimbo R-matrix, namely the one in~\eqref{eq:choiceR}. 
Even when restricting to the fully fermionic Dynkin diagram of $\alg{d}(2,1;\alpha)$, there are still different choices for the Cartan-Weyl basis. 
Therefore, in general, we expect that it is possible to construct different unimodular Drinfel'd-Jimbo R-matrices, perhaps with the same bosonic action (and hence leading to the same metric and B-field), but with a different action on fermionic generators (hence leading to different dilaton and RR fluxes). 
We expect these different supergravity backgrounds to be related by (perhaps complex) field redefinitions. 
For instance, in~\cite{Seibold:2019dvf}, two unimodular Drinfel'd-Jimbo R-matrices on $\alg{psu}(1,1|2)$ were constructed to obtain two different embeddings of the bi-YB deformation of the $\AdS_3 \times \Sp^3 \times \To^4$ superstring into type IIB supergravity. 
Here, instead of explicitly constructing different Drinfel'd-Jimbo R-matrices and extracting their fluxes, we choose to construct the different type IIB supergravity backgrounds through field redefinitions.

The metric and B-field of the bi-YB deformation are left invariant under the analytic continuation
\begin{equation}
\label{eq:ac1}
    \rho \rightarrow i \sqrt{1+\rho^2}~, \qquad r \rightarrow \sqrt{1-r^2}~, \qquad t \leftrightarrow \psi~, \qquad \varphi_j \leftrightarrow \phi_j~, \qquad \kappa_+ \leftrightarrow \kappa_-~.
\end{equation}
Under this transformation the dilaton remains invariant. In fact, one has the transformation rules
\begin{equation}
    F_{\rho} \rightarrow F_{\rho}~, \qquad F_{r_j} \rightarrow F_{r_j}~, \qquad N_+ N_-\rightarrow N_+ N_-~, \qquad N \rightarrow 2-N~.
\end{equation}
One can check that also the fluxes remain invariant under this transformation. This field redefinition does not produce new supergravity embeddings. 

Other analytic continuations that leave the metric invariant are
\begin{align}
\label{eq:ac21}
    &\rho \rightarrow  \sqrt{1+\kappa_-^2}\frac{i \sqrt{1+\rho^2}}{\sqrt{F_\rho}}~, \qquad t \leftrightarrow \psi~,\\
    \label{eq:ac22}
    & r_1 \rightarrow \sqrt{1+\kappa_-^2}\frac{ \sqrt{1-r_1^2}}{\sqrt{F_{r_1}}}~, \qquad \varphi_1 \leftrightarrow \phi_1~, \\
    \label{eq:ac23}
    & r_2 \rightarrow \sqrt{1+\kappa_-^2}\frac{ \sqrt{1-r_2^2}}{\sqrt{F_{r_2}}}~, \qquad \varphi_2 \leftrightarrow \phi_2~.
\end{align}
Contrary to the previously considered analytic continuation, these keep the deformation parameters $\kappa_\pm$ fixed and therefore one can implement the three transformation rules independently from each other, or combine them, giving a total of seven different transformations. The B-field is not left invariant by individual such transformations, but it is preserved up to gauge transformation so that $H_3=dB_2$ is left invariant.
The full background, including the RR fluxes, is not left invariant by any of the transformations~\eqref{eq:ac21}--\eqref{eq:ac23}. It turns out that the above field redefinitions only give rise to one additional supergravity embedding of the metric into type IIB. It has real RR fluxes provided that $F_\rho>0$, and dilaton given by
\begin{equation}
\begin{aligned}
e^{-2\tilde{\Phi}}
&= e^{-2\Phi_0}
   \frac{F_\rho F_{r_1}F_{r_2}}
        {\tilde{N}_+ \tilde{N}_-}~, \\
        \tilde{N}_\pm
&= 1+\kappa_-^2
   -(\kappa_+^2-\kappa_-^2)
    \bigl[\rho^2(r_1^2+r_2^2)+r_1^2 r_2^2\bigr]  \pm 2i\,r_1 r_2
   \sqrt{(\kappa_+^2-\kappa_-^2)(1+\rho^2)F_\rho}~.
\end{aligned}
\end{equation}

\paragraph{Limit to $\AdS_3 \times \Sp^3 \times \To^4$.}
In the limit $\phi \rightarrow 0$ (or $\phi \rightarrow \pi/2$), the radius of one of the two three-spheres is sent to infinity while the other radius goes to one and matches the radius of $\AdS_3$. The background then naively diverges. We can however rescale the fields
\begin{equation}
     \varphi_2 = \sphi \,  x_1~,  \qquad r_2 \cos \phi_2 =  \sphi \, \sqrt{1+\kappa_-^2} x_2~, \qquad  r_2 \sin \phi_2 =  \sphi \, \sqrt{1+\kappa_-^2} x_3~, \qquad x=x_4~,
\end{equation}
and then take the limit $\phi \rightarrow 0$ while keeping the coordinates $(x_1,x_2,x_3)$ finite. Doing so, the metric becomes the one of $\AdS_3 \times \Sp^3 \times \To^4$, namely
\begin{equation}
    ds^2 \rightarrow ds_a^2 + \left. ds_1^2 \right|_{\cphi=1} + dx_1^2 + dx_2^2 + dx_3^2 + dx_4^2~.
\end{equation}
For the dilaton, one has
\begin{equation}
    N_\pm \rightarrow \sqrt{(1+\kappa_+^2)(1+\kappa_-^2)} N_0~, \qquad N \rightarrow N_0~, \qquad N_0 =  1- \frac{\kappa_+^2 - \kappa_-^2}{1+\kappa_+^2} (1+\rho^2)(1-r_1^2)~,
\end{equation}
so that the product $N_+N_-$ becomes a perfect square, with
\begin{equation}
    e^{-2 \Phi} \rightarrow e^{-2 \Phi_0} \frac{F_\rho F_{r_1}}{(1+\kappa_+^2) N_0^2}~.
\end{equation}
The fluxes remain finite in the limit, with $\tilde{F}_3 =0$, two-form
\begin{equation}
\begin{aligned}
    \hat{C}_2 &= -\frac{e^{-\Phi_0}}{N_0} \left( \rho^2 dt \wedge d\psi +  r_1^2 d\varphi_1 \wedge d\phi_1 \right) + \Lambda_2~,
    \end{aligned}
\end{equation}
and four-form
\begin{equation}
\begin{aligned}
    \hat{C}_4 = \frac{e^{-\Phi_0}}{N_0}\big( & \kappa_+ \frac{1+\kappa_-^2}{1+\kappa_+^2} (1+\rho^2)(1-r_1^2) dt \wedge d\varphi_1 \\
    &+ \kappa_- (1+\rho^2) r_1^2 dt \wedge d\phi_1 
    - \kappa_- \rho^2 (1-r_1^2) d\psi \wedge d\varphi_1 \\
    &- \kappa_+ \rho^2 r_1^2 d\psi \wedge d\phi_1 \big)\wedge dx_1 \wedge dx_4  + \Lambda_4~,
\end{aligned}
\end{equation}
with closed forms $d\Lambda_2=0$ and $d\Lambda_4=0$ which do not contribute towards $F_3$ and $F_5$. This reproduces the results of~\cite{Seibold:2019dvf}, up to redefinition of the constant $\Phi_0$ (note that the combination $\mathcal F_n = e^{\Phi} F_n$ is invariant under such a redefinition).

While the metric and B-field remain invariant under~\eqref{eq:ac1}, this is no longer the case of the RR fluxes. This transformation can consequently be used to provide a different embedding into type II, recovering the results of~\cite{Seibold:2019dvf}.

\subsection{The supersymmetric YB deformation}
\label{sec:trig}

The bi-YB deformation generically breaks all the 16 supersymmetries of the $\AdS_3 \times \Sp^3 \times \Sp^3 \times \Sp^1$ superstring. However, in the special case $\kappa=\kappa_+=\kappa_-$ (or $\kappa_+=-\kappa_-$), which corresponds to deforming only the left (or the right) $\alg{d}(2,1;\alpha)$ superalgebra, one retains 8 of the original 16 supersymmetries. This can be seen from the deformed semi-symmetric space sigma model action~\eqref{eq:biYBaction}, which retains a global left-acting $\grp{G}$ symmetry in the unilateral deformation (acting either on the ``left'' copy or the ``right'' copy). Here we shall be interested in the case in which the left $\mathfrak{d}(2,1;\alpha)_L$ symmetries are preserved and the deformation only acts on the right copy. The metric in that limit is given by
\begin{equation}
\begin{aligned}
ds_a^2 &= \frac{1}{1+\kappa^2} \left( -(1+\rho^2) dt^2 + \frac{d\rho^2}{1+\rho^2} + \rho^2 d\psi^2  - \kappa^2 ((1+\rho^2) dt + \rho^2 d\psi)^2\right)~, \\
ds_1^2 &= \frac{1}{\cphi^2 (1+\kappa^2)} \left( (1-r_1^2) d\varphi_1^2 + \frac{dr_1^2}{1-r_1^2} + r_1^2 d\phi_1^2 + \kappa^2 ((1-r_1^2) d\varphi_1 - r_1^2 d\phi_1)^2 \right)~, \\
ds_2^2 &= \frac{1}{\sphi^2 (1+\kappa^2)} \left( (1-r_2^2) d\varphi_2^2 + \frac{dr_2^2}{1-r_2^2} + r_2^2 d\phi_2^2 + \kappa^2 ((1-r_2^2) d\varphi_2 - r_2^2 d\phi_2)^2 \right)~,
\end{aligned}
\end{equation}
with deformation parameter
\begin{equation}
    \kappa = \kappa_+ = -\kappa_- = \frac{\eta_R}{\sqrt{1-\eta_R^2}}~, \qquad \eta_L=0~.
\end{equation}
The undeformed limit of the vielbein defined in~\eqref{eq:vielbeinE} is
\begin{equation}
\begin{aligned}
\left.E^0 \right|_{\kappa_\pm=0} &= \sqrt{1+\rho^2} dt~, &\qquad \left.E^1 \right|_{\kappa_\pm=0} &= \rho d\psi~, &\qquad \left.E^2\right|_{\kappa_\pm=0} &= -\frac{d\rho}{\sqrt{1+\rho^2}}~, \\
\left.E^3 \right|_{\kappa_\pm=0} &= \frac{1}{\cphi}\sqrt{1-r_1^2} d\varphi_1~, &\qquad \left.E^4 \right|_{\kappa_\pm=0} &= -\frac{1}{\cphi}r_1 d\phi_1~, &\qquad \left.E^5\right|_{\kappa_\pm=0} &= \frac{1}{\cphi}\frac{dr_1}{\sqrt{1-r_1^2}}~, \\
\left.E^6 \right|_{\kappa_\pm=0} &=\frac{1}{\sphi}\sqrt{1-r_2^2} d\varphi_2~, &\qquad \left.E^7 \right|_{\kappa_\pm=0} &= -\frac{1}{\sphi}r_2 d\phi_2~, &\qquad \left.E^8\right|_{\kappa_\pm=0} &= \frac{1}{\sphi}\frac{dr_2}{\sqrt{1-r_2^2}}~.
\end{aligned}
\end{equation}
These undeformed vielbein do not have the $\grp{SU}(1,1)$ or $\grp{SU}(2)$ Maurer–Cartan structure. 
In order to write down the fluxes of the supersymmetric deformation in a compact form, we find it convenient to introduce the following vielbein
\begin{equation}
\label{eq:vielbeinMC}
\begin{aligned}
e^0 &=  (1+\rho^2) dt + \rho^2 d\psi~, \\
e^1 &= \frac{1}{\sqrt{1+\kappa^2}} \frac{1}{\sqrt{1+\rho^2}} (\cos(t-\psi) d\rho + \rho (1+\rho^2) \sin(t-\psi) (dt+d\psi))~, \\
e^2 &= \frac{1}{\sqrt{1+\kappa^2}}  \frac{1}{\sqrt{1+\rho^2}}(-\rho (1+\rho^2) \cos(t-\psi) (dt + d\psi) + \sin(t-\psi) d\rho)~, \\
(e^3&, e^4, e^5) = \frac{1}{\cphi} \left. (e^0, -ie^1, -ie^2) \right|_{t \rightarrow \varphi_1, \psi \rightarrow \phi_1, \rho \rightarrow i r_1}~, \\
(e^6&, e^7, e^8) = \frac{1}{\sphi} \left. (e^0, -i e^1, -i e^2)\right|_{t \rightarrow \varphi_2, \psi \rightarrow \phi_2, \rho \rightarrow i r_2}~,
\end{aligned}
\end{equation}
which satisfy the deformed Maurer-Cartan relations
\begin{equation}
d e^0 = - 2 (1+\kappa^2) e^1 \wedge e^2~, \qquad de^1 = -2 e^0 \wedge e^2~, \qquad de^2 = 2 e^0 \wedge e^1~,
\end{equation}
In terms of the vielbein in~\eqref{eq:vielbeinMC}, the RR fluxes can be written
\begin{equation}
\begin{aligned}
\mathcal F_1 &=0~, \qquad \qquad \qquad e^{-2 \Phi} = e^{-2 \Phi_0}  (1+\kappa^2)~, \\
\mathcal F_3 &= -2 \sqrt{1+\kappa^2} (e^{012} + \cphi \, e^{345} + \sphi \, e^{678}) ~, \\
\mathcal F_5 &= -2 \kappa \sqrt{1+\kappa^2} \big(-e^{04578} + e^{12369} + \cphi (e^{04569} - e^{12378})- \sphi (e^{03789} + e^{12456}) \big)~,
\end{aligned}
\end{equation}
with the shorthand notation $e^{a_1,\dots, a_n} = e^{a_1} \wedge \dots \wedge e^{a_n}$.
Let us discuss some of the properties of this background. First of all, in contrast to the bi-YB deformation with $\kappa_+^2 \neq \kappa_-^2$, the metric does not present any singularities and the dilaton does not depend on the target-space fields. Then, the RR fluxes are given by space-time independent constants multiplying a product of vielbein. The one-form vanishes, the three-form is proportional to the linear combination of the three volume form factors on $\AdS_3 \times \Sp^3 \times \Sp^3$, while the self-dual five-form mixes the $\AdS_3$, the two $\Sp^3$ and the $\Sp^1$ sectors.

The vielbein are invariant under global shifts $(t,\psi) \rightarrow (t+\epsilon,\psi+\epsilon)$, and similarly also under $(\varphi_j,\phi_j) \rightarrow (\varphi_j+\epsilon, \phi_j+\epsilon)$ for $j=1$ and $j=2$. They are however not invariant under shifts of global time $t \rightarrow t + \epsilon$, or individual shifts of the angles. Note however that $e^0$, $e^3$, $e^6$ are invariant under shifts of $t, \psi,\varphi_j,\phi_j$, and so are the wedge products $e^{12}$, $e^{45}$ and $e^{78}$. The full background therefore preserves the six $\grp{U}(1)$ directions in $\AdS_3 \times \Sp^3 \times \Sp^3$. It of course also preserves the $\grp{U}(1)$ coming from the $S^1$ direction.

The RR three-form and five-form fluxes satisfy the following identities:
\begin{equation}
\mathcal F_{abc} \mathcal F^{abc}=0~, \qquad \mathcal F_{abcde} \mathcal F^{abcde}=0~, \qquad \mathcal F_{mnklp} \mathcal F^{klp}=0~,
\end{equation}
as well as 
\begin{equation}
\begin{aligned}
&\frac{1}{2!}\mathcal F_{apq} \mathcal F_b{}^{pq} = 4 (1+\kappa^2) \diag(1,-1,-1,\cphi^2,\cphi^2,\cphi^2,\sphi^2,\sphi^2,\sphi^2,0)~, \\
&\frac{1}{4!}\mathcal F_{apqrs} \mathcal F_b{}^{pqrs} = 8 \kappa^2 (1+\kappa^2) \diag(1,1,1,\cphi^2, -\cphi^2,-\cphi^2,\sphi^2,-\sphi^2,-\sphi^2,0)~.
\end{aligned}
\end{equation}
The Ricci tensor is diagonal when written in the tangent-space basis, with only non-vanishing entries given by
\begin{equation}
\begin{aligned}
R_{00} &=  2(1+\kappa^2)^2~, &\qquad R_{11}&=R_{22} = -2(1-\kappa^4)~, \\
R_{33} &= 2(1+\kappa^2)^2 \cphi^2~, &\qquad R_{44}&=R_{55} = 2 (1-\kappa^4) \cphi^2~, \\
R_{66} &= 2(1+\kappa^2)^2 \sphi^2~, &\qquad R_{77}&=R_{88} = 2 (1-\kappa^4) \sphi^2~.
\end{aligned}
\end{equation}
It is then straightforward to check that the type IIB supergravity equations of motion are satisfied. 

In the supersymmetric case, all transformation rules in~\eqref{eq:ac21} -- \eqref{eq:ac23} reduce to the one of~\eqref{eq:ac1} (up to a change of sign $\eta_R \rightarrow -\eta_R$), which we know leaves the background invariant.~\footnote{Because we do the deformation in the right copy, the exchange $\kappa_+ \leftarrow \kappa_-$ changes the sign of the deformation parameter. Had we done the deformation in the left copy, with $\kappa_+=\kappa_-$ no change of sign in $\eta_L$ is needed.} Therefore, in the supersymmetric limit, all Drinfel'd-Jimbo deforming operators associated with the fully fermionic Dynkin diagram lead to the same background (up to signs).

An interesting limit consists in taking the radius of one of the three-spheres to infinity, for instance by sending $\phi \rightarrow 0$. The vielbein $(e^6,e^7,e^8,e^9)$ then become the vielbein of the flat $\To^4$, while the fluxes are
\begin{equation}
\begin{aligned}
\mathcal F_3 = -2 \sqrt{1+\kappa^2} (e^{012} + e^{345})~, \qquad 
\mathcal F_5 = -2 \kappa \sqrt{1+\kappa^2} (e^{045} + e^{123}) \wedge J_2~, \qquad J_2 = e^{69} - e^{78}~.
\end{aligned}
\end{equation}
This is not quite the background found in~\cite{Seibold:2019dvf} but it is related to it by T-duality transformations in the torus directions. More generally, the background fits within the class of integrable supersymmetric  backgrounds constructed in~\cite{Hoare:2022asa}. 

\subsection{The Jordanian deformation}
\label{sec:Jordanian}
Another interesting limit is the Jordanian deformation, which can be obtained through a simultaneous small-deformation and infinite-boost limit
\begin{equation}
\label{eq:Jordanian}
\rho = \frac{r}{\epsilon}~, \qquad t = \epsilon \zeta~, \qquad \psi = \epsilon y~, \qquad \kappa_\pm = \epsilon k_\pm~, \qquad \epsilon \rightarrow 0~,
\end{equation}
with all other coordinates held fixed. The metric, B-field and dilaton then become
\begin{equation}
\label{eq:Jordanian-metric}
\begin{aligned}
ds_\text{J}^2 &= \frac{1}{f} \left( \frac{dr^2}{r^2} + r^2 (-d\zeta^2 + dy^2) - r^4 (k_- d\zeta - k_+ dy)^2 \right) + \frac{ds^2 (S^3)}{\cphi^2}  + \frac{ds^2 (S^3)}{\sphi^2} + dx^2~, \\
B_\text{J} &= \frac{r}{f} (k_+ d\zeta - k_- dy) \wedge dr~, \qquad H_3 =0~, \qquad f=1- \Delta r^2~, \qquad \Delta = k_+^2 - k_-^2~,\\
 e^{-2 \Phi_\text{J}} &= e^{-2 \Phi_0} \frac{f}{P_\text{J}}~, \qquad n = 1-\Delta r^2 (1-r_1^2 - r_2^2)~, \qquad P_\text{J} = n^2 - 4 \Delta r^2 r_1^2 r_2^2  ~.
\end{aligned}
\end{equation}
The deformation only acts on $\AdS_3$, the two three-spheres have undeformed round metric ($ds^2(S^3)$ denotes the metric for a three-sphere with unit radius), and we found it convenient to introduce $\Delta = k_+^2 - k_-^2 = k_L k_R$. The B-field is still closed, leading to a vanishing NSNS three-form. For the RR fluxes, one gets~\eqref{eq:fluxAll} with
\begin{equation}
\begin{aligned}
\hat{C}_2 &= \frac{e^{-\Phi_0}}{2 \sqrt{P_\text{J}}} \left( -2 r^2 d\zeta \wedge dy + \frac{n-2 r_1^2}{\cphi^2} d\varphi_1 \wedge d\phi_1 + \frac{n-2 r_2^2}{\sphi^2} d\varphi_2 \wedge d\phi_2 \right)~, \\
\tilde{F}_3 &= \frac{e^{-\Phi_0} \Delta}{(P_\text{J})^{3/2}} \left(\frac{\cphi}{\sphi} r(n-2 r_1^2) dr \wedge d(r_2^2) -\frac{\sphi}{\cphi} r (n-2 r_2^2) dr \wedge d(r_1^2)  - \frac{r^2 f}{\cphi \sphi} d(r_1^2) \wedge d(r_2^2) \right) \wedge dx~, \\
\hat{C}_4 &= \frac{e^{-\Phi_0}}{2 \cphi \sphi \Delta \sqrt{P_\text{J}}} \Big( (k_+ d\zeta -k_- dy) \wedge ((2-n) d\varphi_1 \wedge d\varphi_2 + n d\phi_1 \wedge d\phi_2) \\
&\qquad \qquad - (k_- d\zeta - k_+ dy) \wedge ((n-2 \Delta r^2 r_2^2) d\varphi_1 \wedge d\phi_2 + (n-2 \Delta r^2 r_1^2) d\phi_1 \wedge d\varphi_2)
\Big) \wedge dx~.
\end{aligned}
\end{equation}

The Jordanian deformation preserves integrability, and in fact belongs to the broader class of homogeneous Yang-Baxter deformations~\cite{vanTongeren:2015soa}. For the Jordanian deformation of the semi-symmetric space sigma model, its action can be written in the form~\eqref{eq:biYBaction}, but with $\bar{\eta}=1$ and $\mathcal R$ solving the homogeneous classical Yang-Baxter equation
\begin{equation}
\label{eq:cYBE}
[\mathcal R X, \mathcal R Y] - \mathcal R([\mathcal R X, Y] + [X, \mathcal R Y])=0~, \qquad \forall X,Y \in \alg{g}~.
\end{equation}
As for the background, also the R-matrix can be obtained from the Drinfel'd-Jimbo one through an infinite boost limit~\cite{vanTongeren:2019dlq}. The above background follows from choosing
\begin{equation}
\diag(\kappa_L R_f,-\kappa_R R_f) \rightarrow \diag(k_L R_{\text{J},+}, -k_R R_{\text{J},-})~,
\end{equation}
where
\begin{equation}
R_{\text{J},\pm} = \lim_{b \rightarrow \infty} 2 e^{-b} \text{Ad}_B R_f \text{Ad}_B^{-1}~, \qquad  B = \exp \left[\pm \frac{b}{2} \left( \{E_1, E_2\} - \{F_1, F_2\} \right) \right]~, \qquad \epsilon = 2 e^{-b}~,
\end{equation}
and we recall that $E_{1,2,3}$ ($F_{1,2,3}$) are the three positive (negative) fermionic simple roots associated with the fully fermionic Dynkin diagram of $\alg{d}(2,1;\alpha)$, and $E_{12} = \{E_1,E_2\}$, $F_{12} = \{F_1, F_2\}$, see also~\ref{app:iso}. 
This leads to an R-matrix $r \in \alg{g} \otimes \alg{g}$, 
\begin{equation}
\begin{aligned}
r_{\text{J},\pm} &= \frac{i}{2} (E_{12} - F_{12}) \wedge (E_{12} +F_{12}\mp H_1 \mp H_2) + i (\mp E_1 + F_2) \wedge (E_2 \mp F_1)~,
\end{aligned}
\end{equation}
from which one gets the linear operators $R_{\text{J},\pm}(X) = \text{STr}_2[r_{\text{J},\pm} (1 \otimes X)]$. Both branches satisfy the classical YB equation~\eqref{eq:cYBE}.
The Jordanian R-matrix has the bosonic action
\begin{equation}
\begin{aligned}
R_{\text{J},\pm}(H_1) &= R_{\text{J},\pm}(H_2) = \mp 
\frac{i}{2} ( E_{12} - F_{12})~, \qquad R_{\text{J},\pm}(H_3) = \pm \frac{i}{2} (E_{12}-F_{12})~, \\
R_{\text{J},\pm} (E_{12}) &= -i E_{12} \pm \frac{i}{2} (H_1 + H_2)~, \qquad
R_{\text{J},\pm}(F_{12}) = i F_{12} \mp \frac{i}{2} (H_1+H_2)~, \\
R_{\text{J},\pm}(E_{13}) &= R_{\text{J},\pm}(F_{13}) = R_{\text{J},\pm}(E_{23}) = R_{\text{J},\pm}(F_{23}) = 0~,
\end{aligned}
\end{equation}
and is supplemented by a fermionic tail to ensure unimodularity and hence a background that solves the supergravity equations of motion. 

The Jordanian background again simplifies considerably in the unilateral deformation, for which $k_+=-k_-=k$ (when deforming only the right copy) and therefore $\Delta=0$. The metric then simply becomes the one of $\text{Sch}_3 \times \Sp^3 \times \Sp^3 \times \Sp^1$, where $\text{Sch}_3$ denotes $3d$ Schr\"odinger space-time~\cite{Israel:2004vv,Kawaguchi:2013lba}, and the dilaton becomes trivial,
\begin{equation}
\begin{aligned}
ds^2_\text{J} &= \frac{dr^2}{r^2} + r^2 (-d\zeta^2 + dy^2) - k^2 r^4  (d\zeta+dy)^2 + \frac{ds^2 (S^3)}{\cphi^2}  + \frac{ds^2 (S^3)}{\sphi^2}  + dx^2~, \\
H_3 &=0~, \qquad \Phi=\Phi_0~.
\end{aligned}
\end{equation}
The RR three-form is the undeformed one. For the RR five-form, we find it convenient to introduce the Hopf one-forms $\sigma_j = (1-r_j^2) d\varphi_j - r_j^2 d\phi_j$. After removing a divergent but closed contribution to the RR four-form potential, its limit together with the corresponding RR five-form flux are then given by
\begin{equation}
\begin{aligned}
F_3 &= -2 e^{-\Phi_0} \left( r d\zeta \wedge dy \wedge dr + \frac{r_1}{\cphi^2} d\varphi_1 \wedge d\phi_1 \wedge dr_1 + \frac{r_2}{\sphi^2} d\varphi_2 \wedge d\phi_2 \wedge dr_2 \right)~, \\
\hat{C}_4 &= \frac{e^{-\Phi_0} k r^2}{\cphi \sphi} (d\zeta +dy) \wedge \sigma_1 \wedge \sigma_2 \wedge dx~, \qquad F_5 = (1+\star) d \hat{C}_4~.
\end{aligned}
\end{equation}

As for the unilateral DJ deformation, also the unilateral Jordanian deformation can conveniently be written in terms of vielbein. The sphere vielbein simply become the ones of the undeformed spheres. However, in the limit~\eqref{eq:Jordanian}, the vielbein $e^0$ and $e^2$ of~\eqref{eq:vielbeinMC} diverge. It is convenient to define
\begin{equation}
\tilde{e}^+ = \lim_{\epsilon \rightarrow 0} \frac{\epsilon}{2} (e^0 - e^2)~, \qquad \tilde{e}^- = \lim_{\epsilon \rightarrow 0} \frac{1}{\epsilon} (e^0 + e^2)~, \qquad \tilde{e}^1 = \lim_{\epsilon \rightarrow 0} e^1~, \qquad  \tilde{e}^{j} = \lim_{\epsilon \rightarrow 0} e^{j}~, \qquad j=3,\dots,9~.
\end{equation}
These combinations remain finite in that limit. With $U = \zeta+y$ and $V=\zeta-y$, the vielbein become
\begin{equation}
\tilde{e}^+ = r^2 dU~, \qquad \tilde{e}^- = \frac{1}{2} dV + V \frac{dr}{r} + \frac{1}{2} r^2  (V^2 + k^2)dU~, \qquad \tilde{e}^1 = \frac{dr}{r} + V r^2 dU~,
\end{equation}
while the fluxes are
\begin{equation}
\begin{aligned}
\mathcal F_3 &= -2(\tilde{e}^{+1-} + \cphi \, \tilde{e}^{345} + \sphi \, \tilde{e}^{678})~, \\
\mathcal F_5 &= -2 k \, \tilde{e}^+ \wedge ((\tilde{e}^{1369}-\tilde{e}^{4578}) + \cphi( \tilde{e}^{4569} - \tilde{e}^{1378}) - \sphi (\tilde{e}^{3789} + \tilde{e}^{1456}))~.
\end{aligned}
\end{equation}

Finally, let us mention that homogeneous Yang-Baxter deformations also include TsT transformations. These can be implemented at the level of the supergravity background through a T-duality in one of the isometric directions $\xi_1 \rightarrow \tilde{\xi}_1$ (which sends a type IIB background to a type IIA background), a shift of the second isometric direction $\xi_2 \rightarrow  \xi_2 + \gamma \tilde{\xi}_1$, and finally another T-duality in $\tilde{\xi}_1 \rightarrow \xi_1$, to land back on a type IIB background. The theory then depends on one deformation parameter $\gamma$. At the level of the semi-symmetric space sigma-model this action can be constructed using an abelian r-matrix $r_\text{TsT} = t_1 \wedge t_2$ where $t_{1,2}$ are the two commuting $U(1)$ generators. In the presence of more than two $U(1)$s one can construct several, not necessarily commuting  TsT transformations, characterised by an r-matrix solving the homogeneous Yang-Baxter equations. TsT transformations of the $AdS_3 \times S^3 \times S^3 \times S^1$ supergravity background which only involve $U(1)$s belonging to the right copy of $\mathfrak{d}(2,1;\alpha)$ have been constructed in~\cite{Seibold:2025fnu}. The TsT-deformed backgrounds preserve eight supersymmetries, but in contrast to the inhomogeneous YB deformation and the Jordanian deformation discussed in this paper, they involve a mixture of NSNS and RR fluxes.

\section{The Elliptic deformation}
\label{sec:elliptic}
Having gained some insights from the bi-YB deformation and its supersymmetric trigonometric limit, let us turn to the elliptic deformation. 

\subsection{The integrable elliptic deformation of the bosonic geometry}
Let us briefly recall the definition of the elliptic deformation of the PCM on the compact group manifold $\grp{SU}(2)$~\cite{Cherednik:1981df}. Its action is given by
\begin{equation}
\label{eq:ellipticPCM}
S = \int d\tau d\sigma \, \Tr(J_+ , \mathcal O J_-)~, \qquad J_\pm = g^{-1} \partial_\pm g~, \qquad g \in \grp{G}~, \qquad \sigma^\pm = \frac{1}{2} (\tau \pm \sigma)~,
\end{equation}
where $\Tr(\cdot,\cdot)$ denotes the ad-invariant bilinear form on $\alg{su}(2)$, and the deforming operator $\mathcal O : \alg{su}(2) \rightarrow \alg{su}(2)$ has a diagonal action on the three generators $\{T_3,T_4, T_5\}$ of $\alg{su}(2)$:
\begin{equation}
\mathcal O(T_3) = \alpha_3 T_3~, \qquad \mathcal O(T_4) = \alpha_4 T_4~, \qquad \mathcal O(T_5) = \alpha_5 T_5~.
\end{equation}
This model is classically integrable, the equations of motion for the group-valued field $g$ can be recast into a flatness condition for a spectrally-dependent Lax connection.
The $\alpha_a >0$ are the three deformation parameters. We normalise the generators so that
\begin{equation}
\Tr(T_a,T_b) = \delta_{ab} ~, \qquad [T_a,T_b] = -2\epsilon_{abc} T_c~.
\end{equation}
Defining the undeformed and deformed vielbein
\begin{equation}
\mathsf{e}^a = \Tr( T_a , g^{-1} d g)~, \qquad e^a = \sqrt{\alpha_a} \mathsf{e}^a~, 
\end{equation}
the elliptically-deformed metric is given by
\begin{equation}
ds^2 = (e^3)^2 + (e^4)^2 + (e^5)^2 = \alpha_3 (\mathsf{e}^3)^2 + \alpha_4 (\mathsf{e}^4)^2 + \alpha_5 (\mathsf{e}^5)^2 ~. 
\end{equation}
The Riemann tensor has only 6 independent components, given by (in deformed flat indices, $R_{mnkl} = e_m^a e_n^b e_k^c e_l^d R_{abcd}$)
\begin{equation}
\begin{aligned}
    R_{3434} &= \frac{\alpha_3^2 +\alpha_4^2 -3 \alpha_5^2 -2 \alpha_3 \alpha_4 +2 \alpha_3 \alpha_5 + 2 \alpha_4 \alpha_5}{\alpha_3 \alpha_4 \alpha_5}~, \qquad R_{3435}=R_{3445}=0~, \\
    R_{3535} &= \frac{\alpha_3^2 +\alpha_5^2 -3 \alpha_4^2 -2 \alpha_3 \alpha_5 +2 \alpha_4 \alpha_5 + 2 \alpha_3 \alpha_4}{\alpha_3 \alpha_4 \alpha_5}~, \qquad R_{3545}=0~, \\
    R_{4545} &= \frac{\alpha_4^2 +\alpha_5^2 -3 \alpha_3^2 -2 \alpha_4 \alpha_5 +2 \alpha_3 \alpha_4 + 2 \alpha_3 \alpha_5}{\alpha_3 \alpha_4 \alpha_5}~.
    \end{aligned}
\end{equation}
The Ricci tensor $R_{ab} = R^c{}_{acb}$ is diagonal in the tangent indices  and reads
\begin{equation}
\begin{aligned}
    R_{33} = 2 \frac{\alpha_3^2-(\alpha_4-\alpha_5)^2 }{\alpha_3 \alpha_4 \alpha_5}~, \qquad 
    R_{44} = 2 \frac{\alpha_4^2-(\alpha_3-\alpha_5)^2 }{\alpha_3 \alpha_4 \alpha_5}~, \qquad
    R_{55} = 2 \frac{\alpha_5^2-(\alpha_3-\alpha_4)^2 }{\alpha_3 \alpha_4 \alpha_5}~.
\end{aligned}
\end{equation}
Finally, the Ricci scalar is
\begin{equation}
    R = R^a{}_a = -2\frac{\alpha_3^2 +\alpha_4^2 + \alpha_5^2 -2\alpha_4 \alpha_5 -2\alpha_3 \alpha_5-2 \alpha_3 \alpha_4}{\alpha_3 \alpha_4 \alpha_5}~.
\end{equation}
We also define a similar elliptic deformation on a second copy of $\alg{su}(2)$, with generators $\{T_6,T_7,T_8\}$ and deformation parameters $\alpha_{6,7,8}$.
The elliptic deformation can be extended to $\grp{SU}(1,1)$ by analytic continuation, and also to the principal chiral model on $\grp{SL}(N)$~\cite{Lacroix:2023qlz}. 
For the non-compact group manifold $\grp{SU}(1,1)$, due to the non-trivial signature, one can take two different trigonometric limits. Calling $\{T_0,T_1,T_2\}$ the three generators of $\alg{su}(1,1)$, with $T_0$ denoting the compact generator, and an action of the deforming operator 
\begin{equation}
\mathcal O(T_0) = \alpha_0 T_0~, \qquad \mathcal O(T_1) = \alpha_1 T_1~, \qquad \mathcal O(T_2) = \alpha_2 T_2~,
\end{equation}
the case $\alpha_1=\alpha_2 \neq \alpha_0$ corresponds to the time-like trigonometric limit (the deformation is along a time-like direction), while the cases $\alpha_0=\alpha_1 \neq \alpha_2$ or $\alpha_0 =\alpha_2 \neq \alpha_1$ (these are equivalent, they can be rotated into each other) correspond to the space-like trigonometric limit (the deformation is along a space-like direction)

Putting these building blocks together, the action of the elliptic $\AdS_3 \times \Sp^3 \times \Sp^3$ (bosonic) string can then be written
\begin{equation}
S = \int d\tau d\sigma \STr[J_+ \mathcal O J_-]~, \qquad g = g_{\AdS_3} \oplus g_{\Sp^3} \oplus g_{\Sp^3}~.
\end{equation}
Also adding the flat $S^1$ direction with vielbein $e^9=dx$ and $\alpha_9=1$, the metric is given by
\begin{equation}
ds^2 = - (e^0)^2 + \sum_{j=1}^9 (e^j)^2 = -\alpha_0 (\mathsf{e}^0)^2 + \sum_{j=1}^9 \alpha_j (\mathsf{e}^j)^2 ~. 
\end{equation}

\paragraph{Trigonometric limits and relation to the YB deformation.}

The bosonic truncation of the bi-YB deformation with $\eta_L=0$, is given by
\begin{equation}
    S_{0,\eta_R} =   -\frac{T}{2} \int d^2 \sigma \, (\gamma^{\alpha \beta}+\epsilon^{\alpha \beta}) \STr[g^{-1} \partial_\alpha g P^{(2)} \frac{1}{1-\diag(0,\kappa_R) \mathcal R_g P^{(2)}} g^{-1} \partial_\beta g]~.
\end{equation}
This is a deformation of the symmetric space sigma model on $\grp{G} \times \grp{G}/\grp{G}$. The right-acting $\grp{G}$ gauge symmetry can be used to bring the element $g \in \grp{G} \times \grp{G}$ in the form $g = (g_L,1)$. One then has
\begin{equation}
    P^{(2)} g^{-1} d g = \frac{1}{2} \text{diag}(g_L^{-1} d g_L, - g_L^{-1} d g_L)~, \qquad \diag(0,\kappa_R) \mathcal R_g = \diag(0,\kappa_R R)~,
\end{equation}
and the action reduces to 
\begin{equation}
S_{0,\eta_R} = -\frac{T}{4} \int d^2 \sigma (\gamma^{\alpha \beta}+\epsilon^{\alpha \beta}) \STr[ g_L^{-1} \partial_\alpha g_L \frac{1}{1-\kappa_\text{PCM} R} g_L^{-1} \partial_\beta g_L]~, \qquad \kappa_\text{PCM} = \frac{\kappa_R}{2} = \frac{\eta_R}{\sqrt{1-\eta_R^2}}~.
\end{equation}
The Drinfel'd-Jimbo R-matrix is
\begin{equation}
    R(T_{0,3,6})=0~, \qquad R(T_{1,4,7}) = - T_{2,5,8}~, \qquad R(T_{2,5,8}) = T_{1,4,7}~.
\end{equation}
Therefore we have that
\begin{equation}
\begin{aligned}
    \frac{1}{1-\kappa_\text{PCM} R} &= \mathcal O_S + \mathcal O_A~,\\
    \mathcal O_S (T_{0,3,6}) &= T_{0,3,6}~, \qquad \mathcal O_S(T_{1,4,7})=\frac{1}{1+\kappa_\text{PCM}^2} T_{1,4,7}~, \qquad \mathcal O_S(T_{2,5,8}) = \frac{1}{1+\kappa_\text{PCM}^2} T_{2,5,8}~.
    \end{aligned}
\end{equation}
The operator $\mathcal O_S$ generates the trigonometric deformation, while the antisymmetric operator $\mathcal O_A$ generates a closed B-field. The (bosonic) unilateral YB deformation is equivalent to the trigonometric deformation up to total derivative terms.

\paragraph{Parametrisations.} 
To obtain the background in terms of target-space fields, it is useful to choose a specific parametrisation for the group element $g \in \grp{G}$.
For instance, one can choose the parametrisation
\begin{equation}
g = e^{\frac{i}{2} \psi_L \sigma_3} e^{\text{arcsinh} \rho \, \sigma_1} e^{\frac{i}{2} \psi_R \sigma_3} \oplus  e^{\frac{i}{2} \varphi_{1L} \sigma_3} e^{i \arcsin r_1 \, \sigma_1} e^{\frac{i}{2} \varphi_{1 R} \sigma_3} \oplus e^{\frac{i}{2} \varphi_{2L} \sigma_3} e^{i \arcsin r_2 \, \sigma_1} e^{\frac{i}{2} \varphi_{2R} \sigma_3}~,
\end{equation}
which leads to the vielbein~\eqref{eq:vielbeinMC}.
Another useful parametrisation is
\begin{equation}
g = e^{i T \sigma_3} e^{U \sigma_1} e^{V \sigma_2} \oplus e^{i \Phi_1 \sigma_3} e^{i X_1 \sigma_1} e^{i Y_1 \sigma_2} \oplus e^{i \Phi_2 \sigma_3} e^{i X_2 \sigma_1} e^{i Y_2 \sigma_2}~,
\end{equation}
which leads to the vielbein
\begin{equation}
\begin{aligned}
e^0 &=  \sqrt{\alpha_0} (\cosh(2U) \cosh(2 V) dT + \sinh(2 V) dU)~, \\
e^1 &= \sqrt{\alpha_1}  (\cosh(2 U) \sinh(2 V) dT + \cosh(2 V) dU)~,\\
e^2 &= \sqrt{\alpha_2} (dV - \sinh(2 U) dT)~,\\
e^{3} &=  \frac{\sqrt{\alpha_3}}{c \phi} (\cos(2 X_{1}) \cos(2 Y_{1}) d\Phi_{1} - \sin(2 Y_{1}) dX_{1})~, \\
e^{4} &= \frac{\sqrt{\alpha_4}}{c \phi} (\cos(2 X_{1}) \sin(2 Y_{1}) d\Phi_{1} +\cos(2 Y_{1}) dX_{1})~, \\
e^{5} &= \frac{\sqrt{\alpha_5}}{c \phi} (d Y_{1} - \sin(2 X_{1}) d\Phi_{1})~, \\
e^{6} &= \frac{\sqrt{\alpha_6}}{\sphi} (\cos(2 X_{2}) \cos(2 Y_{2}) d\Phi_{2} - \sin(2 Y_{2}) dX_{2})~, \\
e^{7} &= \frac{\sqrt{\alpha_7}}{s \phi} (\cos(2 X_{2}) \sin(2 Y_{2}) d\Phi_{2} +\cos(2 Y_{2}) dX_{2}) ~,\\
e^{8} &= \frac{\sqrt{\alpha_8}}{s \phi} (d Y_{2} - \sin(2 X_{2}) d\Phi_{2})~.
\end{aligned}
\end{equation}
In this parametrisation, $T$ and $\Phi_{1,2}$ are commuting isometries, where $T$ is time-like and $\Phi_{1,2}$ are space-like.~\footnote{The metric is such that $g_{TT} = -\alpha_0 +(\alpha_2-\alpha_0) \sinh^2(2 U) + (\alpha_1-\alpha_0) \cosh^2(2 U) \sinh^2 (2 V)$, which is negative for all $U,V$ provided that $\alpha_0 \geq \text{max}(\alpha_1,\alpha_2)$. This is precisely the condition~\eqref{eq:bound} which ensures that the geometry allows for a supergravity embedding with real fluxes.} This parametrisation is particularly useful for defining light-cone coordinates, fixing uniform light-cone gauge and computing the worldsheet S-matrix for the fluctuations $U,V,X_{1,2}, Y_{1,2}$.

Let us denote 
\begin{equation}
    a,b,c,\dots \in \{0,1,2\}~, \qquad \alpha,\beta,\gamma,\dots \in \{3,4,5\}, \qquad \dot{\alpha}, \dot{\beta}, \dot{\gamma}, \dots \in \{6,7,8\}~.
\end{equation}
The vielbein satisfy the deformed Maurer-Cartan relations
\begin{equation}
\begin{aligned}
\label{eq:extder}
 de^a &= \frac{\sqrt{\alpha_a}}{\sqrt{\alpha_b}\sqrt{\alpha_c}} \epsilon^a{}_{bc} e^b \wedge e^c~, \\
d e^\alpha &= \cphi \, \frac{\sqrt{\alpha_{\alpha}}}{\sqrt{\alpha_{\beta}}\sqrt{\alpha_{\gamma}}} \epsilon^\alpha{}_{\beta \gamma} e^\beta \wedge e^\gamma~, \\
d e^{\dot{\alpha}} &= \sphi \, \frac{\sqrt{\alpha_{\dot{\alpha}}}}{\sqrt{\alpha_{\dot{\beta}}}\sqrt{\alpha_{\dot{\gamma}}}} \epsilon^{\dot{\alpha}}{}_{\dot{\beta}\dot{\gamma}} e^{\dot{\beta}} \wedge e^{\dot{\gamma}}~,
\end{aligned}
\end{equation}
where indices are raised and lowered with the Minkowski metric, and the antisymmetric tensor is normalised such that $\epsilon_{012}=\epsilon_{345}=\epsilon_{678}=+1$.

\subsection{Embedding into type IIB supergravity}
There is currently no known integrable elliptic deformation of the semi-symmetric space sigma model action~\eqref{eq:SSSSM} from which one could extract the RR fluxes in a systematic way, as we did for the YB deformation. In order to define the elliptic $\AdS_3 \times \Sp^3 \times \Sp^3 \times \Sp^1$ superstring, we will start from the known integrable bosonic action~\eqref{eq:ellipticPCM} and embed the elliptically-deformed metric into supergravity. Another guiding principle is that the background we are seeking should reduce to the supersymmetric YB deformation in the time-like trigonometric limit. 

Let us start with the following Ansatz for the dilaton and fluxes:
\begin{equation}
\begin{aligned}
\Phi &= \Phi_0~, \qquad H_3=0~,  \qquad \mathcal F_1=0~,  \qquad
\mathcal F_3 = x_{abc} e^{abc} ~, \qquad 
\mathcal F_5 = x_{abcde} e^{abcde}~,
\end{aligned}
\end{equation}
where $x_{abc}$ and $x_{abcde}$ are the deformation parameters. 
The RR fluxes are given by wedge products of vielbein with constant coefficients, and the supergravity equations of motion together with the self-duality condition of the five-form flux reduce to
\begin{equation}
\label{eq:sugrasimp}
\begin{aligned}
&R=0~,  \qquad R_{mn} - \frac{1}{4} \mathcal F_{mpq} \mathcal F_n{}^{pq} - \frac{1}{4 \times 4!} \mathcal F_{m pqrs} \mathcal F_{n}{}^{pqrs}+ \frac{1}{24} G_{mn} \mathcal F_{kpq} \mathcal F^{kpq} = 0~, \\
&\mathcal F_{mnklp} \mathcal F^{klp}=0~, \qquad d\mathcal F_3=d\mathcal F_5=0~, \qquad d \star \mathcal F_3 =0~, \qquad \star \mathcal F_5 = \mathcal F_5~.
\end{aligned}
\end{equation}
The vanishing of the Ricci scalar can be ensured by considering deformations that treat the $\AdS_3$ and the two $\Sp^3$ factors on an equal footing, \begin{equation}
\label{eq:samedef}
\alpha_0 = \alpha_3 =\alpha_6~, \qquad  \alpha_1=\alpha_4=\alpha_7~,  \qquad  \alpha_2 = \alpha_5=\alpha_8~.
\end{equation}
The equations $d\mathcal F_5=0$ and $\star \mathcal F_5 = \mathcal F_5$ then impose that
\begin{equation}
    \mathcal F_5 = x_1 f^{(1)} + x_2 f^{(2)} + x_3 f^{(3)}~,
\end{equation}
with auxiliary forms
\begin{equation}
\begin{aligned}
f^{(1)}  &= -\frac{\sqrt{\alpha_0}\sqrt{\alpha_2}}{\sqrt{\alpha_1}} d(e^{1479} +\cphi \, e^{1468} + \sphi \, e^{1357}) \\
&=2\big(e^{02479} - e^{13568} + \cphi (e^{02468} - e^{13579}) + \sphi (e^{02357} + e^{14689})\big)~, \\
f^{(2)}  &= -\frac{{\sqrt{\alpha_1}\sqrt{\alpha_2}} }{\sqrt{\alpha_0}} d(e^{0369} - \cphi  \, e^{0378} -\sphi \,e^{0456}) \\
&= - 2\big(e^{04578}-e^{12369} - \cphi (e^{04569}-e^{12378})+\sphi(e^{03789}+e^{12456})\big)~, \\
f^{(3)} &=  -\frac{\sqrt{\alpha_0}\sqrt{\alpha_1}}{\sqrt{\alpha_2}} d(e^{2589} -\cphi \, e^{2567} - \sphi \, e^{2348}) \\
&=-2\big(e^{01589} + e^{23467} - \cphi (e^{01567} + e^{23489}) - \sphi (e^{01348} - e^{25679})\big)~. \\
\end{aligned}
\end{equation}
These auxiliary fluxes satisfy the orthogonality conditions
\begin{equation}
    (f^{(j)})_{mpqrs} (f^{(k)})^{mpqrs}=0~, \qquad j,k=1,2,3~,
\end{equation}
which is a direct consequence of their self-duality.
Taking the trace of the second equation in~\eqref{eq:sugrasimp} then imposes
\begin{equation}
    \mathcal F_{mpq} \mathcal F^{mpq}=0~.
\end{equation}
For generic deformation parameters $\alpha_0$, $\alpha_1$, $\alpha_2$ and angle $\phi$, the only three-form that is such that $d\mathcal F_3= d\star \mathcal F_3=0$, and obeys $\mathcal F_{mpq} \mathcal F^{mpq}=0$, is
\begin{equation}
\label{eq:threeform}
    \mathcal F_3 = x_4 f^{(4)}~, \qquad f^{(4)} = 2(e^{012} + \cphi' e^{345} + \sphi' e^{678})~,
\end{equation}
where $\phi'$ is not necessarily equal to $\phi$.
This three-form is orthogonal to all three auxiliary five-forms, $f^{(j)}_{mnklp}\mathcal F^{klp}=0$ for all $j=1,2,3$.
The supergravity equation involving the Ricci tensor is then satisfied as long as one also imposes $(\cphi')^2 = (\cphi)^2$, $(\sphi')^2 = \sphi^2$ (which are solved in particular by $\phi'=\phi$, which is the choice of sign we will choose in the rest of the paper), and the following constraints on the deformation parameters:
\begin{equation}
\label{eq:sugra}
\begin{aligned}
\frac{\alpha_1+\alpha_2-\alpha_0}{\alpha_1 \alpha_2} &= (x_4)^2 - (x_2)^2~, \\ \frac{\alpha_0+\alpha_2-\alpha_1}{\alpha_0 \alpha_2} &= (x_4)^2 + (x_1)^2~, \\ \frac{\alpha_0+\alpha_1-\alpha_2}{\alpha_0 \alpha_1} &= (x_4)^2 + (x_3)^2~.
\end{aligned}
\end{equation}
For generic deformation parameters there are three equations for four unknowns, so there will be one free parameter, which we can take to be $x_4$. The reality of the fluxes imposes that
\begin{equation}
\label{eq:range}
\max\left(0, \frac{\alpha_1+\alpha_2-\alpha_0}{\alpha_1 \alpha_2}\right) \leq x_4^2 \leq \min\left(\frac{\alpha_0+\alpha_2-\alpha_1}{\alpha_0 \alpha_2} ,\frac{\alpha_0+\alpha_1-\alpha_2}{\alpha_0 \alpha_1} \right)~,
\end{equation}
and the interval is nonempty when
\begin{equation}
\label{eq:bound}
    \alpha_0 \geq \alpha_1~, \qquad \alpha_0 \geq \alpha_2~.
\end{equation}
The elliptic supergravity background features both RR 3-form and 5-form fluxes when $x_4 \neq 0$, and only a RR 5-form when $x_4=0$. In that case, the background is fully fixed in terms of the three geometric deformation parameters, with
\begin{equation}
x_1^2 = \frac{\alpha_0 + \alpha_2 - \alpha_1}{\alpha_0 \alpha_2}~, \qquad x_2^2 = \frac{\alpha_0 - \alpha_1 - \alpha_2}{\alpha_1 \alpha_2}~, \qquad x_3^2 = \frac{\alpha_0 + \alpha_1 - \alpha_2}{\alpha_0 \alpha_1}~, \qquad  x_4 = 0~,
\end{equation}
and reality of the fluxes imposes $\alpha_0 \geq \alpha_1 + \alpha_2$. 

At this point let us mention what we mean by generic deformation parameters $\alpha_0, \alpha_1,\alpha_2$ and angle $\phi$. Defining the sets
\begin{equation}
    \mathcal I_c = \{ (i,j) \in \{0,1,2\}^2 \, | \, \alpha_i = \cphi \alpha_j \}~, \qquad \mathcal I_s = \{ (i,j) \in \{0,1,2\}^2 \, | \, \alpha_i = \sphi \alpha_j \}~,
\end{equation}
these are generically empty. However, if they are not, then the most general three-form that satisfies $d \mathcal F_3 = d\star \mathcal F_3=0$ and $\mathcal F_{abc} \mathcal F^{abc} =0$ is
\begin{equation}
    \mathcal F_3 = x_4 f^{(4)} + \sum_{(i,j) \in \mathcal I_c} u_{ij} d(e^i \wedge e^{j+3}) +   \sum_{(i,j) \in \mathcal I_s} v_{ij} d(e^i \wedge e^{j+6})~.
\end{equation}
Similarly, defining the set
\begin{equation}
    \mathcal I_5 = \{(i,j,k) \in \{0,1,2\}^3 | \alpha_i^2 = \cphi^2 \alpha_j^2 + \sphi^2 \alpha_k^2 \}~,
\end{equation}
then the most general closed and self-dual five-form is
\begin{equation}
    \mathcal F_5 = x_1 f^{(1)} + x_2 f^{(2)} + x_3 f^{(3)} + \sum_{(i,j,k) \in \mathcal I_5} z_{ijk} (1+\star) d(e^i \wedge e^{3+j} \wedge e^{6+k} \wedge e^9)~,
\end{equation}
where the sum excludes the cases $i=j=k$, already captured by the $f^{(1,2,3)}$.
Let us note that the special case $\alpha=-\frac{1}{2}$ which corresponds to $\cphi^2 = \sphi^2 = \frac{1}{2}$ generically does not lead to additional choices for the RR fluxes. On the other hand, the special cases $\alpha=-1$ and $\alpha=0$ do. In the rest of this paper we will not consider these special cases. 
\paragraph{Limits.} 
Let us consider some interesting limits of the elliptic background. 
\begin{itemize}
\item In the time-like trigonometric limit
\begin{equation}
\alpha_1=\alpha_2=\frac{1}{1+\kappa^2}~, \qquad \alpha_0=1~,
\end{equation}
the supergravity constraints reduce to 
\begin{equation}
(x_2)^2 = (x_4)^2 - 1 +\kappa^4~, \qquad (x_1)^2 = (x_3)^2= 1+\kappa^2 - (x_4)^2~,
\end{equation}
and reality imposes that $\kappa \in \mathbb{R}$ and $\text{max}(0,1-\kappa^4) \leq  (x_4)^2 \leq 1+\kappa^2 $. The trigonometric limit therefore produces a family of backgrounds.
The limiting case $(x_4)^2 = 1+\kappa^2$ then gives $x_1=x_3=0$ and $(x_2)^2 = \kappa^2 (1+\kappa^2)$, which is precisely the background we obtain from the supersymmetric YB deformation. The case $x_4=0$, which exists provided that $\kappa^2 \geq 1$, corresponds to a background that is only supported by a RR five-form flux with $(x_1)^2 = (x_3)^2 = 1+\kappa^2$ and $(x_2)^2 = \kappa^4 -1$. Finally, the last limiting case with $(x_4)^2 = 1-\kappa^4$, which exists provided that $\kappa^2 \leq 1$, leads to $x_2 =0 $ and $(x_1)^2 =(x_3)^2 = \kappa^2(1+\kappa^2)$.
\item In the space-like trigonometric limit with
\begin{equation}
\alpha_0 = \alpha_1 = \frac{1}{1-\kappa^2}~, \qquad \alpha_2 = 1~, \qquad 0 \leq \kappa^2 <1~,
\end{equation}
the supergravity constraints directly reduce to
\begin{equation}
\label{eq:SUGRA constraints space-like trig}
\qquad (x_4)^2 = 1-\kappa^2~, \qquad (x_3)^2 = \kappa^2(1-\kappa^2)~, \qquad x_1=x_2=0~.
\end{equation}
There is no more free parameter in the RR fluxes. The singular limit $\kappa \rightarrow 1$ gives the $AdS_2 \times S^2 \times S^2 \times T^4$ supergravity background (after an appropriate rescaling of the coordinates)~\cite{Boonstra:1998yu}, which is integrable~\cite{Wulff:2014kja} and preserves 8 supersymmetries. To see this, it is convenient to take $\alpha_0=\alpha_1=L^2$ and $\alpha_2 = L^2 \varepsilon$, with RR parameters $x_3=L^{-1}\sqrt{1-\epsilon}$ and $x_4 = L^{-1}$. Rescale the coordinates $V \rightarrow V/\sqrt{\varepsilon}$ and $Y_j \rightarrow Y_j/\sqrt{\varepsilon}$, taking the limit $\varepsilon \rightarrow 0$, while keeping $L$ fixed, the metric then becomes the one of $AdS_2 \times S^2 \times S^2 \times \mathbb{R}^4$, with the $AdS_2$ factor having radius $R_0 = \frac{L}{2}$ and two spheres having radii $R_1 = \frac{L}{2\cphi}$ and $R_2 = \frac{L}{2 \sphi}$. Taking the same contraction limit on the fluxes, the RR 3-form and RR 5-form fluxes remain finite, with 
\begin{equation}
\begin{aligned}
\mathcal F_3 &=\frac{2}{L} \left( e^{01} \wedge e^2 + \cphi \, e^{34} \wedge e^5 + \sphi \, e^{67} \wedge e^8 \right)~, \\
\mathcal F_5 &=-\frac{2}{L} (1+\star)\left( e^{01} \wedge e^{589} - \cphi\, e^{34} \wedge e^{289} + \sphi \, e^{67} \wedge e^{259} \right)~,
\end{aligned}
\end{equation}
where $e^{01} = \text{Vol}(AdS_2)$, $e^{34}=\text{Vol}(S^2_1)$, $e^{67}=\text{Vol}(S^2_2)$, and $e^{2,5,8,9}$ become the four flat directions.
Similar contraction limits, interpolating between integrable theories, were discussed in~\cite{Seibold:2025fnu} and~\cite{Hoare:2025rtl}.
 There is a similar space-like trigonometric limit with $\alpha_1 \leftrightarrow \alpha_2$ and $x_1 \leftrightarrow x_3$.
\item In the rational case (which can be obtained from the various trigonometric limits by sending $\kappa \rightarrow 0$), only the RR three-form flux is turned on, so that $x_1=x_2=x_3=0$, and normalised as $x_4^2=1$.
\end{itemize}
Another interesting limit is the $S^3 \times \Sp^1 \rightarrow T^4$ decompactification limit. 
Sending $\phi \rightarrow 0$, the auxiliary five-forms reduce to
\begin{equation}
\begin{aligned}
\left. f^{(1)} \right|_{\phi =0} &= \hat{f}_3^{(1)}  \wedge J_{2,1}~, &\qquad \hat{f}_3^{(1)} &= 2(e^{024} - e^{135})~, &\qquad J_{2,1} &= (e^{68}+e^{79})~, \\
\left. f^{(2)} \right|_{\phi =0} & = \hat{f}_3^{(2)} \wedge J_{2,2}~, &\qquad \hat{f}_3^{(2)} &= 2(e^{045} + e^{123})~, &\qquad J_{2,2} &= (e^{69}-e^{78})~, \\
\left. f^{(3)} \right|_{\phi=0} &= \hat{f}_3^{(3)} \wedge J_{2,3}~, &\qquad \hat{f}_3^{(3)} &= 2(-e^{015} + e^{234})~, &\qquad J_{2,3} &= (e^{89}-e^{67}) ~, \\
\left. f^{(4)} \right|_{\phi=0} &= \hat{f}_3^{(4)} ~, &\qquad \hat{f}_3^{(4)}  &= 2(e^{012} + e^{345})~.
\end{aligned}
\end{equation}
We recognise the auxiliary three-forms $\hat{f}^{(j)}, j=1,2,3,4$ and two-forms $J_{2,k}, k=1,2,3$ (up to relabelling) that appear in the construction of the elliptic deformation of the $\AdS_3 \times \Sp^3 \times \To^4$ superstring. However, let us note an important distinction. In the elliptically-deformed $\AdS_3 \times \Sp^3 \times \To^4$ theory, the RR fluxes contain vectors of free parameters,
\begin{equation}
    \mathcal F_3 = \sum_{j=1}^4 \mathbf{x}^{(j)}_4 \hat{f}^{(j)}_3~, \qquad \mathcal F_5 = \sum_{j=1}^4 \sum_{k=1}^3 \mathbf{x}_k^{(j)} \hat{f}^{(j)}_3 \wedge J_{2,k}~.
\end{equation}
The supergravity equations of motion are then three equations for the norms of the vectors, and three equations for the scalar products of the vectors, leaving four $SO(4)$-invariants. 
Here we see that taking the decompactification limit $S^3 \times \Sp^1 \rightarrow T^4$ one lands on a special family of deformed geometries with 
\begin{equation}
\label{eq:choiceelliptic}
    \mathbf{x}^{(1)} = (x_1,0,0,0)~, \qquad \mathbf{x}^{(2)} = (0,x_2,0,0)~, \qquad \mathbf{x}^{(3)} = (0,0,x_3,0)~, \qquad \mathbf{x}^{(4)} = (0,0,0,x_4)~.
\end{equation}
The constraints on the scalar products are then automatically satisfied, and the constraints on the norms become the conditions~\eqref{eq:sugra}, leaving only one free parameter $x_4$. 
Importantly, this specific family of elliptic $\AdS_3 \times \Sp^3 \times \To^4$ backgrounds does not preserve any supersymmetry. Indeed, as shown in~\cite{Hoare:2025rtl}, in the generic elliptic case (all $\alpha_j$ different from each other and also $\alpha_0 \neq \alpha_1+\alpha_2$), the supergravity background preserves eight supersymmetries if and only if the vectors span a two-plane, which is obviously not the case for the choice~\eqref{eq:choiceelliptic}. This limit therefore suggests that the elliptically-deformed $\AdS_3 \times \Sp^3 \times \Sp^3 \times \Sp^1$ superstring does not preserve any supersymmetry, and we will come back to that claim in~\ref{sec:susy}.

\paragraph{Adding a WZ term.}
As for the $\AdS_3 \times \Sp^3 \times \To^4$ superstring, the $\AdS_3 \times \Sp^3 \times \Sp^3 \times \Sp^1$ metric can be supported by a mixture of NSNS and RR fluxes. The undeformed mixed-flux background reads
\begin{equation}
H_3 = 2 q (e^{012} + \cphi \, e^{345} + \sphi \, e^{678}) ~, \qquad
\mathcal F_3 = 2\sqrt{1-q^2} (e^{012} + \cphi \, e^{345} + \sphi \, e^{678})~,
\end{equation}
with parameter
\begin{equation}
q \in [0,1]~.
\end{equation}
The $q=0$ corresponds to the pure RR case, while the $q=1$ corresponds to the pure NSNS case. In the quantum theory, the quantisation condition for the spheres is
\begin{equation}
    \frac{k_1}{2 \pi} = \frac{Tq}{\cphi^2}~, \qquad \frac{k_2}{2 \pi} = \frac{Tq}{\sphi^2}~, \qquad k_1,k_2 \in \mathbb{N}~.
\end{equation}
The mixed flux theory can be written as a semi-symmetric space sigma model + WZ term and is classically integrable~\cite{Cagnazzo:2012se}. Also its worldsheet S-matrix is compatible with quantum integrability. 

From the point of supergravity, both the trigonometric and the elliptic deformations can be promoted to mixed flux theories. For a background of trigonometric and elliptic type, with vanishing one-form flux, homogeneous three-form and five-form fluxes satisfying
\begin{equation}
H_{klm} \mathcal F^{klm} = H_{klm} H^{klm} = \mathcal F_{klm} \mathcal F^{klm} = \mathcal F_{mnklp} \mathcal F^{klp}=0~, 
\end{equation}
the fluxes $H_3$ and $\mathcal F_3$ can be rotated into
\begin{equation}
H_3' = \sqrt{1-q^2} H_3 + q \mathcal F_3 ~, \qquad \mathcal F_3' =  \sqrt{1-q^2}\mathcal F_3 - q H_3~.
\end{equation}
This $SO(2)$ rotation can be used to turn the pure RR background into a mixed-flux background.
Note however that in the trigonometric and elliptic deformations, the supergravity constraints cannot be satisfied with just a NSNS flux, the background necessarily also features RR fluxes.

The fate of integrability for the deformed models with WZ term is however less straightforward. A three-parameter integrable deformation of $\mathbb{Z}_4$ supercosets was constructed in~\cite{Delduc:2018xug}. It has three deformation parameters $(\eta_L,\eta_R,q)$ and reduces to the bi-YB deformation when $q=0$ and to the mixed flux model when $\eta_L=\eta_R=0$. The trigonometric mixed-flux theory corresponds to $\eta_R=0$. For the $\AdS_3 \times \Sp^3 \times \To^4$ string, while the trigonometric+WZ deformation is classically integrable and its tree-level S-matrix satisfies the classical Yang-Baxter equation~\cite{Bocconcello:2020qkt}, the elliptic+WZ deformation leads to non-elastic scattering~\cite{Meur:2026sue}.

\subsection{Supersymmetry}
\label{sec:susy}
There are two type IIB supergravity Killing spinor equations, which come from the invariance of the dilatino $\lambda$ and gravitino $\psi_m$ fields under supersymmetry variations. The Killing spinor equations are
\begin{align}
\label{eq:dilatino}
\delta\lambda = 0 \qquad \Leftrightarrow \qquad &\big(\Gamma^m \partial_m \Phi + \frac{1}{12} \sigma_3 \slashed{H} + i \sigma_2 \slashed{\mathcal F}_1 + \frac{1}{12} \sigma_1 \slashed{\mathcal F}_3 \big) \epsilon = 0 ~, \\
\label{eq:gravitino}
\delta \psi_m = 0 \qquad \Leftrightarrow \qquad & D_m \epsilon = \big( \partial_m - \frac{1}{4} \slashed{\omega}_m + \frac{1}{8} \sigma_3 \slashed{H}_m + \frac18 \mathcal S \Gamma_m \big) \epsilon = 0 ~.
\end{align}
In the above, $\epsilon=(\epsilon^1,\epsilon^2)$ is a doublet of 10D Majorana-Weyl fermions. Each $\epsilon^I$ with $I=1,2$ initially has 32 complex components. Imposing the Majorana and Weyl conditions
\begin{equation}
    \bar{\epsilon} = \epsilon^\dagger \Gamma^0 = \epsilon^t \mathcal C~, \qquad \epsilon^I =\frac{1}{2}(1-\Gamma^{11}) \epsilon^I~,
\end{equation}
then reduces this to 16 real components, and we denote the 32-dimensional space spanned by this doublet as $\alg{s}$. 
The contraction of the fluxes with Gamma matrices gives (we focus on the pure RR background)
\begin{equation}
\begin{aligned}
\slashed{\mathcal F}_3 &= 4 \times 3! \, \sqrt{1-q^2} x_4 \Gamma^{012} K^+~, \\
\slashed{\mathcal F}_5 &= 4 \times 5! \left( x_1 \Gamma^{02479}- x_2 \Gamma^{04578} - x_3 \Gamma^{01589} \right)(1+\Gamma^{11})K^+~, \\
 K^\pm &= \frac{1}{2} (1\pm \cphi \, \Gamma^{012345} \pm \sphi\, \Gamma^{012678})~.
\end{aligned}
\end{equation}
Properties of the projectors $K^\pm$ can be found in~\ref{app:GS}.
The dilatino equation is then automatically satisfied provided one takes
\begin{equation}
\label{eq:Kminusepsilon}
    \epsilon^I = K^- \epsilon^I~.
\end{equation}
We will refer to Killing spinors satisfying condition~\eqref{eq:Kminusepsilon} as 9d Killing spinors. This is because, as explained in more detail in appendix~\ref{app:GS}, the GS action has a fermionic kappa-symmetry, and decoupling the curved sector from the flat $S^1$ direction requires picking the gauge $K^+ \theta^I=0$ on the two MW spinors. 
Let us now consider the gravitino equation. We can write 
\begin{equation}
    0=D_m \epsilon = (\partial_m - \frac{1}{4} \slashed{\omega}_m + \Omega_m)\epsilon~, \qquad \Omega_m = \frac{1}{8} \sigma_3 \slashed{H}_{m} +\frac{1}{8} \mathcal S \Gamma_m = e_m^a \Omega_a~.
\end{equation}
The constraint $F_{mn}\epsilon=[D_m, D_n] \epsilon=0$ then becomes
\begin{equation}
\label{eq:gravitino constraints}
     0 = \left(\frac{1}{4} R_{abcd} \Gamma^{cd} + (\omega_{a}{}^c{}_b - \omega_b{}^c{}_a) \Omega_c  -\frac{1}{4} [\slashed{\omega}_a,\Omega_b] + \frac{1}{4}  [\slashed{\omega}_b,\Omega_a]  + [\Omega_a,\Omega_b] \right) \epsilon~,
\end{equation}
which needs to be satisfied $\forall a,b \in \{0,\dots,9\}$. In the above, $R_{abcd}$ is the Riemann tensor expressed in flat indices. 
These are necessary algebraic constraints on the Killing spinor. For them to admit a non-trivial solution, the determinant of each matrix multiplying $\epsilon$ should vanish. The equation $D_m \epsilon=0$ then becomes a differential equation, which can be solved given a constant initial condition. For the rest of this section, we consider the simplified pure RR case, the supersymmetries of the mixed flux case being identical. The number of supersymmetries is then the number of independent Majorana-Weyl $\epsilon$ satisfying the constraints \eqref{eq:Kminusepsilon} and \eqref{eq:gravitino constraints}, or equivalently
\begin{equation}
    \dim(\ker K^+ \cap\bigcap_{m,n}\ker F_{mn})\,. \label{eq:kernel}
\end{equation}
It should be noted that in the case where $x_4=0$ the dilatino equation is trivially satisfied, and one does not require \eqref{eq:Kminusepsilon}, and should instead only impose the gravitino constraints. Compatibility of these however again imposes $K^+ \epsilon^I=0$ and therefore~\eqref{eq:Kminusepsilon}. 

For a supergravity solution with real fluxes, requiring the determinants of the matrices $F_{mn}$ to vanish imposes
\begin{equation}
    (\alpha_0x_4^2-1)^2(\alpha_1x_4^2-1)^2+(\alpha_0x_4^2-1)^2(\alpha_2x_4^2-1)^2+(\alpha_1x_4^2-1)^2(\alpha_2x_4^2-1)^2=0\,.
\end{equation}
The left-hand side is a sum of non-negative terms.
For general elliptic deformations that satisfy the supergravity constraints, this equation is not satisfied and thus the full background admits no supersymmetries. This makes sense in the decompactification limit $S^3\times \Sp^1\to T^4$, as in this case the requirement for supersymmetry is that the four vectors $\{\mathbf{x}^{(1)},\mathbf{x}^{(2)},\mathbf{x}^{(3)},\mathbf{x}^{(4)}\}$ lie in a two-plane. One can see from \eqref{eq:choiceelliptic} that this is not the case for the flux parameters, and thus one would expect no supersymmetry for a generic elliptic deformation. One does however recover some supersymmetries in specific trigonometric and rational limits, where the kernel \eqref{eq:kernel} is non-trivial.
\paragraph{Limits.}
\begin{itemize}
\item
In the time-like trigonometric limit 
\begin{equation}
\alpha_1=\alpha_2=\frac{1}{1+\kappa^2}~, \qquad \alpha_0=1~,\qquad\kappa^2>0~,
\end{equation}
the supergravity constraints leave only one free RR flux parameter which we can choose to be $x_4$. The only value of $x_4$ within the allowed reality range
 $\text{max}(0,1-\kappa^4) \leq  (x_4)^2 \leq 1+\kappa^2 $  that preserves 8 supersymmetries is the upper bound
\begin{equation}
\label{eq:tltsusy}
    (x_4)^2=1+\kappa^2 \quad \Rightarrow \quad x_1=x_3=0, \qquad(x_2)^2 = \kappa^2(1+\kappa^2)\,.
\end{equation}
This is the background we obtain from the supersymmetric YB deformation.
All other choices of $x_4$, including $x_4=0$, give zero supersymmetries.

\item In the space-like trigonometric limit with
\begin{equation}
\alpha_0 = \alpha_1 = \frac{1}{1-\kappa^2}~, \qquad \alpha_2 = 1~, \qquad 0<\kappa^2 < 1~,
\end{equation}
supergravity constrains all four RR flux parameters as in \eqref{eq:SUGRA constraints space-like trig}, and this solution (as well as its counterpart with $\alpha_1\leftrightarrow\alpha_2$, $x_1\leftrightarrow x_3$) admits 8 supersymmetries.
\item The rational case 
\begin{equation}
    \alpha_0=\alpha_1=\alpha_2=1\,,\qquad x_1=x_2=x_3=0,\qquad (x_4)^2=1\,,
\end{equation}
has 16 supersymmetries.

\end{itemize}

One can notice that in all the supersymmetric limits identified above, at least two of the four RR flux parameters vanish, which would be a necessary condition such that the corresponding vectors in the $T^4$ decompactification limit lie on a two-plane. This is however not a sufficient condition to guarantee supersymmetry before decompactification, as the time-like trigonometric background
\begin{equation}
\label{eq:tltsusy-point}
    \alpha_0=1, \qquad\alpha_1=\alpha_2=\frac{1}{2}\,,\qquad (x_1)^2=(x_3)^2=2\,,\qquad x_2=x_4=0\,,
\end{equation}
satisfies the supergravity constraints but
admits zero supersymmetries. Thus the two-plane criterion of the $T^4$ background does not directly characterize supersymmetry in the $S^3\times \Sp^1$ theory.

\subsection{pp-wave limit}
\label{sec:pp-wave}
To prepare the ground for the computation of the worldsheet S-matrix in the deformed theory, let us consider the pp-wave limit of the geometry, for which the theory becomes quadratic (and hence free) in a particular gauge. 

\paragraph{pp-wave background.}
Let us define the light-cone coordinates~\cite{Dei:2018yth}
\begin{equation}
X^+ = \frac{1}{2} (T + \Phi_1 + \Phi_2)~, \qquad X^- = -T + \Phi_1 + \Phi_2~, \qquad \hat{X} = - \frac{\sphi}{\cphi} \Phi_1 + \frac{\cphi}{\sphi} \Phi_2~,
\end{equation}
with inverse relations
\begin{equation}
T =  X^+ - \frac{1}{2} X^-~, \qquad \begin{aligned}
\Phi_1 &= \cphi^2 ( X^+ + \frac{1}{2} X^-)  - \cphi \sphi \hat{X}~, \\ \Phi_2 &= \sphi^2 ( X^+ + \frac{1}{2} X^-)  + \cphi \sphi \hat{X}~.
\end{aligned}
\end{equation}
The pp-wave limit is obtained by first performing the rescaling
\begin{equation}
\begin{aligned}
&X^+ \rightarrow \frac{X^+}{\sqrt{\alpha_0}}~, \qquad X^- \rightarrow \varepsilon^{2} \frac{X^-}{\sqrt{\alpha_0}}~, \qquad \hat{X} \rightarrow \varepsilon \frac{\hat{X}}{\sqrt{\alpha_0}}~, \qquad x \rightarrow \varepsilon x~, \\
&(U,X_1,X_2) \rightarrow \varepsilon \frac{(U,\cphi X_1,\sphi X_2)}{\sqrt{\alpha_1}}~, \qquad (V,Y_1,Y_2) \rightarrow \varepsilon \frac{(V,\cphi Y_1,\sphi Y_2)}{\sqrt{\alpha_2}}~,
\end{aligned}
\end{equation}
rescaling the tension $T \rightarrow \varepsilon^{-2} T$ and then sending $\varepsilon \rightarrow 0$. The rescaling of the coordinates with factors of $\sqrt{\alpha_j}$ is a convention and ensures that the fields have canonically-normalised kinetic terms in the gauge-fixed action. The pp-wave metric is
\begin{equation}
\begin{aligned}
    ds^2_\text{pp} = \lim_{\varepsilon \rightarrow 0} \varepsilon^{-2} ds^2 &= 2 dX^+ dX^- + dU^2 + dV^2 + dX_1^2 + dY_1^2 + dX_2^2 + dY_2^2 + d \hat{X}^2 + dx^2\\
    &\qquad -4(dX^+)^2 \frac{\alpha_0-\alpha_2}{\alpha_0 \alpha_1} (U^2 + \cphi^4 X_1^2 + \sphi^4 X_2^2) \\
    &\qquad -4(dX^+)^2 \frac{\alpha_0-\alpha_1}{\alpha_0 \alpha_2} (V^2 + \cphi^4 Y_1^2 + \sphi^4 Y_2^2) \\
    &\qquad -4 \frac{\alpha_2}{\sqrt{\alpha_0} \sqrt{\alpha_1} \sqrt{\alpha_2}}(dX^+)(U dV +\cphi^2 X_1 dY_1 +\sphi^2 X_2 dY_2 ) \\
    &\qquad -4 \frac{\alpha_0-\alpha_1}{\sqrt{\alpha_0} \sqrt{\alpha_1} \sqrt{\alpha_2}}(dX^+)( V dU + \cphi^2 Y_1 dX_1 + \sphi^2 Y_2 dX_2 )~.
    \end{aligned}
\end{equation}
For the auxiliary forms, taking into account that the RR fluxes scale with the tension as $\mathcal F_3 \sim T$ and $\mathcal F_5 \sim T^2$, we define
\begin{equation}
 f^{(j)}_{\mathrm{pp}}
 =\lim_{\varepsilon\to0}\varepsilon^{-4}f^{(j)},\quad j=1,2,3,
 \qquad
 f^{(4)}_{\mathrm{pp}}
 =\lim_{\varepsilon\to0}\varepsilon^{-2}f^{(4)}.
\end{equation}
In the pp-wave limit, the auxiliary three-form tends to
\begin{equation}
 \label{eq:pp-explicit-three-form}
 f^{(4)}_{\mathrm{pp}}
 =2\,dX^+\wedge\left(
 dU\wedge dV
 +\cphi^2\,dX_1\wedge dY_1
 +\sphi^2\,dX_2\wedge dY_2\right)~,
 \quad
\end{equation}
while the three auxiliary five-forms tend to
\begin{equation}
\begin{aligned}
 f^{(1)}_{\mathrm{pp}}={}&2\,dX^+\wedge\Big[
 dV\wedge dX_1\wedge dX_2\wedge dx
 +\cphi^2\,dU\wedge dY_1\wedge dX_2\wedge dx\\
 &\quad+\sphi^2\,dU\wedge dX_1\wedge dY_2\wedge dx
 -dU\wedge dY_1\wedge dY_2\wedge d\hat X\\
 &\quad-\cphi^2\,dV\wedge dX_1\wedge dY_2\wedge d\hat X
 -\sphi^2\,dV\wedge dY_1\wedge dX_2\wedge d\hat X\Big],\\[4pt]
 f^{(2)}_{\mathrm{pp}}={}&-2\,dX^+\wedge\Big[
 dX_1\wedge dY_1\wedge dX_2\wedge dY_2
 +\sphi^2\,dU\wedge dV\wedge dX_1\wedge dY_1\\
 &\quad+\cphi^2\,dU\wedge dV\wedge dX_2\wedge dY_2
 -dU\wedge dV\wedge d\hat X\wedge dx\\
 &\quad-\cphi^2\,dX_1\wedge dY_1\wedge d\hat X\wedge dx
 -\sphi^2\,dX_2\wedge dY_2\wedge d\hat X\wedge dx\Big],\\[4pt]
 f^{(3)}_{\mathrm{pp}}={}&-2\,dX^+\wedge\Big[
 dU\wedge dY_1\wedge dY_2\wedge dx
 +\cphi^2\,dV\wedge dX_1\wedge dY_2\wedge dx\\
 &\quad+\sphi^2\,dV\wedge dY_1\wedge dX_2\wedge dx
 +dV\wedge dX_1\wedge dX_2\wedge d\hat X\\
 &\quad+\cphi^2\,dU\wedge dY_1\wedge dX_2\wedge d\hat X
 +\sphi^2\,dU\wedge dX_1\wedge dY_2\wedge d\hat X\Big].
\end{aligned}
\label{eq:pp-explicit-five-form}
\end{equation}
The contraction of the RR three-form and five-form fluxes with the Gamma matrices gives
\begin{equation}
\label{eq:Fslashedpp}
\begin{aligned}
    \slashed{\mathcal{F}}_{3,\text{pp}} &=2 \cdot 3! \,x_4G^+ \mathcal J~, \qquad \mathcal J = (\Gamma^{12}+\cphi^2\Gamma^{45}+\sphi^2\Gamma^{78})~, \\
    \slashed{\mathcal F}_{5,\text{pp}} &= - 2 \cdot 5! \, G^+ (x_1  \Gamma^{2479} - x_2 \Gamma^{4578} - x_3 \Gamma^{1589}) (1+\Gamma^{11}) \Gamma^{12} \mathcal J~.
    \end{aligned}
\end{equation}
The light-cone Gamma matrices are defined as
\begin{equation}
     G^\pm = \frac{1}{2} (\Gamma^0 \pm \cphi \Gamma^3 \pm \sphi \Gamma^6)~,
\end{equation}
and satisfy the properties
\begin{equation}
    (G^\pm)^2 =0~, \qquad G^+ + G^- = \Gamma^0~, \qquad G^+ G^- + G^- G^+ =-1~.
\end{equation}
We call them $G^\pm$ to distinguish them from the light-cone Gamma matrices in curved space $\Gamma^\pm = E_a^\pm \Gamma^a$. 
For the geodesics characterised by $U=V=X_j=Y_j=0$, the vielbein basis becomes diagonal and $\Gamma^+\rightarrow G^+$ and $\Gamma^- \rightarrow -2 G^-$. 

\paragraph{Supersymmetry of the pp-wave background.}

To analyse the supersymmetries in the pp-wave background we find it convenient to introduce the spaces
\begin{equation}
\mathfrak{s}_\pm = \left. \ker G^\pm \right|_{\mathfrak{s}}~, \qquad \mathfrak{s} = \mathfrak{s}_+ \oplus \mathfrak{s}_-~, \qquad \dim_{\mathbb{R}} \mathfrak{s}_\pm = 16~.
\end{equation}
The projectors onto these two subspaces are $\Pi_+ = - G^+ G^-$ and $\Pi_- = -G^- G^+$. Because $G^+$ commutes with $\mathcal J$, the dilatino equation is automatically satisfied for spinors in $\mathfrak{s}_+=\ker G^+|_{\mathfrak{s}}$, which is a 16-dimensional subspace such that $D_m : \mathfrak{s}_+ \rightarrow \mathfrak{s}_+$. We refer to Killing spinors in this sector as standard pp-wave supersymmetries. 
Besides these standard supersymmetries, for $x_4\neq0$, additional Killing spinors have to satisfy (at a special point)
\begin{equation}
\label{eq:Nadditional}
    G^-\epsilon=0~,\qquad \mathcal J \epsilon=0~,
\end{equation}
where we recall that $\mathcal J$ was defined in~\eqref{eq:Fslashedpp}.
Given that $\dim(\mathfrak{s}_- \cap \ker \mathcal J)=4$, there can be a maximum of four additional supersymmetries. On this four-dimensional space, the remaining gravitino compatibility equations reduce to one single linear system $\mathcal M \epsilon=0$, where
\begin{equation}
\left. \mathcal M \right|_{4 \times 4}= \begin{pmatrix}
\gamma_2 \gamma_3 \, 1_2 - x_2 X  + x_4 i \sigma_2 X & \gamma_3 i \sigma_2 X \\
-\gamma_3 i \sigma_2 X & \gamma_2 \gamma_3 \, 1_2 - x_2 X - x_4 i\sigma_2 X
\end{pmatrix}~, \qquad X=(x_1 \sigma_3 + x_3 \sigma_1)~.
\end{equation}
with the auxiliary deformation parameters
\begin{equation}
\label{eq:gamma}
 \gamma_1=\frac{\alpha_0}{\sqrt{\alpha_0\alpha_1\alpha_2}},\qquad
 \gamma_2=\frac{\alpha_1-\alpha_2}{\sqrt{\alpha_0\alpha_1\alpha_2}},\qquad
 \gamma_3=\frac{\alpha_1+\alpha_2-\alpha_0}{\sqrt{\alpha_0\alpha_1\alpha_2}}~.
 \end{equation}
The case $x_4=0$, for which the dilatino equation vanishes identically, needs to be treated separately. The gravitino compatibility equation on the full space $\mathfrak{s}$, along the flat $x$-direction, then again implies~\eqref{eq:Nadditional}.
This again restricts the space of additional Killing spinors to the four-dimensional space $\mathfrak{s}_- \cap \ker \mathcal J$, and the linear system arising from the gravitino equations is the same as before, $\mathcal M \epsilon=0$. 

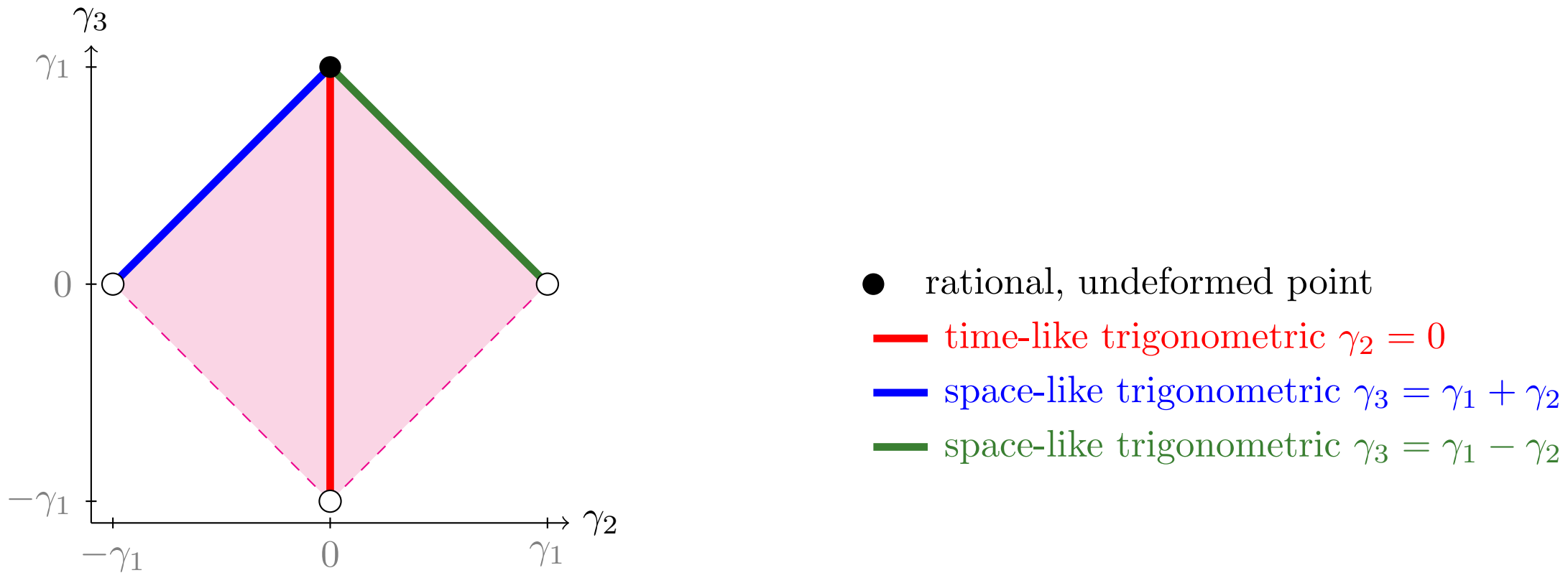
\begin{figure} \centering
\begin{tikzpicture}
\def\xo{0}
\def\l{2}
\def\sH{0}
\fill[color=magenta!20] (\xo-\l,\sH) -- (\xo,\sH+\l) -- (\xo+\l,\sH) -- (\xo,\sH-\l) --cycle;

\draw[line width=2, color=blue] (\xo-\l,\sH) -- (\xo,\sH+\l);
\draw[line width=2, color=OliveGreen] (\xo+\l,\sH) -- (\xo,\sH+\l);
\draw[line width=2, color=red] (\xo,\sH+\l) -- (\xo,\sH-\l);

\draw[dashed, color=magenta] (\xo-\l,\sH) -- (\xo,\sH-\l);
\draw[dashed, color=magenta] (\xo+\l,\sH) -- (\xo,\sH-\l);

\fill[black] (\xo,\sH+\l) circle (0.1 cm);
\draw[black, fill=white] (\xo-\l,\sH) circle (0.1 cm);
\draw[black, fill=white] (\xo+\l,\sH) circle (0.1 cm);
\draw[black, fill=white] (\xo,\sH-\l) circle (0.1 cm);

\draw[->] (\xo-\l-0.2,\sH-\l-0.2) -- (\xo+\l+0.2,\sH-\l-0.2) node[right]{$\gamma_2$};
\draw[->] (\xo-\l-0.2,\sH-\l-0.2) -- (\xo-\l-0.2,\sH+\l+0.2) node[above]{$\gamma_3$};
\draw[-] (\xo,\sH-\l-0.2+0.05)  -- (\xo,\sH-\l-0.2-0.05) node[below, gray] {0};
\draw[-] (\xo-\l,\sH-\l-0.2+0.05)  -- (\xo-\l,\sH-\l-0.2-0.05) node[below, gray] {$-\gamma_1$};
\draw[-] (\xo+\l,\sH-\l-0.2+0.05)  -- (\xo+\l,\sH-\l-0.2-0.05) node[below, gray] {$\gamma_1$};
\draw[-] (\xo-\l-0.2+0.05,\sH)  -- (\xo-\l-0.2-0.05,\sH) node[left, gray] {0};
\draw[-] (\xo-\l-0.2+0.05,\sH+\l)  -- (\xo-\l-0.2-0.05,\sH+\l) node[left, gray] {$\gamma_1$};
\draw[-] (\xo-\l-0.2+0.05,\sH-\l)  -- (\xo-\l-0.2-0.05,\sH-\l) node[left, gray] {$-\gamma_1$};

\fill[black] (5,\sH) circle (0.1 cm) node[right] {\quad rational, undeformed point};
\draw[line width=2, color=red] (5,\sH-0.5) -- (5.5,\sH-0.5)  node[right] {time-like trigonometric $\gamma_2=0$};
\draw[line width=2, color=blue] (5,\sH-1) -- (5.5,\sH-1)  node[right] {space-like trigonometric $\gamma_3 = \gamma_1+\gamma_2$};
\draw[line width=2, color=OliveGreen] (5,\sH-1.5) -- (5.5,\sH-1.5)  node[right] {space-like trigonometric $\gamma_3 = \gamma_1-\gamma_2$};
\end{tikzpicture}
\caption{Pictorial representation of the allowed range for the geometric parameters $\gamma_{1,2,3}$ defined in~\eqref{eq:gamma} so that the metric can be embedded into type IIB supergravity with real fluxes.  Empty circles and dashed lines are excluded regions. The undeformed geometry corresponds to $\gamma_3=\gamma_1$ and $\gamma_2=0$.  The two space-like trigonometric limits correspond to $\gamma_3 = \gamma_1 \pm \gamma_2$. In terms of embedding into type IIB supergravity, the two space-like trigonometric branches do not leave any freedom in the RR fluxes, and the two backgrounds preserve 8 supersymmetries.  The time-like trigonometric limit has $\gamma_2=0$.  The time-like trigonometric branch can be supported by a one-parameter family of RR fluxes, but only one special choice for the RR flux, which corresponds to the unilateral YB background, preserves 8 supersymmetries. The elliptic type IIB backgrounds have one free parameter in the RR fluxes, and do not preserve any supersymmetries.}
\end{figure}

For the pp-wave background, the supergravity equations of motion imply that
\begin{equation}
\label{eq:sugra-pp}
y_+^2 + z_+^2 = \gamma_1^2-\gamma_2^2~, \qquad y_+^2 = x_2^2+ x_4^2~, \qquad z_+^2 = x_1^2 + x_3^2~.
\end{equation}
This is indeed a consequence of~\eqref{eq:sugra}, valid for the full background.
On the pp-wave supergravity relations~\eqref{eq:sugra-pp}, 
\begin{equation}
\label{eq:enhancement-pp}
    \det \mathcal M= D^2~, \qquad D= y_+^2 z_+^2 - \gamma_3^2 (z_+^2 + \gamma_2^2)~.
\end{equation}
Also computing the rank of the matrix $\mathcal M$, one finds that the number of additional supersymmetries is
\begin{equation}
    N_{\text{additional}}=
 \begin{cases}
 0,& D \neq 0,\\
 2,&D=0,\quad \mathcal M \neq 0~,\\
 4,&D=0, \quad\mathcal M=0~.
 \end{cases}
\end{equation}

When the full supergravity relations~\eqref{eq:sugra} are imposed, the determinant becomes
\begin{equation}
\label{eq:enhancement}
   D= -\frac{4}{\alpha_0^2 \alpha_1 \alpha_2} \left[ \alpha_1 \alpha_2(\alpha_0 x_4^2-1)^2 - (\alpha_0-\alpha_1)(\alpha_0-\alpha_2)\right].
\end{equation}
For $x_4\ne 0$, the solutions of $D=0$ within the range~\eqref{eq:range} are the supersymmetric time-like trigonometric limit, the two space-like trigonometric limits and the rational limit, together with
\begin{equation}
    \alpha_0=\alpha_1+\alpha_2,\qquad
 x_1=x_3=0,\qquad x_2^2=x_4^2=\frac2{\alpha_0}.
 \label{eq:pp-elliptic-enhancement1}
\end{equation}
The other special locus is
\begin{equation}
    \alpha_0=\alpha_1+\alpha_2,\qquad
 x_2=x_4=0,\qquad x_1^2=x_3^2=\frac2{\alpha_0}.
 \label{eq:pp-elliptic-enhancement2}
\end{equation} 
In particular, the condition $D=0$ does not admit a solution for generic elliptic deformation parameters $\alpha_j$ when imposing~\eqref{eq:sugra} and the real-flux condition~\eqref{eq:range}. By generic here we mean $\alpha_0 \neq \alpha_1$, $\alpha_0 \neq \alpha_2$, $\alpha_1 \neq \alpha_2$ and $\alpha_0 \neq \alpha_1+\alpha_2$. Both elliptic loci~\eqref{eq:pp-elliptic-enhancement1} and~\eqref{eq:pp-elliptic-enhancement2} contain special time-like trigonometric points. In the former case, given by $\alpha_0=1$, $\alpha_1 = \alpha_2 =1/2$ and fluxes $x_2^2=x_4^2 = 2$, this is nothing else but the $\kappa^2=1$ point of the supersymmetric time-like branch~\eqref{eq:tltsusy}. In the latter case, again given by $\alpha_0=1$, $\alpha_1 = \alpha_2 =1/2$ but now supported by the fluxes $x_1^2 = x_3^2 = 2$, this is a point disconnected from the supersymmetric branch.

The resulting supersymmetries have been summarised in table~\ref{tab:supersymmetries}. In the generic elliptic case, the pp-wave background features 16 standard supersymmetries but no additional supersymmetries. There are however two special loci when $\alpha_0=\alpha_1+\alpha_2$ (corresponding to $\gamma_3=0$): one when $x_1=x_3=0$~\eqref{eq:pp-elliptic-enhancement1} and one when $x_2=x_4=0$ ~\eqref{eq:pp-elliptic-enhancement2}, both featuring four additional supersymmetries. None of these supersymmetries however carry over to the full background. 

\begin{table} \centering
\begin{tabular}{|c|c|c|c|c|c|}
\hline
\text{Background}
& $N_{\mathrm{full}}$
& $N_{\mathrm{standard}}$
& $N_{\mathrm{additional}}$
& $N_{\mathrm{pp}}$ \\ \hline
Rational & 16 & 16 & 4 & 20  \\ \hline
Space-like trigonometric, $\gamma_3 = \gamma_1 \pm \gamma_2$ & 8 & 16 & 2 & 18 \\ \hline
Supersymmetric time-like trigonometric~\eqref{eq:tltsusy} & 8 & 16 & 4 & 20  \\ \hline
Time-like trigonometric locus~\eqref{eq:tltsusy-point} & 0 & 16 & 4 & 20  \\ \hline
Generic time-like trigonometric & 0 & 16 & 0 & 16   \\ \hline
Elliptic locus 1~\eqref{eq:pp-elliptic-enhancement1} with $\alpha_1 \neq \alpha_2$
& 0 & 16 & 4 & 20  \\ \hline
Elliptic locus 2~\eqref{eq:pp-elliptic-enhancement2} with $\alpha_1 \neq \alpha_2$
& 0 & 16 & 4 & 20  \\ \hline
Generic elliptic & 0 & 16 & 0 & 16  \\ \hline
\end{tabular}
\caption{The number of independent real Killing spinors in the full supergravity background ($N_\text{full}$) and in the pp-wave limit ($N_\text{pp}$). We distinguish the number of standard supersymmetries, associated with Killing spinors in $\mathfrak{s}_+$, from additional supersymmetries. }
\label{tab:supersymmetries}
\end{table}

\paragraph{Gauge-fixing and dispersion relations.}
We plug the pp-wave background into the GS action and also rescale the tension $T \rightarrow \varepsilon^{-2} T$. 
Fixing $X^+ =\tau$ and a flat worldsheet metric $h_{\alpha \beta} = \eta_{\alpha \beta}$ one gets a Lagrangian quadratic in the transverse fields,
\begin{equation}
    \mathcal L = \mathcal L_B + \mathcal L_F~.
\end{equation}
The bosonic quadratic Lagrangian is then 
\begin{equation}
    \begin{aligned}
 \mathcal L_B={}&\frac12\sum_{j=1}^3\left[
 \dot A_j^2-A_j'^2+\dot B_j^2-B_j'^2
 -w_j^2((\gamma_1^2-(\gamma_2-\gamma_3)^2)A_j^2+(\gamma_1^2-(\gamma_2+\gamma_3)^2) B_j^2)\right]\\
 &-\gamma_3\sum_{j=1}^3 w_j(A_j\dot B_j-B_j\dot A_j)
+\frac12\left(\dot{\hat X}^{\,2}-\hat X'^2+\dot x^2-x'^2\right)~,
 \label{eq:pp-quadratic-bosons}
    \end{aligned}
\end{equation}
where the three transverse pairs are
$(A_1,B_1)=(U,V)$, $(A_2,B_2)=(X_1,Y_1)$ and
$(A_3,B_3)=(X_2,Y_2)$ and the weights are defined as
\begin{equation}
  (w_1,w_2,w_3,w_4)=(1,\cphi^2,\sphi^2,0)~.
\end{equation}
We supplement this by the following kappa-symmetry gauge on the fermions (note that this is a different gauge with respect to the one that, in the undeformed theory, gives the supercoset action),
\begin{equation}
    G^+ \theta =0~.
\end{equation}
The fermionic quadratic Lagrangian is then
\begin{align}
 \mathcal L_F={}&i\sum_{j=1}^4\left[
 \zeta_{R,j}^\star(\partial_\tau-\partial_\sigma-i\gamma_3w_j)\zeta_{R,j}
 +\zeta_{L,j}^\star(\partial_\tau+\partial_\sigma-i\gamma_3w_j)\zeta_{L,j}
 \right]\nonumber\\
 &+\sum_{j=1}^4\left[
 M_j\zeta_{R,j}^\star\zeta_{L,j}
 +M_j^\star\zeta_{L,j}^\star\zeta_{R,j}
 -N_j\zeta_{R,j}\zeta_{L,j}
 -N_j^\star\zeta_{L,j}^\star\zeta_{R,j}^\star\right],
 \label{eq:pp-quadratic-fermions}
\end{align}
where
\begin{align}
 M&=\operatorname{diag}\left(
 x_4+ix_2,\;(x_4-ix_2)\cphi^2,\;(x_4-ix_2)\sphi^2,\;0\right),\\
 N&=\operatorname{diag}\left(
 x_3-ix_1,\;(-x_3-ix_1)\cphi^2,\;(-x_3-ix_1)\sphi^2,\;0\right).
\end{align}
Our convention for the parametrisation of the two Majorana-Weyl Spinors $(\theta^1,\theta^2)$ in terms of the right- and left-movers $\zeta_R$ and $\zeta_L$ can be found in appendix \ref{app:GS}.

The dispersion relations for the bosons are
\begin{equation}
 \omega_{B,j,\pm}^2
 =\left(\sqrt{p^2+w_j^2\gamma_1^2}\pm w_j\gamma_3\right)^2
 -w_j^2\gamma_2^2,\qquad j=1,2,3,4~.
\end{equation}
The bound~\eqref{eq:bound} ensures that the energies are real and can be chosen non-negative. 
The fermionic dispersion relations are
\begin{equation} 
\omega_{F,j,\pm}^2=p^2+w_j^2(\gamma_3^2+y_+^2 + z_+^2)
 \pm2w_j\sqrt{\gamma_3^2p^2+w_j^2 y_+^2(\gamma_3^2+z_+^2)},
 \qquad j=1,2,3,4.
\end{equation}
For a supersymmetric theory, we expect the bosonic and fermionic excitations within the same super-multiplet to share the same dispersion relation. 
After imposing the pp-wave supergravity relations~\eqref{eq:sugra-pp}, the massive bosonic and fermionic dispersion relations $\omega_{B,j, \pm}$ and $\omega_{F, j, \pm}$ pairwise agree if and only if 
\begin{equation}
    y_+^2z_+^2-\gamma_3^2(z_+^2+\gamma_2^2)=0~.
\end{equation}
This is the same condition as~\eqref{eq:enhancement-pp} derived from the analysis of supersymmetries in the pp-wave limit. It does not admit a solution within the range~\eqref{eq:range} in the generic elliptic case when imposing the full supergravity conditions~\eqref{eq:sugra} (modulo the two special loci~\eqref{eq:pp-elliptic-enhancement1} and~\eqref{eq:pp-elliptic-enhancement2}). The massive bosonic and fermionic one-particle states therefore have all different dispersion relation in the elliptic case. 

\section{Conclusions}
\label{sec:conclusions}
In this paper we constructed the type IIB supergravity backgrounds for the bi-Yang-Baxter, Jordanian, trigonometric and elliptic deformations of the $\AdS_3 \times \Sp^3 \times \Sp^3 \times \Sp^1$ superstring. 

The bi-Yang-Baxter deformation is characterised by a Drinfel'd-Jimbo R-matrix on the superisometry algebra $\alg{d}(2,1;\alpha)$, which admits four inequivalent Dynkin diagrams. Similarly to what was previously observed for $\alg{psu}(1,1|2)$ and $\alg{psu}(2,2|4)$~\cite{Hoare:2018ngg,Seibold:2019dvf}, we find that the unimodularity condition is only satisfied for $R$-matrices constructed using the fully fermionic Dynkin diagram, which is not simply-laced. Using such an R-matrix we obtained the RR fluxes of the bi-YB deformation and explicitly checked that they satisfy the supergravity equations of motion. The dilaton is non-trivial, the RR one-form vanishes, while both the RR three-form and five-form fluxes are turned on. The deformation generically breaks all supersymmetries, except in the special unilateral limit, which corresponds to a quantum-group deformation in one single $\alg{d}(2,1;\alpha)$ copy, which preserves 8 supersymmetries. Up to total derivative terms, the bosonic sector of the unilateral deformation is equivalent to the (time-like) trigonometric deformation of $\alg{su}(1,1)$ (and the corresponding deformation in the two $\alg{su}(2)$s), with the time-like direction being singled out by the deformation. A special infinite boost and small deformation parameter limit of the bi-YB deformation gives the integrable Jordanian deformation, which, in the unilateral supersymmetric case, reduces to a background containing a 3d Schr\"odinger geometry~\cite{Balasubramanian:2008dm,Israel:2004vv}.

An interesting open question is the relationship between the supersymmetric YB deformation of $\AdS_3 \times \Sp^3 \times \Sp^3 \times \Sp^1$ constructed in this paper and the supersymmetric deformation of $\AdS_3 \times \Sp^3 \times \Sp^3 \times \Sp^1$ of~\cite{Itsios:2023uae}. The latter is implemented through a $\lambda$-deformation, which interpolates between a pure NSNS background and the non-abelian T-dual of the pure RR $\AdS_3 \times \Sp^3 \times \Sp^3 \times \Sp^1$ superstring, and is supported by a mixture of fluxes. We expect that it is Poisson-Lie dual to the unilateral YB deformation.

We then constructed an elliptic deformation of the $\AdS_3 \times \Sp^3 \times \Sp^3 \times \Sp^1$ background, for which all three directions inside $SU(1,1)$ and $SU(2)$ are deformed with different strengths $\alpha_j$. This is in fact a one-parameter family of supergravity embeddings, with one free parameter in the RR fluxes on top of the geometric deformations $\alpha_j$. As for the unilateral quantum-group deformation, the dilaton is trivial and the RR three-form and five-form fluxes are homogeneous, while the RR one-form vanishes. On the other hand, the elliptic deformation does not preserve any supersymmetries. While the bosonic truncation of the theory is classically integrable, the fate of integrability in the full elliptic deformation of the superstring remains an open question.

It would be interesting to compute the worldsheet S-matrix, both perturbatively around the geodesic of \ref{sec:pp-wave} and exactly to all orders in perturbation theory by using the (deformed) symmetries.  For the bi-YB deformation of the $\AdS_3 \times \Sp^3 \times  \To^4$ superstring, an exact S-matrix was postulated by requiring compatibility with the expected quantum-group symmetry in~\cite{Hoare:2014oua}. This was successfully tested against perturbative calculations (to tree-level) in~\cite{Seibold:2021lju}.   For the bi-YB deformation of $\AdS_3 \times \Sp^3 \times \Sp^3 \times \Sp^1$ it should be possible to construct the exact S-matrix by requiring consistency with the $\mathcal U_{q_L}(\alg{d}(2,1;\alpha)) \times \mathcal U_{q_R}(\alg{d}(2,1;\alpha))$ quantum-group symmetry algebra, similarly to what was done in the undeformed case~\cite{Borsato:2012ud,Borsato:2015mma}. 
For the elliptic deformation of $\AdS_3 \times \Sp^3 \times \To^4$, the tree-level S-matrix on the supersymmetric locus was computed in~\cite{Hoare:2025rtl}, where it was shown that it is compatible with integrability and satisfies the classical Yang-Baxter equation. The fate of integrability for the elliptic deformation of the $\AdS_3 \times \Sp^3 \times \Sp^3 \times \Sp^1$ superstring is perhaps more speculative, because its type IIB supergravity background does not preserve any supersymmetry and the bosonic and fermionic excitations have different dispersion relations. Therefore, while the bosonic truncation of the theory is integrable, the fermions might break that property. While this is a possibility, it is important to note that having different dispersion relations does not prohibit integrability~\cite{Wulff:2017hzy}. It would be very interesting to compute the worldsheet S-matrix and check that it does not lead to any particle production and that the $2 \rightarrow 2$ scattering satisfies the Yang-Baxter equation. In this paper we initiated this study by computing the pp-wave limit of the theory, which encodes the information about the one-particle scattering states.

\section*{Acknowledgments}

We would like to thank Ben Hoare, Sylvain Lacroix, Alessandro Sfondrini and Parita Shah for discussions on related topics. Some results of this paper were presented at the \textit{Higher-dimensional Integrability and Holography} workshop in Buggerru (June 2026) and we thank the participants for fruitful discussions.
This work was supported by the Swiss National Science Foundation (SNSF) through the Ambizione grant ``Effective strings, membranes, and their solvability'' (project number 223544). 
We acknowledge access to a Mathematica license through EPFL, and access to Open AI GPT-6 Astra model through the ChatGPT for Academic Researchers scheme. We used AI as an audit tool, to check the results of this paper, which were derived using Mathematica.

\appendix

\section{Green-Schwarz action}
\label{app:GS}
To quadratic order in the fermions, the type IIB GS action takes the form
\begin{equation}
S = - \frac{T}{2} \int d\tau d\sigma \left[ \left(\gamma^{\alpha \beta} \hat{G}_{\mu \nu} + \epsilon^{\alpha \beta} \hat{B}_{\mu \nu} \right) \partial_\alpha X^\mu \partial_\beta X^\nu + \mathcal L_{kin} \right] \,,
\end{equation}
where we have combined the bosonic part of the action with the ``mass'' terms of the fermions, 
\begin{align}
\hat{G}_{\mu \nu} &= G_{\mu \nu} - \frac{i}{4} \bar{\theta}_I \Gamma_{(\mu} \slashed{\omega}_{\nu)} \delta^{IJ} \theta_J + \frac{i}{8} \bar{\theta}_I \Gamma_{(\mu} H_{\nu) \rho \sigma} \Gamma^{\rho \sigma} \sigma_3^{IJ} \theta_J + \frac{i}{8} \bar{\theta}_I \Gamma_{(\mu} \mathcal S^{IJ} \Gamma_{\nu)} \theta_J \,, \\
\hat{B}_{\mu \nu} &= B_{\mu \nu} - \frac{i}{4} \bar{\theta}_I \Gamma_{[\mu}  \slashed{\omega}_{\nu]} \sigma_3^{IJ} \theta_J + \frac{i}{8} \bar{\theta}_I  \Gamma_{[\mu} H_{\nu] \rho \sigma} \Gamma^{\rho \sigma}  \delta^{IJ}\theta_J + \frac{i}{8} \bar{\theta}_I  \Gamma_{[\mu} \mathcal (\sigma_3 S)^{IJ} \Gamma_{\nu]} \theta_J \,,
\end{align}
while the last piece $\mathcal L_{kin}$ contains the kinetic terms for the fermions,
\begin{equation}
\mathcal L_{kin} =   i \gamma^{\alpha \beta} \partial_\alpha X^\mu \bar{\theta}_I \Gamma_\mu  \delta^{IJ} \partial_\beta\theta_J + i \epsilon^{\alpha \beta} \partial_\alpha X^\mu \bar{\theta}_I \Gamma_\mu   \sigma_3^{IJ}\partial_\beta\theta_J \,.
\end{equation}

The GS string action contains two Majorana-Weyl fermions $\theta^I$ with $I=1,2$. They satisfy the Weyl and Majorana conditions (the negative chirality is a convention)
\begin{equation}
    \Gamma^{11} \theta^I= -\theta^I~, \qquad \bar{\theta}^I = (\theta^I)^\dagger \Gamma^0 = (\theta^I)^t \mathcal C~.
\end{equation}
This reduces the total number of fermionic degrees of freedom from $2 \times 32 =64$ complex components to $2 \times 16 = 32$ real components. Not all of these components are physical, the GS action has an additional fermionic kappa-symmetry, which can be gauge-fixed. Two types of kappa-symmetry gauge-fixing are particularly important.

\begin{table} \centering
\begin{tabular}{|l|c|c|c|} \hline
    Theory & Real B+F d.o.f. & $\kappa$-symmetry rank & Real B+F d.o.f.~after $\kappa$-fixing  \\ \hline
    GS $\AdS_3 \times \Sp^3 \times \To^4$ & 10+32 & 16 & 10+16 \\
    Coset gauge: SSSSM+$T^4$ & 10+16 & 0 & 10+16 \\
    Truncation to SSSSM & 6+16 & 8 & 6+8 \\
    Light-cone gauge & 8+16 & 0 & 8+16\\ \hline
    GS $\AdS_3 \times \Sp^3 \times \Sp^3 \times \Sp^1$ & 10+32 & 16 & 10+16 \\
    Coset gauge: SSSSM+$S^1$ & 10+16 & 0 & 10+16 \\
    Truncation to SSSSM & 9+16 & 0 & 9+16 \\
    Light-cone gauge & 8+16 & 0 & 8+16 \\ \hline
\end{tabular}
\caption{This table summarises the status of kappa symmetry in three different theories, for $\AdS_3 \times \Sp^3 \times \To^4$ and $\AdS_3 \times \Sp^3 \times \Sp^3 \times \Sp^1$: The Green-Schwarz superstring (GS) contains 32 real fermions, and has rank-16 kappa symmetry. In both cases, setting the ``coset gauge'' decouples the flat directions from the semi-symmetric space sigma-model (SSSSM), and in both cases the resulting theory has no kappa-symmetry. However, if one considers the pure semi-symmetric space sigma model, without the flat directions, one retains a rank-eight kappa-symmetry in the $T^4$ case, while the $S^3 \times \Sp^1$ case has no kappa-symmetry~\cite{Zarembo:2010sg}. This is analogous to strings in flat space, where kappa-symmetric theories can only exist in dimensions $D=3,4,6,10$. The same conclusions are true in the YB deformation of these models.}
\end{table}

\begin{table} \centering
    \begin{tabular}{|c|c|c|c|} \hline
    Background  & \begin{minipage}{3 cm} \centering Isometry algebra \\ curved sector \end{minipage}  & \begin{minipage}{4 cm} \centering Real supercharges \\ (preserving vacuum) \end{minipage} & \begin{minipage}{3 cm} \centering Symmetry algebra \\  lcgf theory\end{minipage} \\ \hline
        $\AdS_3 \times \Sp^3 \times \To^4$ & $\alg{psu}(1,1|2)^2$ & 16 (8, 1/2-BPS)  & $\alg{psu}(1|1)^4_{c.e.}$  \\ \hline
        $\AdS_3 \times \Sp^3 \times \Sp^3 \times \Sp^1$ & $\alg{d}(2,1;\alpha)^2$ & 16 (4, 1/4-BPS) & $\alg{psu}(1|1)^2_{c.e.}$  \\ \hline
    \end{tabular}
    \caption{Symmetry algebra in the undeformed theories before and after light-cone gauge-fixing. Here the light-cone gauge-fixing $X^+=\tau$ is performed using the BMN geodesics, so that the light-cone coordinate $X^+$ involves global $AdS_3$ time. This is different from the ``unilateral'' geodesic used in the elliptic deformation, where $X^+$ involves $U(1)$ isometries sitting entirely in one copy of $\mathfrak{d}(2,1;\alpha)$ or $\mathfrak{psu}(1,1|2)$.}
\end{table}

\paragraph{Coset gauge.}
If one wants to rewrite the curved part of the GS string as a semi-symmetric space sigma-model on $\alg{d}(2,1;\alpha) \oplus \alg{d}(2,1;\alpha)$, which contains $2 \times 8 = 16$ real fermions, then one needs to choose a gauge which decouples the curved directions from the flat $S^1$ direction so that the latter can consistently be put to zero. This is achieved by fixing the kappa-symmetry gauge
\begin{equation}
    K^+ \theta^I = 0~,
\end{equation}
where 
\begin{equation}
    K^\pm = \frac{1}{2} (1\pm \cphi \, \Gamma^{012345} \pm \sphi\, \Gamma^{012678}) = 1_2 \otimes \ket{\mp}_\phi {}_\phi\bra{\mp} \otimes 1_2 \otimes 1_2 \otimes 1_2~, 
\end{equation}
with
\begin{equation}
    \ket{+}_\phi = \begin{pmatrix} \cos \frac{\phi}{2} \\ -\sin \frac{\phi}{2} \end{pmatrix}~, \qquad \ket{-}_\phi = \begin{pmatrix} \sin \frac{\phi}{2} \\ \cos \frac{\phi}{2} \end{pmatrix}~,
\end{equation}
and
\begin{equation}
    \qquad K^\pm K^\pm = K^\pm~, \qquad K^\pm K^\mp =0~, \qquad (K^\pm)^t C = C K^\mp~.
\end{equation}
This is a complete kappa-symmetry gauge fixing, and one is left with 16 real fermions coming from the two $\alg{d}(2,1;\alpha)$ copies. The pure semi-symmetric space sigma model, obtained after setting $x=0$, does not have any remaining kappa-symmetry. This is in contrast to the GS string on $\AdS_3 \times \Sp^3 \times \To^4$. There, the analogous constraint $K^+ \theta^I=0$ also fully fixes kappa-symmetry. However, in that case, the truncation $x_1=x_2=x_3=x_4=0$ in the four $T^4$ directions produces the pure $\alg{psu}(1,1|2) \oplus \alg{psu}(1,1|2)$ semi-symmetric space sigma-model, which has rank eight kappa-symmetry. 

\paragraph{Light-cone gauge.}
If one is interested in the GS string action in uniform light-cone gauge, then the compatible kappa-symmetry gauge is 
\begin{equation}
    G^+ \theta^I =0~, \qquad G^\pm = \frac{1}{2} (\Gamma^0 \pm \cphi \Gamma^3 \pm \sphi \Gamma^6)~,
\label{eq:lightcone projector}
\end{equation}
where the matrices $G^\pm$ have the properties
\begin{equation}
    (G^\pm)^2 =0~, \qquad G^+ + G^- = \Gamma^0~, \qquad G^+ G^- + G^- G^+ =-1~.
\end{equation}
This is a complete kappa-symmetry gauge-fixing and reduces the number of degrees of freedom from $32$ real in the GS string to $16$ real in the gauge-fixed action.

For the fermions we use negative ten-dimensional chirality,
$\Gamma^{11}\theta^I=-\theta^I$.
After imposing the Majorana and light-cone conditions, we introduce four complex
right-movers $\zeta_{R,j}$ and four complex left-movers $\zeta_{L,j}$.
An explicit parametrisation is
\begin{equation}
\begin{aligned}
 \theta^1=\frac{i}{\sqrt2}\,\mathcal R_\phi
 \left[\begin{pmatrix}0\\1\end{pmatrix}
       \otimes\mathcal V(\zeta_R)\right], \qquad
 \theta^2=-\frac{i}{\sqrt2}\,\mathcal R_\phi
 \left[\begin{pmatrix}0\\1\end{pmatrix}
       \otimes\mathcal V(\zeta_L)\right],
\end{aligned}
\label{eq:pp-theta-zeta}
\end{equation}
where $\zeta_R=(\zeta_{R,1},\ldots,\zeta_{R,4})^t$ and similarly for
$\zeta_L$. The spinor rotation is
\begin{equation}
 \mathcal R_\phi
 =\exp\left(-\frac\phi2\Gamma^{36}\right)
 =\cos\frac\phi2\,1_{32}-\sin\frac\phi2\,\Gamma^{36},
 \qquad
 \mathcal R_\phi\Gamma^3\mathcal R_\phi^{-1}
 =\cphi\,\Gamma^3+\sphi\,\Gamma^6.
\end{equation}
For any four-component complex Grassmann column
$\zeta=(\zeta_1,\ldots,\zeta_4)^t$, the sixteen-component column is
\begin{equation}
 \mathcal V(\zeta)=
(
 -\zeta_1,
 -\zeta_2,
 0,
 0,
 0,
 0,
 -\zeta_2^\star,
 \zeta_1^\star,
 0,
 0,
 \zeta_3,
 \zeta_4,
 -\zeta_4^\star,
 \zeta_3^\star,
 0,
 0
 )^t.
 \label{eq:pp-zeta-column}
\end{equation}
The first tensor factor fixes negative ten-dimensional chirality.
At $\phi=0$ the column is annihilated by $\Gamma^0+\Gamma^3$;
the rotation $\mathcal R_\phi$ therefore implements $G^+\theta^I=0$
at arbitrary $\phi$. With our charge-conjugation matrix,
\eqref{eq:pp-theta-zeta} also satisfies
$\bar\theta^I=(\theta^I)^\dagger\Gamma^0=(\theta^I)^t\mathcal C$.

\section{Gamma matrices}
\label{app:Gamma}
Our conventions for the $32 \times 32$ Gamma matrices are
\begin{equation}
\begin{aligned}
    \Gamma^a &= \sigma_1 \otimes \sigma_2 \otimes \tilde{\gamma}^a~, \qquad a = 0,1,2~, \\
    \Gamma^\alpha &= \sigma_1 \otimes \sigma_1 \otimes \tilde{\gamma}^\alpha~, \qquad \alpha=3,4,5~, \\
    \Gamma^{\dot{\alpha}} &= \sigma_1 \otimes \sigma_3 \otimes \tilde{\gamma}^{\dot{\alpha}}~, \qquad \dot{\alpha}=6,7,8~, \\
    \Gamma^9 &= -\sigma_2 \otimes 1_2 \otimes 1_2 \otimes 1_2 \otimes 1_2~.
\end{aligned}
\end{equation}
with
\begin{equation}
    \begin{aligned}
        \tilde{\gamma}^0 &= i\sigma_3 \otimes 1_2 \otimes 1_2~, &\qquad \tilde{\gamma}^3 &= 1_2 \otimes \sigma_3 \otimes 1_2~, &\qquad \tilde{\gamma}^6 &= 1_2 \otimes 1_2 \otimes \sigma_3~, \\
      \tilde{\gamma}^1 &= \sigma_2 \otimes 1_2 \otimes 1_2~, &\qquad \tilde{\gamma}^4 &= 1_2 \otimes \sigma_2 \otimes 1_2~, &\qquad \tilde{\gamma}^7 &= 1_2 \otimes 1_2 \otimes \sigma_2~,\\  
       \tilde{\gamma}^2 &= \sigma_1 \otimes 1_2 \otimes 1_2~, &\qquad
          \tilde{\gamma}^5 &= 1_2 \otimes \sigma_1 \otimes 1_2~, &\qquad \tilde{\gamma}^8 &= 1_2 \otimes 1_2 \otimes \sigma_1~.
    \end{aligned}
\end{equation}
We also define
\begin{equation}
    \Gamma^{11} = \Gamma^0 \Gamma^1 \Gamma^2 \Gamma^3 \Gamma^4 \Gamma^5 \Gamma^6 \Gamma^7 \Gamma^8 \Gamma^9 = \sigma_3 \otimes 1_{16}~.
\end{equation}
The charge conjugation matrix is
\begin{equation}
    \mathcal C = i\sigma_2 \otimes \sigma_2 \otimes \sigma_2 \otimes \sigma_2 \otimes \sigma_2~,
\end{equation}
We also define the $8\times8$ matrices through the projection
\begin{equation}
    (\gamma^{a_1 \dots a_n})^{\hat{\alpha}\hat{\beta}} = ({}_0\bra{+} \otimes {}_\phi \bra{+} ( \Gamma^{a_1 \dots a_n} \mathcal C^{-1}) \ket{+}_0 \otimes \ket{+}_\phi)^{\hat{\alpha} \hat{\beta}}~, \qquad n=1,3,5~.
\end{equation}
We also define
\begin{equation}
(\gamma^{a})_{\hat{\alpha}\hat{\beta}} = ({}_0\bra{+} \otimes {}_\phi \bra{+} (\mathcal C \Gamma^{a} ) \ket{+}_0 \otimes \ket{+}_\phi)_{\hat{\alpha} \hat{\beta}}~, \qquad 
(\gamma^{ab})^{\hat{\alpha}}{}_{\hat{\beta}} = ({}_0\bra{+} \otimes {}_\phi \bra{+} ( \Gamma^{ab} ) \ket{+}_0 \otimes \ket{+}_\phi)^{\hat{\alpha}}{}_{ \hat{\beta}}
\end{equation}
These are the quantities that enter in the commutation relations~\eqref{eq:commutgamma}.

\section{Superisometry algebra}
\label{app:iso}

The Cartan matrix associated with the fully fermionic Dynkin diagram of $\alg{d}_\mathbb{C}(2,1;\alpha)$ is
\begin{equation}
    A = \begin{pmatrix} 0 & 1 & \alpha  \\
    1 & 0 & -1-\alpha \\
    \alpha & -1-\alpha & 0\end{pmatrix}~, \qquad \alpha = -\cphi^2~.
\end{equation}
Let us call $H_1,H_2,H_3$ the three Cartan elements, $E_1, E_2, E_3$ the three fermionic positive simple roots and $F_1,F_2,F_3$ the three fermionic negative simple roots. They obey the commutation relations
\begin{equation}
    [H_j, E_k] = A_{jk} E_k~, \qquad [H_j, F_k]=-A_{jk} F_k~, \qquad \{E_j, F_k\} = \delta_{jk} H_k~.
\end{equation}
We also call the positive non-simple roots
\begin{equation}
    E_{12} = \{ E_1, E_2\}~, \qquad E_{23} = \{E_2, E_3\}~, \qquad E_{13} = \{E_1,E_3\}~, \qquad E_{123} = [E_1, \{E_2, E_3\}]~,
\end{equation}
and the negative non-simple roots
\begin{equation}
    F_{12} = \{F_1, F_2\}~, \qquad F_{23} = \{F_2,F_3\}~, \qquad F_{13} = \{F_1, F_3\}~, \qquad F_{123} = [F_1,\{F_2,F_3\}]~.
\end{equation}
One can then construct a new basis of generators
\begin{equation}
\begin{aligned}
    L^{(1)}_1 &= -\frac{1}{2} (E_{12} - F_{12})~, &\qquad L^{(1)}_2 &= \frac{i}{2} (E_{12} + F_{12})~, &\qquad L^{(1)}_3 &= \frac{1}{2} (H_1 + H_2)~, \\
    L^{(2)}_1 &= \frac{1}{2\cphi^2}(E_{13} - F_{13})~, &\qquad L^{(2)}_2 &= -\frac{i}{2 \cphi^2} (E_{13} + F_{13})~, &\qquad L^{(2)}_3 &= -\frac{1}{2 \cphi^2} (H_1 + H_3)~, \\
    L^{(3)}_1 &= \frac{1}{2\sphi^2}(E_{23} - F_{23})~, &\qquad L^{(3)}_2 &= -\frac{i}{2 \sphi^2} (E_{23} + F_{23})~, &\qquad L^{(3)}_3 &= -\frac{1}{2 \sphi^2} (H_2 + H_3)~, \\
    \end{aligned}
\end{equation}
and
\begin{equation}
\begin{aligned}
    &Q_{111} = -\frac{E_{123}}{\sphi^2}~, \qquad Q_{112} = E_1~, \qquad Q_{121} = E_2~, \qquad Q_{122} = F_3~, \\
    &Q_{211} = E_3~, \qquad Q_{212} = F_2~, \qquad Q_{221} = F_1~,  \qquad Q_{222} = \frac{F_{123}}{\sphi^2}~,
    \end{aligned}
\end{equation}
which obey the commutation relations
\begin{equation}
\begin{aligned}
    &[L^{(a)}_j, L^{(b)}_k] = i \epsilon_{jkl} \delta^{ab} L^{(a)}_l~, \\
    &[L^{(1)}_i, Q_{abc}] = \frac{1}{2} (\sigma_i)_{a' a} Q_{a' b c}~, \quad [L^{(2)}_i, Q_{abc}] = \frac{1}{2} (\sigma_i)_{b' b} Q_{a b' c}~, \quad [L^{(3)}_i, Q_{abc}] = \frac{1}{2} (\sigma_i)_{c' c} Q_{a b c'}~, \\
    &\{Q_{abc}, Q_{a'b'c'}\} = \epsilon_{b b'} \epsilon_{c c'} (\epsilon \sigma_d)_{a a'} L^{(1)}_d -\cphi^2 \epsilon_{a a'} \epsilon_{c c'} (\epsilon \sigma_d)_{b b'} L^{(2)}_d -\sphi^2 \epsilon_{a a'} \epsilon_{b b'} (\epsilon \sigma_d)_{c c'} L^{(3)}_d~. 
\end{aligned}
\end{equation}

Our conventions for the generators and commutation relation of the $\alg{f} = \alg{d}(2,1;\alpha)_L \oplus \alg{d}(2,1;\alpha)_R$ superalgebra are the same as in~\cite{Borsato:2016ose}.
The elements of grade 0 are
\begin{equation}
\begin{aligned}
    \mathcal J_{01} &= \text{diag}(L_1^{(1)},L_1^{(1)})~, &\qquad \mathcal J_{34} &= i \text{diag}(L_1^{(2)},L_1^{(2)})~, &\qquad \mathcal J_{67} &= i \text{diag}(L_1^{(3)},L_1^{(3)})~,\\
    \mathcal J_{02} &= -\text{diag}(L_2^{(1)},L_2^{(1)})~, &\qquad \mathcal J_{35} &= -i \text{diag}(L_2^{(2)},L_2^{(2)}) &\qquad \mathcal J_{68} &= -i \text{diag}(L_2^{(3)},L_2^{(3)})~, \\
    \mathcal J_{12} &= i \text{diag}(L_3^{(1)},L_3^{(1)})~,  &\qquad \mathcal J_{45} &= i \text{diag}(L_3^{(2)},L_3^{(2)})~, &\qquad \mathcal J_{78} &= i \text{diag}(L_3^{(3)},L_3^{(3)})~.
\end{aligned}
\end{equation}
The elements of grade 2 are
\begin{equation}
\begin{aligned}
    \mathcal P_0 &= i \text{diag}(L_3^{(1)},-L_3^{(1)})~, &\qquad \mathcal P_3 &= i \cphi \, \text{diag}(L_3^{(2)},-L_3^{(2)})~, &\qquad \mathcal P_6 &= i \sphi \, \text{diag}(L_3^{(3)},-L_3^{(3)})~, \\
    \mathcal P_1 &= -\text{diag}(L_2^{(1)},-L_2^{(1)})~, &\qquad 
    \mathcal P_4 &= i \cphi \, \text{diag}(L^{(2)}_2, -L^{(2)}_2)~, &\qquad \mathcal P_7 &= i \sphi \, \text{diag}(L^{(3)}_2, - L^{(3)}_2)~,  \\
    \mathcal P_2 &= - \text{diag}(L_1^{(1)},-L_1^{(1)})~, &\qquad \mathcal P_5 &= i \cphi \, \text{diag}(L^{(2)}_1, -L^{(2)}_1)~, &\qquad \mathcal P_8 &= i \sphi \, \text{diag}(L^{(3)}_1, -L^{(3)}_1)~.
\end{aligned}
\end{equation}
For the odd generators, we package the indices into $\hat{\alpha} = (a,\alpha,\dot{\alpha})$ so that $\hat{\alpha}=1,2,3,4,5,6,7,8$. The elements of grade 1 are denoted by $Q^{(1)}_{\hat{\alpha}}$ while the ones of grade 3 are written $Q^{(2)}_{\hat{\alpha}}$. They are given by
\begin{equation}
    Q^{(1)}_{\hat{\alpha}} = \text{diag}(Q_{\hat{\alpha}}, -i Q_{\hat{\alpha}})~, \qquad Q^{(2)}_{\hat{\alpha}} = \text{diag}(Q_{\hat{\alpha}}, i Q_{\hat{\alpha}})~.
\end{equation}
The generators obey the commutation relations of~\cite{Borsato:2016ose}, namely
\begin{equation}
\begin{aligned}
\,[J_{ab},P_c] = 2 \eta_{c[a} P_{b]}~, \qquad [P_a,P_b] = \frac{1}{2} \hat{K}_{ab}{}^{cd} J_{cd}~, \\
    [J_{ab},J_{cd}] = \eta_{ac} J_{bd} - \eta_{bc} J_{ad} - \eta_{ad} J_{bc} + \eta_{bd} J_{ac} ~,
    \end{aligned}
\end{equation}
as well as
\begin{equation}
\label{eq:commutgamma}
\begin{aligned}
&[ P_a, Q^I_{\hat{\alpha}} ]= -i (Q^J \hat{K}^{J I} \gamma_a)_{\hat{\alpha}} ~, \qquad [J_{ab}, Q^I_{\hat{\alpha}}] = -\frac{1}{2} (Q^I \gamma_{ab})_{\hat{\alpha}} \\
    &\{Q^{(1)}_{\hat{\alpha}},Q^{(1)}_{\hat{\beta}} \}= \{Q^{(2)}_{\hat{\alpha}},Q^{(2)}_{\hat{\beta}} \}= i \gamma^a_{\hat{\alpha} \hat{\beta}}  P_a~, \qquad \{Q^{(1)}_{\hat{\alpha}},Q^{(2)}_{\hat{\beta}}\} = (\gamma^a \hat{K}^{12} \gamma^b)_{\hat{\alpha}\hat{\beta}} J_{ab}~.
    \end{aligned}
\end{equation}
In the above,
\begin{equation}
    \hat{K}^{12} = -\frac{i}{2} \sigma_2 \otimes \sigma_2 \otimes \sigma_2~.
\end{equation}

For an element $\mathcal X= \text{diag}(X^L,X^R) \in \alg{g} \oplus \alg{g}$, the invariant bilinear form is defined as
\begin{equation}
    \STr[\mathcal X] = \STr[X^L] + \STr[X^R]~.
\end{equation}
We then have 
\begin{equation}
    \STr[P_a P_b] =  \eta_{ab}~, \qquad \STr[J_{ab} J_{cd}] = K_{abcd} ~, \qquad \STr[Q_{\hat{\alpha}}^{(1)} Q_{\hat{\beta}}^{(2)}] = (\hat{K}^{12})^{-1}_{\hat{\alpha} \hat{\beta}}~,
\end{equation}
where (all other elements mixing different factors vanish)
\begin{equation}
K_{abcd} = (\eta_{ac} \eta_{bd} -\eta_{ad} \eta_{bc}) \times
\left\{ \begin{aligned}
&-1~, &\qquad &a,b,c,d \in \{0,1,2\}~, \\
&\cphi^{-2}~, &\qquad &a,b,c,d \in \{3,4,5\}~, \\
&\sphi^{-2}~, &\qquad &a,b,c,d \in \{6,7,8\}~.
\end{aligned} \right.
\end{equation}

\section{Supergravity equations of motion}
\label{sec:sugra}
The type IIB supergravity background is characterised by a metric $G_{\mu \nu}$, an anti-symmetric B-field $B_{\mu \nu}$ with associated three-form NSNS flux $H_3 = dB_2$, as well as odd RR fluxes: in particular a one-form flux $\mathcal F_1$, a three-form flux $\mathcal F_3$ and a self-dual five-form flux $\mathcal F_5$. 
Here we recall the type IIB supergravity equations of motion. The beta-functions for the metric, B-field and dilaton translate into the equations
\begin{equation}
\begin{aligned}
    0 &= R_{mn} + 2\nabla_m \nabla_n \Phi  - \frac{1}{4} H_{m kl} H_{n}{}^{kl} - \mathcal T_{mn}~, \\
    0 &= \frac{1}{2} \nabla^k H_{kmn} - \nabla^k \Phi H_{kmn} + \mathcal K_{mn}~, \\
    0 &= R + 4 \nabla^m \nabla_m \Phi - 4 \partial_m \Phi \partial^m \Phi- \frac{1}{12} (H_3)_{klm} (H_3)^{klm}~,
    \end{aligned}
\end{equation}
where 
\begin{equation}
    \mathcal T_{mn} = \frac{1}{2} \mathcal F_m \mathcal F_n + \frac{1}{4} \mathcal F_{mpq} \mathcal F_n{}^{pq} + \frac{1}{4 \times 4!} \mathcal F_{mpqrs} \mathcal F_n{}^{pqrs} - \frac{1}{2} G_{mn} (\frac{1}{2} \mathcal F_k \mathcal F^k + \frac{1}{12} \mathcal F_{kpq} \mathcal F^{kpq})~,
\end{equation}
and 
\begin{equation}
    \mathcal K_{mn} = \frac{1}{2} \mathcal F^k \mathcal F_{kmn} + \frac{1}{12} \mathcal F_{mnklp} \mathcal F^{klp}~.
\end{equation}
The equations for the fluxes are
\begin{equation}
\begin{aligned}
    &\nabla^m \mathcal F_m - \partial^m \Phi \mathcal F_m - \frac{1}{6} H^{mnp}\mathcal F_{mnp}=0~, &\quad &d\mathcal F_1 -d\Phi\wedge\mathcal F_1=0~, \\
    &\nabla^{p} \mathcal F_{pmn} - \partial^p \Phi \mathcal F_{pmn} - \frac{1}{6} H^{pqr} \mathcal F_{mnpqr} =0 ~, &\quad &d \mathcal F_3 - d\Phi \wedge \mathcal F_3  + H_3 \wedge \mathcal F_1 =0~, \\
    &\nabla^r \mathcal F_{rmnpq} - \partial^r \Phi \mathcal F_{rmnpq} + \frac{1}{36} \varepsilon_{mnpqrstuvw} H^{rst} \mathcal F^{uvw} =0~, &\quad &d\mathcal F_5 - d\Phi \wedge \mathcal F_5 + H_3 \wedge \mathcal F_3 =0~.
\end{aligned}
\end{equation}
One often also defines the potentials $C_n$ through
\begin{equation}
\begin{aligned}
    F_1 &= e^{-\Phi} \mathcal F_1 = dC_0~, \\
    F_3 &= e^{-\Phi} \mathcal F_3 = dC_2 + H_3 \wedge C_0~, \\
    F_5 &= e^{-\Phi} \mathcal F_5 = dC_4 + H_3 \wedge C_2~.
\end{aligned}
\end{equation}
The equations of motion arise from the variation of the 10D low-energy effective action
\begin{equation}
    S = \int d^{10} x \sqrt{-G} e^{-2 \Phi}\big( R + 4 \partial_\mu \Phi \partial^\mu \Phi - \frac{1}{2} |H|^2 - \frac{1}{2}  |\mathcal F_1|^2 - \frac{1}{2}  |\mathcal F_3|^2 - \frac{1}{4} |\mathcal F_5|^2 \big) + \frac{1}{2} \int C_4 \wedge H_3 \wedge F_3~.
\end{equation}
The equations of motion of the above action however do not lead to the self-duality of the five-form, which should be imposed on top.

\bibliographystyle{JHEP}
\bibliography{refs}

@article{Meur:2026sue,
    author = "Le Meur, Ian and Seibold, Fiona K.",
    title = "{Breaking of integrability in elliptic deformations of AdS3 strings with mixed flux}",
    eprint = "2610.40386",
    archivePrefix = "arXiv",
    primaryClass = "hep-th",
    month = "10",
    year = "2026"
}

@article{vanTongeren:2019dlq,
    author = "van Tongeren, Stijn J.",
    title = "{Unimodular jordanian deformations of integrable superstrings}",
    eprint = "1904.08892",
    archivePrefix = "arXiv",
    primaryClass = "hep-th",
    doi = "10.21468/SciPostPhys.7.1.011",
    journal = "SciPost Phys.",
    volume = "7",
    pages = "011",
    year = "2019"
}

@article{Bocconcello:2020qkt,
    author = "Bocconcello, Marco and Masuda, Isari and Seibold, Fiona K. and Sfondrini, Alessandro",
    title = "{S matrix for a three-parameter integrable deformation of AdS$_{3}$ {\texttimes} S$^{3}$ strings}",
    eprint = "2008.07603",
    archivePrefix = "arXiv",
    primaryClass = "hep-th",
    doi = "10.1007/JHEP11(2020)022",
    journal = "JHEP",
    volume = "11",
    pages = "022",
    year = "2020"
}

@article{vanTongeren:2015soa,
    author = "van Tongeren, Stijn J.",
    title = "{On classical Yang-Baxter based deformations of the AdS$_{5}$ {\texttimes} S$^{5}$ superstring}",
    eprint = "1504.05516",
    archivePrefix = "arXiv",
    primaryClass = "hep-th",
    reportNumber = "HU-EP-15-18, HU-MATH-15-05",
    doi = "10.1007/JHEP06(2015)048",
    journal = "JHEP",
    volume = "06",
    pages = "048",
    year = "2015"
}

@article{Klimcik:2014bta,
    author = "Klimcik, Ctirad",
    title = "{Integrability of the bi-Yang-Baxter sigma-model}",
    eprint = "1402.2105",
    archivePrefix = "arXiv",
    primaryClass = "math-ph",
    doi = "10.1007/s11005-014-0709-y",
    journal = "Lett. Math. Phys.",
    volume = "104",
    pages = "1095--1106",
    year = "2014"
}

@article{Klimcik:2008eq,
    author = "Klimcik, Ctirad",
    title = "{On integrability of the Yang-Baxter sigma-model}",
    eprint = "0802.3518",
    archivePrefix = "arXiv",
    primaryClass = "hep-th",
    doi = "10.1063/1.3116242",
    journal = "J. Math. Phys.",
    volume = "50",
    pages = "043508",
    year = "2009"
}

@article{Hoare:2015gda,
    author = "Hoare, B. and Tseytlin, A. A.",
    title = "{On integrable deformations of superstring sigma models related to $AdS_n \times S^n$ supercosets}",
    eprint = "1504.07213",
    archivePrefix = "arXiv",
    primaryClass = "hep-th",
    reportNumber = "IMPERIAL-TP-AT-2015-02, HU-EP-15-21",
    doi = "10.1016/j.nuclphysb.2015.06.001",
    journal = "Nucl. Phys. B",
    volume = "897",
    pages = "448--478",
    year = "2015"
}

@article{Boonstra:1998yu,
    author = "Boonstra, Harm Jan and Peeters, Bas and Skenderis, Kostas",
    title = "{Brane intersections, anti-de Sitter space-times and dual superconformal theories}",
    eprint = "hep-th/9803231",
    archivePrefix = "arXiv",
    reportNumber = "KUL-TF-98-17",
    doi = "10.1016/S0550-3213(98)00512-4",
    journal = "Nucl. Phys. B",
    volume = "533",
    pages = "127--162",
    year = "1998"
}

@article{Wulff:2014kja,
    author = "Wulff, Linus",
    title = "{Superisometries and integrability of superstrings}",
    eprint = "1402.3122",
    archivePrefix = "arXiv",
    primaryClass = "hep-th",
    reportNumber = "IMPERIAL-TP-LW-2014-01",
    doi = "10.1007/JHEP05(2014)115",
    journal = "JHEP",
    volume = "05",
    pages = "115",
    year = "2014"
}

@article{Klimcik:2015gba,
    author = "Klimcik, Ctirad",
    title = "{{\ensuremath{\eta}} and {\ensuremath{\lambda}} deformations as E -models}",
    eprint = "1508.05832",
    archivePrefix = "arXiv",
    primaryClass = "hep-th",
    doi = "10.1016/j.nuclphysb.2015.09.011",
    journal = "Nucl. Phys. B",
    volume = "900",
    pages = "259--272",
    year = "2015"
}

@article{Klimcik:2002zj,
    author = "Klimcik, Ctirad",
    title = "{Yang-Baxter sigma models and dS/AdS T duality}",
    eprint = "hep-th/0210095",
    archivePrefix = "arXiv",
    reportNumber = "IML-02-XY",
    doi = "10.1088/1126-6708/2002/12/051",
    journal = "JHEP",
    volume = "12",
    pages = "051",
    year = "2002"
}

@article{Delduc:2014uaa,
    author = "Delduc, Francois and Magro, Marc and Vicedo, Benoit",
    title = "{Integrable double deformation of the principal chiral model}",
    eprint = "1410.8066",
    archivePrefix = "arXiv",
    primaryClass = "hep-th",
    doi = "10.1016/j.nuclphysb.2014.12.018",
    journal = "Nucl. Phys. B",
    volume = "891",
    pages = "312--321",
    year = "2015"
}

@article{Arutyunov:2015qva,
    author = "Arutyunov, Gleb and Borsato, Riccardo and Frolov, Sergey",
    title = "{Puzzles of $\eta$-deformed AdS$_5 \times$ S$^5$}",
    eprint = "1507.04239",
    archivePrefix = "arXiv",
    primaryClass = "hep-th",
    reportNumber = "ITP-UU-15-10, TCD-MATH-15-05, ZMP-HH-15-19",
    doi = "10.1007/JHEP12(2015)049",
    journal = "JHEP",
    volume = "12",
    pages = "049",
    year = "2015"
}

@article{Arutyunov:2015mqj,
    author = "Arutyunov, G. and Frolov, S. and Hoare, B. and Roiban, R. and Tseytlin, A. A.",
    title = "{Scale invariance of the $\eta$-deformed $AdS_5\times S^5$ superstring, T-duality and modified type II equations}",
    eprint = "1511.05795",
    archivePrefix = "arXiv",
    primaryClass = "hep-th",
    reportNumber = "ZMP-HH-15-27, TCDMATH-15-12, IMPERIAL-TP-AT-2015-08, ZMP-HH/15-27, TCDMATH 15-12, Imperial-TP-AT-2015-08",
    doi = "10.1016/j.nuclphysb.2015.12.012",
    journal = "Nucl. Phys. B",
    volume = "903",
    pages = "262--303",
    year = "2016"
}

@article{Itsios:2023kma,
    author = "Itsios, Georgios and Sfetsos, Konstantinos and Siampos, Konstantinos",
    title = "{Supersymmetric backgrounds from {\ensuremath{\lambda}}-deformations}",
    eprint = "2310.17700",
    archivePrefix = "arXiv",
    primaryClass = "hep-th",
    reportNumber = "HU-EP-23/57",
    doi = "10.1007/JHEP01(2024)084",
    journal = "JHEP",
    volume = "01",
    pages = "084",
    year = "2024"
}

@article{Itsios:2023uae,
    author = "Itsios, Georgios",
    title = "{Supersymmetric solutions of type-II supergravity from {\ensuremath{\lambda}}-deformations and zoom-in limits}",
    eprint = "2310.19887",
    archivePrefix = "arXiv",
    primaryClass = "hep-th",
    reportNumber = "HU-EP-23/59",
    doi = "10.1007/JHEP01(2024)177",
    journal = "JHEP",
    volume = "01",
    pages = "177",
    year = "2024"
}

@article{Sfetsos:2013wia,
    author = "Sfetsos, Konstadinos",
    title = "{Integrable interpolations: From exact CFTs to non-Abelian T-duals}",
    eprint = "1312.4560",
    archivePrefix = "arXiv",
    primaryClass = "hep-th",
    reportNumber = "DMUS-MP-13-23, DMUS--MP--13-23",
    doi = "10.1016/j.nuclphysb.2014.01.004",
    journal = "Nucl. Phys. B",
    volume = "880",
    pages = "225--246",
    year = "2014"
}

@article{Hoare:2022vnw,
    author = "Hoare, Ben and Levine, Nat and Seibold, Fiona K.",
    title = "{Bi-{\ensuremath{\eta}} and bi-{\ensuremath{\lambda}} deformations of {\ensuremath{\mathbb{Z}}}$_{4}$ permutation supercosets}",
    eprint = "2212.08625",
    archivePrefix = "arXiv",
    primaryClass = "hep-th",
    reportNumber = "Imperial-TP-FS-2022-03",
    doi = "10.1007/JHEP04(2023)024",
    journal = "JHEP",
    volume = "04",
    pages = "024",
    year = "2023"
}

@article{Hollowood:2014qma,
    author = "Hollowood, Timothy J. and Miramontes, J. Luis and Schmidtt, David M.",
    title = "{An Integrable Deformation of the $AdS_5 \times S^5$ Superstring}",
    eprint = "1409.1538",
    archivePrefix = "arXiv",
    primaryClass = "hep-th",
    doi = "10.1088/1751-8113/47/49/495402",
    journal = "J. Phys. A",
    volume = "47",
    number = "49",
    pages = "495402",
    year = "2014"
}

@article{Metsaev:1998it,
    author = "Metsaev, R. R. and Tseytlin, Arkady A.",
    title = "{Type IIB superstring action in AdS(5) x S**5 background}",
    eprint = "hep-th/9805028",
    archivePrefix = "arXiv",
    reportNumber = "FIAN-TD-98-21, IMPERIAL-TP-97-98-44, NSF-ITP-98-055",
    doi = "10.1016/S0550-3213(98)00570-7",
    journal = "Nucl. Phys. B",
    volume = "533",
    pages = "109--126",
    year = "1998"
}

@article{Israel:2004vv,
    author = "Israel, Dan and Kounnas, Costas and Orlando, Domenico and Petropoulos, P. Marios",
    title = "{Electric/magnetic deformations of S**3 and AdS(3), and geometric cosets}",
    eprint = "hep-th/0405213",
    archivePrefix = "arXiv",
    reportNumber = "LPTENS-04-26, CPTH-RR014-0404",
    doi = "10.1002/prop.200410190",
    journal = "Fortsch. Phys.",
    volume = "53",
    pages = "73--104",
    year = "2005"
}

@article{Kawaguchi:2013lba,
    author = "Kawaguchi, Io and Matsumoto, Takuya and Yoshida, Kentaroh",
    title = "{Schroedinger sigma models and Jordanian twists}",
    eprint = "1305.6556",
    archivePrefix = "arXiv",
    primaryClass = "hep-th",
    reportNumber = "KUNS-2451",
    doi = "10.1007/JHEP08(2013)013",
    journal = "JHEP",
    volume = "08",
    pages = "013",
    year = "2013"
}

@article{Borsato:2012ud,
    author = "Borsato, Riccardo and Ohlsson Sax, Olof and Sfondrini, Alessandro",
    title = "{A dynamic $\mathfrak{su}$(1|1)$^2$ S-matrix for AdS$_3$/CFT$_2$}",
    eprint = "1211.5119",
    archivePrefix = "arXiv",
    primaryClass = "hep-th",
    reportNumber = "ITP-UU-12-46, SPIN-12-43",
    doi = "10.1007/JHEP04(2013)113",
    journal = "JHEP",
    volume = "04",
    pages = "113",
    year = "2013"
}

@article{Borsato:2015mma,
    author = "Borsato, Riccardo and Ohlsson Sax, Olof and Sfondrini, Alessandro and Stefa{\'n}ski, Bogdan",
    title = "{The $\mathrm{AdS}_3\times \mathrm{S}^3\times \mathrm{S}^3\times\mathrm{S}^1$ worldsheet S matrix}",
    eprint = "1506.00218",
    archivePrefix = "arXiv",
    primaryClass = "hep-th",
    reportNumber = "ITP-UU-15-08, HU-EP-15-26, HU-MATHEMATIK-P-2015-06, IMPERIAL-TP-OOS-2015-01",
    doi = "10.1088/1751-8113/48/41/415401",
    journal = "J. Phys. A",
    volume = "48",
    number = "41",
    pages = "415401",
    year = "2015"
}

@article{Seibold:2025fnu,
    author = "Seibold, Fiona K. and Sfondrini, Alessandro",
    title = "{Interpolating families of integrable AdS$ _{\mathbf{3}}$ backgrounds}",
    eprint = "2502.07103",
    archivePrefix = "arXiv",
    primaryClass = "hep-th",
    reportNumber = "DESY-25-036",
    doi = "10.1088/1751-8121/addb96",
    journal = "J. Phys. A",
    volume = "58",
    number = "23",
    pages = "235401",
    year = "2025"
}

@article{Wulff:2017hzy,
    author = "Wulff, Linus",
    title = "{Integrability of the superstring in AdS$_3 \times$ S$^2 \times$ S$^2 \times$ T$^3$}",
    eprint = "1702.08788",
    archivePrefix = "arXiv",
    primaryClass = "hep-th",
    doi = "10.1088/1751-8121/aa70b5",
    journal = "J. Phys. A",
    volume = "50",
    number = "23",
    pages = "23LT01",
    year = "2017"
}

@article{Itsios:2026kbi,
    author = "Itsios, Georgios",
    title = "{Elliptic deformations of the $AdS_3 \times S^3_+ \times S^3_- \times S^1$ geometry}",
    eprint = "2612.04506",
    archivePrefix = "arXiv",
    primaryClass = "hep-th",
    reportNumber = "HU-EP-26/42",
    month = "12",
    year = "2026"
}

@article{Chernikov:2025jko,
    author = "Chernikov, Filipp and Ekhammar, Simon and Gromov, Nikolay and Smith, Benjamin",
    title = "{Gluing Quantum Spectral Curves: a two-copy $ \mathfrak{osp}\left(4|2\right) $ construction}",
    eprint = "2511.09654",
    archivePrefix = "arXiv",
    primaryClass = "hep-th",
    doi = "10.1007/JHEP05(2026)285",
    journal = "JHEP",
    volume = "05",
    pages = "285",
    year = "2026"
}

@article{Cavaglia:2025icd,
    author = "Cavagli{\`a}, Andrea and Frassek, Rouven and Primi, Nicol{\`o} and Tateo, Roberto",
    title = "{On the quantum spectral curve for AdS$_{3}${\texttimes} S$^{3}${\texttimes} S$^{3}${\texttimes} S$^{1}$ strings and the {\ensuremath{\mathfrak{d}}}(2, 1; {\ensuremath{\alpha}}) Q-system}",
    eprint = "2511.09635",
    archivePrefix = "arXiv",
    primaryClass = "hep-th",
    doi = "10.1007/JHEP05(2026)270",
    journal = "JHEP",
    volume = "05",
    pages = "270",
    year = "2026"
}

@article{OhlssonSax:2011ms,
    author = "Ohlsson Sax, Olof and Stefanski, Jr., B.",
    title = "{Integrability, spin-chains and the AdS3/CFT2 correspondence}",
    eprint = "1106.2558",
    archivePrefix = "arXiv",
    primaryClass = "hep-th",
    reportNumber = "UUITP-17-11",
    doi = "10.1007/JHEP08(2011)029",
    journal = "JHEP",
    volume = "08",
    pages = "029",
    year = "2011"
}

@article{Sundin:2012gc,
    author = "Sundin, Per and Wulff, Linus",
    title = "{Classical integrability and quantum aspects of the AdS(3) x S(3) x S(3) x S(1) superstring}",
    eprint = "1207.5531",
    archivePrefix = "arXiv",
    primaryClass = "hep-th",
    reportNumber = "MIFPA-12-26",
    doi = "10.1007/JHEP10(2012)109",
    journal = "JHEP",
    volume = "10",
    pages = "109",
    year = "2012"
}

@article{Sevrin:1988ew,
    author = "Sevrin, A. and Troost, W. and Van Proeyen, Antoine",
    title = "{Superconformal Algebras in Two-Dimensions with N=4}",
    reportNumber = "KUL-TF-88/6",
    doi = "10.1016/0370-2693(88)90645-4",
    journal = "Phys. Lett. B",
    volume = "208",
    pages = "447--450",
    year = "1988"
}

@article{Borsato:2016ose,
    author = "Borsato, Riccardo and Wulff, Linus",
    title = "{Target space supergeometry of $\eta$ and $\lambda$-deformed strings}",
    eprint = "1608.03570",
    archivePrefix = "arXiv",
    primaryClass = "hep-th",
    reportNumber = "IMPERIAL-TP-LW-2016-03",
    doi = "10.1007/JHEP10(2016)045",
    journal = "JHEP",
    volume = "10",
    pages = "045",
    year = "2016"
}

@article{Frappat:1996pb,
    author = "Frappat, L. and Sorba, P. and Sciarrino, A.",
    title = "{Dictionary on Lie superalgebras}",
    eprint = "hep-th/9607161",
    archivePrefix = "arXiv",
    reportNumber = "ENSLAPP-AL-600-96, DSF-T-30-96",
    month = "7",
    year = "1996"
}

@article{Balasubramanian:2008dm,
    author = "Balasubramanian, Koushik and McGreevy, John",
    title = "{Gravity duals for non-relativistic CFTs}",
    eprint = "0804.4053",
    archivePrefix = "arXiv",
    primaryClass = "hep-th",
    doi = "10.1103/PhysRevLett.101.061601",
    journal = "Phys. Rev. Lett.",
    volume = "101",
    pages = "061601",
    year = "2008"
}

@article{Delduc:2013fga,
    author = "Delduc, Francois and Magro, Marc and Vicedo, Benoit",
    title = "{On classical $q$-deformations of integrable sigma-models}",
    eprint = "1308.3581",
    archivePrefix = "arXiv",
    primaryClass = "hep-th",
    doi = "10.1007/JHEP11(2013)192",
    journal = "JHEP",
    volume = "11",
    pages = "192",
    year = "2013"
}

@article{Maldacena:1997re,
    author = "Maldacena, Juan Martin",
    title = "{The Large $N$ limit of superconformal field theories and supergravity}",
    eprint = "hep-th/9711200",
    archivePrefix = "arXiv",
    reportNumber = "HUTP-97-A097, HUTP-98-A097",
    doi = "10.4310/ATMP.1998.v2.n2.a1",
    journal = "Adv. Theor. Math. Phys.",
    volume = "2",
    pages = "231--252",
    year = "1998"
}

@article{Eberhardt:2017pty,
    author = "Eberhardt, Lorenz and Gaberdiel, Matthias R. and Li, Wei",
    title = "{A holographic dual for string theory on AdS$_{3}${\texttimes}S$^{3}${\texttimes}S$^{3}${\texttimes}S$^{1}$}",
    eprint = "1707.02705",
    archivePrefix = "arXiv",
    primaryClass = "hep-th",
    doi = "10.1007/JHEP08(2017)111",
    journal = "JHEP",
    volume = "08",
    pages = "111",
    year = "2017"
}

@article{Elitzur:1998mm,
    author = "Elitzur, Shmuel and Feinerman, Ofer and Giveon, Amit and Tsabar, David",
    title = "{String theory on AdS(3) x S**3 x S**3 x S**1}",
    eprint = "hep-th/9811245",
    archivePrefix = "arXiv",
    reportNumber = "RI-11-98",
    doi = "10.1016/S0370-2693(99)00101-X",
    journal = "Phys. Lett. B",
    volume = "449",
    pages = "180--186",
    year = "1999"
}

@article{Demulder:2023bux,
    author = "Demulder, Saskia and Driezen, Sibylle and Knighton, Bob and Oling, Gerben and Retore, Ana L. and Seibold, Fiona K. and Sfondrini, Alessandro and Yan, Ziqi",
    title = "{Exact approaches on the string worldsheet}",
    eprint = "2312.12930",
    archivePrefix = "arXiv",
    primaryClass = "hep-th",
    reportNumber = "NORDITA 2023-083",
    doi = "10.1088/1751-8121/ad72be",
    journal = "J. Phys. A",
    volume = "57",
    number = "42",
    pages = "423001",
    year = "2024"
}

@article{Fateev:1996ea,
    author = "Fateev, V. A.",
    title = "{The sigma model (dual) representation for a two-parameter family of integrable quantum field theories}",
    doi = "10.1016/0550-3213(96)00256-8",
    journal = "Nucl. Phys. B",
    volume = "473",
    pages = "509--538",
    year = "1996"
}

@article{Bena:2003wd,
    author = "Bena, Iosif and Polchinski, Joseph and Roiban, Radu",
    title = "{Hidden Symmetries of the AdS$_5 \times S^5$ Superstring}",
    eprint = "hep-th/0305116",
    archivePrefix = "arXiv",
    reportNumber = "NSF-KITP-03-34, UCLA-03-TEP-14",
    doi = "10.1103/PhysRevD.69.046002",
    journal = "Phys. Rev. D",
    volume = "69",
    pages = "046002",
    year = "2004"
}

@article{Zarembo:2010sg,
    author = "Zarembo, K.",
    title = "{Strings on Semisymmetric Superspaces}",
    eprint = "1003.0465",
    archivePrefix = "arXiv",
    primaryClass = "hep-th",
    reportNumber = "ITEP-TH-12-10, LPTENS-10-12, UUITP-05-10",
    doi = "10.1007/JHEP05(2010)002",
    journal = "JHEP",
    volume = "05",
    pages = "002",
    year = "2010"
}

@article{Eberhardt:2018ouy,
    author = "Eberhardt, Lorenz and Gaberdiel, Matthias R. and Gopakumar, Rajesh",
    title = "{The Worldsheet Dual of the Symmetric Product CFT}",
    eprint = "1812.01007",
    archivePrefix = "arXiv",
    primaryClass = "hep-th",
    doi = "10.1007/JHEP04(2019)103",
    journal = "JHEP",
    volume = "04",
    pages = "103",
    year = "2019"
}

@article{Gukov:2004ym,
    author = "Gukov, Sergei and Martinec, Emil and Moore, Gregory W. and Strominger, Andrew",
    editor = "Shifman, M. and Vainshtein, A. and Wheater, J.",
    title = "{The Search for a holographic dual to AdS(3) x S**3 x S**3 x S**1}",
    eprint = "hep-th/0403090",
    archivePrefix = "arXiv",
    reportNumber = "HUTP-04-A003, RUNHETC-2004-03, EFI-04-04",
    doi = "10.4310/ATMP.2005.v9.n3.a3",
    journal = "Adv. Theor. Math. Phys.",
    volume = "9",
    pages = "435--525",
    year = "2005"
}

@article{Lacroix:2023qlz,
    author = "Lacroix, Sylvain and Wallberg, Anders",
    title = "{An elliptic integrable deformation of the Principal Chiral Model}",
    eprint = "2311.09301",
    archivePrefix = "arXiv",
    primaryClass = "hep-th",
    reportNumber = "CERN-TH-2023-205",
    doi = "10.1007/JHEP05(2024)006",
    journal = "JHEP",
    volume = "05",
    pages = "006",
    year = "2024"
}

@article{Babichenko:2009dk,
    author = "Babichenko, A. and Stefanski, Jr., B. and Zarembo, K.",
    title = "{Integrability and the AdS(3)/CFT(2) correspondence}",
    eprint = "0912.1723",
    archivePrefix = "arXiv",
    primaryClass = "hep-th",
    reportNumber = "ITEP-TH-59-09, LPTENS-09-36, UUITP-25-09",
    doi = "10.1007/JHEP03(2010)058",
    journal = "JHEP",
    volume = "03",
    pages = "058",
    year = "2010"
}

@article{Seibold:2019dvf,
    author = "Seibold, Fiona K.",
    title = "{Two-parameter integrable deformations of the $AdS_3 \times S^3 \times T^4$ superstring}",
    eprint = "1907.05430",
    archivePrefix = "arXiv",
    primaryClass = "hep-th",
    doi = "10.1007/JHEP10(2019)049",
    journal = "JHEP",
    volume = "10",
    pages = "049",
    year = "2019"
}

@article{Hoare:2014oua,
    author = "Hoare, Ben",
    title = "{Towards a two-parameter q-deformation of AdS$_3 \times S^3 \times M^4$ superstrings}",
    eprint = "1411.1266",
    archivePrefix = "arXiv",
    primaryClass = "hep-th",
    reportNumber = "HU-EP-14-44",
    doi = "10.1016/j.nuclphysb.2014.12.012",
    journal = "Nucl. Phys. B",
    volume = "891",
    pages = "259--295",
    year = "2015"
}

@article{Hoare:2018ngg,
    author = "Hoare, Ben and Seibold, Fiona K.",
    title = "{Supergravity backgrounds of the $\eta$-deformed AdS$_2 \times S^2 \times T^6 $ and AdS$_5 \times S^5$ superstrings}",
    eprint = "1811.07841",
    archivePrefix = "arXiv",
    primaryClass = "hep-th",
    doi = "10.1007/JHEP01(2019)125",
    journal = "JHEP",
    volume = "01",
    pages = "125",
    year = "2019"
}

@article{Wulff:2018aku,
    author = "Wulff, Linus",
    title = "{Trivial solutions of generalized supergravity vs non-abelian T-duality anomaly}",
    eprint = "1803.07391",
    archivePrefix = "arXiv",
    primaryClass = "hep-th",
    doi = "10.1016/j.physletb.2018.04.025",
    journal = "Phys. Lett. B",
    volume = "781",
    pages = "417--422",
    year = "2018"
}

@article{Borsato:2018spz,
    author = "Borsato, Riccardo and Wulff, Linus",
    title = "{Marginal deformations of WZW models and the classical Yang{\textendash}Baxter equation}",
    eprint = "1812.07287",
    archivePrefix = "arXiv",
    primaryClass = "hep-th",
    reportNumber = "NORDITA 2018-122",
    doi = "10.1088/1751-8121/ab1b9c",
    journal = "J. Phys. A",
    volume = "52",
    number = "22",
    pages = "225401",
    year = "2019"
}

@article{Gauntlett:1998kc,
    author = "Gauntlett, Jerome P. and Myers, Robert C. and Townsend, P. K.",
    title = "{Supersymmetry of rotating branes}",
    eprint = "hep-th/9809065",
    archivePrefix = "arXiv",
    reportNumber = "NSF-ITP-98-075, MCGILL-98-12, QMW-PH-98-27, QMW-98-27, UCSB-NSF-ITP-98075",
    doi = "10.1103/PhysRevD.59.025001",
    journal = "Phys. Rev. D",
    volume = "59",
    pages = "025001",
    year = "1998"
}

@article{Dei:2018yth,
    author = "Dei, Andrea and Gaberdiel, Matthias R. and Sfondrini, Alessandro",
    title = "{The plane-wave limit of ${\rm AdS}_3 \times {\rm S}^3 \times {\rm S}^3 \times {\rm S}^1$}",
    eprint = "1805.09154",
    archivePrefix = "arXiv",
    primaryClass = "hep-th",
    doi = "10.1007/JHEP08(2018)097",
    journal = "JHEP",
    volume = "08",
    pages = "097",
    year = "2018"
}

@article{Hoare:2023zti,
    author = "Hoare, Ben and Retore, Ana L. and Seibold, Fiona K.",
    title = "{Elliptic deformations of the~$\mathsf{AdS}_3 \times \mathsf{S}^3 \times \mathsf{T}^4$ string}",
    eprint = "2312.14031",
    archivePrefix = "arXiv",
    primaryClass = "hep-th",
    reportNumber = "Imperial-TP-FS-2023-02",
    doi = "10.1007/JHEP04(2024)042",
    journal = "JHEP",
    volume = "04",
    pages = "042",
    year = "2024"
}

@article{Hoare:2025rtl,
    author = "Hoare, Ben and Seibold, Fiona K.",
    title = "{Supersymmetry and integrability of the elliptic AdS$_{3}${\texttimes} S$^{3}${\texttimes} T$^{4}$ superstring}",
    eprint = "2507.18548",
    archivePrefix = "arXiv",
    primaryClass = "hep-th",
    doi = "10.1007/JHEP02(2026)139",
    journal = "JHEP",
    volume = "02",
    pages = "139",
    year = "2026"
}

@article{Seibold:2021lju,
    author = "Seibold, Fiona K. and van Tongeren, Stijn J. and Zimmermann, Yannik",
    title = "{On quantum deformations of AdS$_{3}$ {\texttimes} S$^{3}$ {\texttimes} T$^{4}$ and mirror duality}",
    eprint = "2107.02564",
    archivePrefix = "arXiv",
    primaryClass = "hep-th",
    reportNumber = "Imperial-TP-FS-2021-01, HU-EP-21/19",
    doi = "10.1007/JHEP09(2021)110",
    journal = "JHEP",
    volume = "09",
    pages = "110",
    year = "2021"
}

@article{Hoare:2022asa,
    author = "Hoare, Ben and Seibold, Fiona K. and Tseytlin, Arkady A.",
    title = "{Integrable supersymmetric deformations of AdS$_{3}${\texttimes} S$^{3}${\texttimes} T$^{4}$}",
    eprint = "2206.12347",
    archivePrefix = "arXiv",
    primaryClass = "hep-th",
    reportNumber = "Imperial-TP-AT-2022-02",
    doi = "10.1007/JHEP09(2022)018",
    journal = "JHEP",
    volume = "09",
    pages = "018",
    year = "2022"
}

@article{Cherednik:1981df,
    author = "Cherednik, I. V.",
    title = "{Relativistically Invariant Quasiclassical Limits of Integrable Two-dimensional Quantum Models}",
    doi = "10.1007/BF01086395",
    journal = "Theor. Math. Phys.",
    volume = "47",
    pages = "422--425",
    year = "1981"
}

@article{Hoare:2014pna,
    author = "Hoare, B. and Roiban, R. and Tseytlin, A. A.",
    title = "{On deformations of $AdS_n$ x $S^n$ supercosets}",
    eprint = "1403.5517",
    archivePrefix = "arXiv",
    primaryClass = "hep-th",
    reportNumber = "IMPERIAL-TP-AT-2014-02, HU-EP-14-10",
    doi = "10.1007/JHEP06(2014)002",
    journal = "JHEP",
    volume = "06",
    pages = "002",
    year = "2014"
}

@article{Delduc:2014kha,
    author = "Delduc, Francois and Magro, Marc and Vicedo, Benoit",
    title = "{Derivation of the action and symmetries of the $q$-deformed $AdS_{5} \times S^{5}$ superstring}",
    eprint = "1406.6286",
    archivePrefix = "arXiv",
    primaryClass = "hep-th",
    doi = "10.1007/JHEP10(2014)132",
    journal = "JHEP",
    volume = "10",
    pages = "132",
    year = "2014"
}

@article{Cagnazzo:2012se,
    author = "Cagnazzo, A. and Zarembo, K.",
    title = "{B-field in AdS(3)/CFT(2) Correspondence and Integrability}",
    eprint = "1209.4049",
    archivePrefix = "arXiv",
    primaryClass = "hep-th",
    reportNumber = "NORDITA-2012-67, UUITP-24-12",
    doi = "10.1007/JHEP11(2012)133",
    journal = "JHEP",
    volume = "11",
    pages = "133",
    year = "2012",
    note = "[Erratum: JHEP 04, 003 (2013)]"
}

@article{Delduc:2018xug,
    author = "Delduc, F. and Hoare, B. and Kameyama, T. and Lacroix, S. and Magro, M.",
    title = "{Three-parameter integrable deformation of $\mathbb{Z}_4$ permutation supercosets}",
    eprint = "1811.00453",
    archivePrefix = "arXiv",
    primaryClass = "hep-th",
    reportNumber = "ZMP-HH/18-22",
    doi = "10.1007/JHEP01(2019)109",
    journal = "JHEP",
    volume = "01",
    pages = "109",
    year = "2019"
}

@article{OhlssonSax:2018hgc,
    author = "Ohlsson Sax, Olof and Stefa{\'n}ski, Bogdan",
    title = "{Closed strings and moduli in AdS$_{3}$/CFT$_{2}$}",
    eprint = "1804.02023",
    archivePrefix = "arXiv",
    primaryClass = "hep-th",
    reportNumber = "NORDITA 2018-027, NORDITA-2018-027",
    doi = "10.1007/JHEP05(2018)101",
    journal = "JHEP",
    volume = "05",
    pages = "101",
    year = "2018"
}

\end{document}